%% file: main.tex
\RequirePackage{fix-cm}
\documentclass[aps,prl,reprint,floatfix,superscriptaddress,nofootinbib,longbibliography]{revtex4-2}
\usepackage[T1]{fontenc}
\usepackage{amsmath,amssymb,graphicx,bm}
\usepackage{newtxtext,newtxmath}
\usepackage{booktabs}
\usepackage[colorlinks=true,citecolor=blue,linkcolor=blue,urlcolor=blue]{hyperref}
\newcommand{\av}[1]{\langle #1\rangle}
\newcommand{\D}{\mathcal D}
\newcommand{\e}{\mathrm e}
\newcommand{\ii}{\mathrm i}
\newcommand{\dd}{\mathrm d}
\newcommand{\mkfig}[1]{\includegraphics[width=.965\columnwidth]{Fig#1.pdf}}
\newcommand{\rdref}[2]{\href{https://doi.org/#1}{#2}}
\newcommand{\ax}[1]{\href{https://arxiv.org/abs/#1}{arXiv:#1}}

\hypersetup{pdftitle={Universal Relation between Growth and Plateau Exponents for Single-Orbital Loss at a Fermi Point},pdfauthor={Daoguang Li, Yansheng Liu, Mingdi Xu, Lei Pan}}
\begin{document}
\title{Universal Relation between Growth and Plateau Exponents for Single-Orbital Loss at a Fermi Point}
\author{Daoguang Li}
\affiliation{School of Physics, Nankai University, Tianjin 300071, China}
\author{Yansheng Liu}
\affiliation{School of Physics, Nankai University, Tianjin 300071, China}
\author{Mingdi Xu}
\affiliation{School of Physics, Nankai University, Tianjin 300071, China}
\author{Lei Pan}
\email{panlei@nankai.edu.cn}
\affiliation{School of Physics, Nankai University, Tianjin 300071, China}
\begin{abstract}
In a critical Fermi gas, an excitation can return repeatedly to the orbital coupled to a weak loss probe. We extend non-Hermitian linear response theory to loss from one extended orbital at a Fermi point by summing these returns in terms of an equilibrium correlation function. At zero temperature we compare the emitted atom counts for filled and empty preparations in a band isolating a spectral threshold of exponent $1/2<\eta<1$. The excess count grows as $\kappa t^\beta$ and saturates at a value proportional to $\kappa^p$, where $\kappa$ is the loss rate. The equilibrium singularity fixes $\beta=2\eta-1$ and $p=(1-\beta)/(1+\beta)$ even though linear response overestimates the crossover signal by a finite fraction as $\kappa\to0$. Unequal threshold weights preserve both exponents. At saturation the larger excess appears on the weaker side of the equilibrium spectrum, where repeated returns suppress emission less strongly. In a spin-coherent one-dimensional Fermi gas, strong repulsion gives $\beta\to3/4$ and $p\to1/7$. This relation provides a parameter-free link between an equilibrium spectral singularity and a loss-induced crossover, and the two-rate comparison offers a direct test of repeated returns before saturation.
\end{abstract}
\maketitle

Linear response theory relates a weak probe signal to equilibrium correlations~\cite{Kubo}. In a one-dimensional Fermi gas, the response to an optical potential resolves spin and charge velocities~\cite{Bragg}. Particle loss opens a complementary route to equilibrium critical exponents. Pan \emph{et al.} developed non-Hermitian linear response theory~\cite{Pan} to relate anomalous relaxation to singularities of the single-particle spectrum. In a two-dimensional Bose gas, one correlation function accounted for both the decay and the broadening of the momentum peak observed by Bouganne \emph{et al.}~\cite{Boug}. In one dimension, Zhao \emph{et al.} observed the predicted dependence of the stretching exponent on the Luttinger parameter~\cite{Zhao}.

Experiments in optical lattices~\cite{Schafer,Takasu}, Rydberg arrays~\cite{Ding,Begoc,Ryd}, trapped ions~\cite{Ion} and superconducting circuits~\cite{Cir} can select the degrees of freedom coupled to a reservoir. In a trapped $^6$Li gas, Li \emph{et al.} used state-dependent atom loss to observe the breaking and restoration of parity-time symmetry under periodic driving~\cite{LiLuo}. Subsequent experiments used controlled loss to induce chiral spin transfer by encircling an exceptional point~\cite{Ren}, to observe the two-dimensional non-Hermitian skin effect~\cite{EZhao} and to test the Leggett--Garg inequality in a Fermi gas~\cite{PengLuo}. Spin-selective loss can also realize an imaginary gauge potential~\cite{Tao}, while local loss can enhance transport between Fermi superfluids~\cite{Huang}. Reservoirs also affect criticality~\cite{PT}, pairing~\cite{SF}, localization~\cite{MBL} and entanglement~\cite{Skin}. The response depends on which records enter the average~\cite{Ash,Berg,Meden}. Sticlet, D\'ora and Moca generalized the Kubo formula to normalized evolution with a non-Hermitian Hamiltonian and probe~\cite{KuboD}. Conditioning on the absence of jumps suppresses the linear Friedel response to an imaginary impurity in a free Fermi gas~\cite{DoraF} and gives access to unequal-time anticommutators~\cite{Geier}. With all records included, the Langevin noise of the jumps~\cite{Deng,Pan22} can modify the density response of a spinless Luttinger liquid~\cite{Hu}.

Chen and collaborators have obtained dissipative sum rules~\cite{Sum}, studied collective motion in partially condensed gases~\cite{Tian,TongCTP} and proposed spectroscopy by modulating the coupling~\cite{He}. In a Hubbard chain, loss of one spin species can reveal spin-charge separation in the other~\cite{Tong}. Li, Chen and Zhai showed how reservoir memory enters the initial response~\cite{Li}. Even a memoryless reservoir can encounter long-lived correlations in the gas. Reference~\cite{Pan} gives the term linear in the loss rate $\kappa$ at fixed time. In its application to momentum relaxation, factorization and an approximation to the occupation weight gave a $t^{2\eta-1}$ law for a spectral singularity of exponent $1/2<\eta<1$. Replacing the initial occupation by its instantaneous value in a quasistatic approximation led to a stretched exponential (Supplemental Material~\cite{SM}, Sec.~S4a).

Here the same excitation can return repeatedly to a single loss port. We prepare one extended orbital at a Fermi point either filled or empty. Spatial averaging reduces successive returns to one equilibrium amplitude. At the crossover the relative error of linear response remains finite as $\kappa\to0$. For a fixed detection band $b$ isolating a power-law threshold at zero temperature, the difference $Y_b$ between the mean emitted counts and its plateau $P_b$ obey
\begin{equation}
 Y_b(t)\propto\kappa t^\beta,\quad P_b\propto\kappa^p,\qquad
 p=\frac{1-\beta}{1+\beta}.
 \label{powers}
\end{equation}
A time scan at one weak loss rate predicts how the plateau varies with rate. The phase of a return carries further information about unequal spectral weights on opposite sides of the threshold~\cite{EdgeReturn}. We read out this phase by resolving the energies of the emitted atoms at fixed coupling.

\emph{Loss at a Fermi point.}---A balanced gas of two fermion species at total density $n$ with repulsive contact interactions has the Hamiltonian ($\hbar=1$)
\begin{align}
 H_0={}&\sum_{\sigma=\uparrow,\downarrow}\int dx\,\psi^\dagger_\sigma
 \left(-\frac{\partial_x^2}{2m}-\mu_{\rm ch}\right)\psi_\sigma\nonumber\\
 &+g_{\rm 1D}\int dx\,\psi^\dagger_\uparrow\psi^\dagger_\downarrow
 \psi_\downarrow\psi_\uparrow,\qquad g_{\rm 1D}>0 .
 \label{model}
\end{align}
Here $\mu_{\rm ch}$ is the chemical potential, $\gamma=mg_{\rm 1D}/n$, $k_F=\pi n/2$, $v_F=k_F/m$, and $E_F=k_F^2/(2m)$. The loss port selects a normalized orbital $d=\int dx\,w(x)\psi_\uparrow(x)$ with $w(x)$ a smooth real envelope times $\exp(-\ii k_F x)$. Its spatial extent $R$ sets a momentum width of order $R^{-1}$.

For loss into an empty reservoir, the non-Hermitian Hamiltonian and the fermionic Langevin noise $\xi(t)$ obey~\cite{Pan,Deng,Gard}
\begin{equation}
\begin{aligned}
 H_{\rm NH}&=H_0-\ii\gamma_{\rm loss}d^\dagger d
      +d^\dagger \xi(t)+\xi^\dagger(t)d,\\
 \av{\xi(t)\xi^\dagger(t')}&=\kappa\delta(t-t'),\quad
 \av{\xi^\dagger(t)\xi(t')}=0 ,
\end{aligned}\label{noise}
\end{equation}
where $\gamma_{\rm loss}$ is the amplitude decay rate and $\kappa=2\gamma_{\rm loss}$ is the population loss rate. In each interval $dt$ the orbital exchanges particles with a fresh vacuum mode. To second order in $\sqrt{\kappa\,dt}$ the vacuum amplitude acquires $-\kappa d^\dagger d\,dt/2$. Tracing over the output adds $\kappa d\rho d^\dagger dt$, giving $\dot\rho=-\ii[H_0,\rho]+\kappa\D[d]\rho$ with $\D[d]\rho=d\rho d^\dagger-\{d^\dagger d,\rho\}/2$~\cite{Lind} (Secs.~S1--S2). Since $[H_0,N]=0$, atoms leave at rate $\kappa\av{d^\dagger d}$. Opening a complete set of orthonormal orbitals at equal rates gives $\av{N(t)}=\av{N(0)}\e^{-\kappa t}$ for any interaction (Sec.~S4).

\begin{figure}[t]
\centering\mkfig{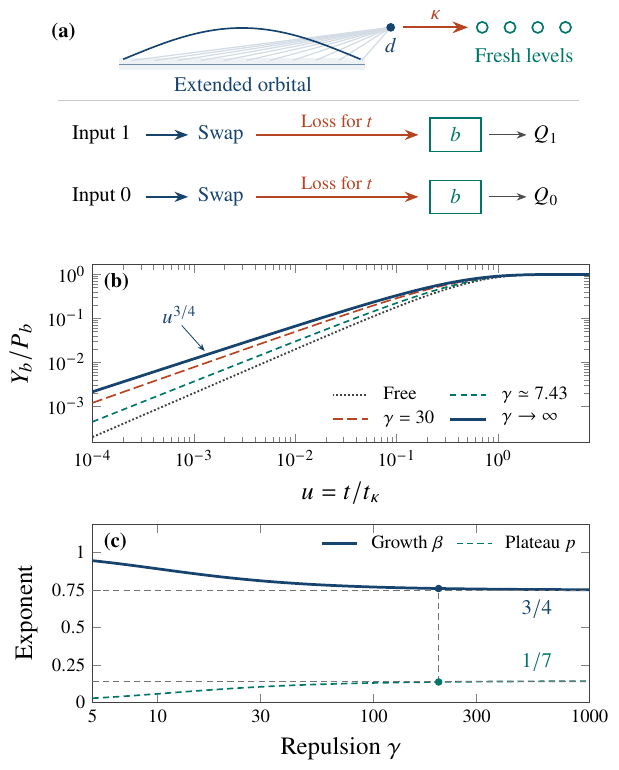}
\caption{From exponential saturation to algebraic growth. (a) Swapping an occupied or empty auxiliary with $d$ gives two preparations for the same loss port and filter. (b) Weak-loss curves for the excess count $Y_b=\av{Q_1}-\av{Q_0}$, with counts and times scaled by each curve's plateau and crossover time. The free pole gives $1-\e^{-2u}$, with $u=t/t_\kappa$ and $t_\kappa=2/\kappa$. The interacting curves have growth exponents $11/12$, $0.812$ and $3/4$ in order of increasing repulsion, beyond the microscopic and filter times. (c) Growth and plateau exponents from the Bethe ansatz and the leading fermion vertex. Dots mark $\gamma=200$ and horizontal guides the spin-coherent limits (Sec.~S22).}
\label{fig:protocol}
\end{figure}

We prepare an auxiliary orbital in occupation \(i=1\) or \(0\), swap it with \(d\), and discard the auxiliary. After a full swap, \(d\) is filled (\(i=1\)) or empty (\(i=0\)) at the start of the loss interval, and the same loss port and filter are used in both runs [Fig.~\ref{fig:protocol}(a)]. Let \(Q_i(t)\) be the random number of atoms emitted during \([0,t]\) and transmitted by the downstream filter in preparation \(i\); \(\av{Q_i(t)}\) denotes its mean. With \(\omega\) measured from \(\mu_{\rm ch}\), the filter has a smooth, real, even amplitude \(b(\omega)\) satisfying \(|b|\le1\), with \(b=1\) for \(|\omega|\le\Lambda/2\) and \(b=0\) for \(|\omega|\ge\Lambda\). We define the excess mean count and its plateau by
\begin{equation}
\begin{aligned}
 Y_b(t;\kappa)&=\av{Q_1(t)}-\av{Q_0(t)},\\
 P_b(\kappa)&=\lim_{t\to\infty}Y_b(t;\kappa).
\end{aligned}\label{counts}
\end{equation}
Here \(Q_1\) and \(Q_0\) label the filled and empty preparations, respectively. We write \(Y_1\) or \(P_1\) for broadband collection (\(b\equiv1\)) and suppress \(\kappa\) at fixed rate. Filtering the output preserves the Markovian coupling and requires coherence between emission times. For a partial swap, the count difference is divided by the common transfer probability (Sec.~S3).

\emph{Coherent returns.}---Let $d_s$ evolve under $H_0$ and $g(s)=\av{\{d_s,d^\dagger\}}$ in equilibrium before preparation. For the contact gas we first take the grand canonical bulk limit at fixed positive temperature, with the orbital size $R$ growing with the box. At a gap of length $r$ separating two neutral groups of field insertions, exchanging paths between two thermal copies gives a connected bound $C\e^{-cr}$ (Appendix~A, Sec.~A5). The error of the signed pairing sum for each fixed even product of orbital fields is then $O(R^{-1})$ at separated imaginary times (Secs.~A2--A6). A spectral tail bound $O(\Omega^{-2/9})$ above $|\omega|=\Omega$ in microscopic units permits continuation to compact real-time intervals (Secs.~A7--A9). We cool at fixed repulsion along a weakly convergent sequence of bulk spectra at bounded chemical potential. Section A9 bounds the count error from finite size and cooling separately and constructs growing observation windows for the weak-loss limit.

For a lattice with bounded finite-range interactions, Sec.~S5 proves closure for $d=\sum_j w_jc_j$ on $L$ sites with $\max_j|w_j|=O(L^{-1/2})$. We assume a stationary gauge-invariant state with convergent orbital two-point functions and clustering of local even operators. Locality~\cite{LR} makes the anticommutator a spatial average of even operators up to summable tails. Clustering makes its variance vanish, while commuting the centered average through another orbital field costs $O(L^{-1/2})$. In both systems, inside fixed products of orbital fields, $\{d_s,d_v^\dagger\}\to g(s-v)$ and $\{d_s,d_v\}\to0$. The bound $(2\kappa t)^j/j!$ on order $j$ of the reduced evolution of a unit-norm observable permits these replacements at every order for fixed $t$ (Sec.~S6).

Up to a swap phase, $g(s)$ is the bare amplitude for the preparation to return to $d$. Loss during $dv$ changes the amplitude by $-\kappa h_\kappa(v)\,dv/2$. Propagating that change back to $d$ gives
\begin{equation}
 h_\kappa(s)=g(s)-\frac{\kappa}{2}\int_0^s g(s-v)h_\kappa(v)\,dv.
 \label{volterra}
\end{equation}
Only the initial auxiliary occupation differs between runs. The change in the output one-particle density matrix has rank one, with full-swap kernel $\kappa h_\kappa(s)h_\kappa(s')^*$ (Secs.~S7--S8). Projection onto the band gives
\begin{equation}
 Y_b(t)=\kappa\int\frac{d\omega}{2\pi}|b(\omega)|^2
 \left|\int_0^t ds\,\e^{\ii\omega s}h_\kappa(s)\right|^2.
 \label{signal}
\end{equation}
Broadband collection gives $Y_1(t)=\kappa\int_0^t|h_\kappa(s)|^2ds\le1$. For a free pole at zero, $g(s)=1$ and $Y_1(t)=1-\e^{-\kappa t}$. A fixed finite band gives a quadratic onset $Y_b\sim\kappa t^2\int|b|^2d\omega/(2\pi)$ at $t\to0$. At fixed $t$, replacing $h_\kappa$ by $g$ gives the linear signal $Y_{b,\rm lin}$ with $|Y_b-Y_{b,\rm lin}|\le(\kappa t)^2/\sqrt3$ (Sec.~S13e).

\emph{From a spectral edge to two exponents.}---Write $g(t)=\int \e^{-\ii\omega t}d\mu(\omega)$ for a positive unit measure $\mu$. The cold equilibrium spectrum is a separate physical input. In $|\omega|<2\Lambda$ assume a density $a=d\mu/d\omega\le C|\omega|^{-\eta}$ with
\begin{equation}
 \lim_{\omega\downarrow0}\omega^\eta a(\pm\omega)=A_\pm,\qquad
 \tfrac12<\eta<1,\qquad A_++A_->0 .
 \label{threshold}
\end{equation}
We first treat the balanced gas with $A_+=A_-=A_0$ and return to unequal weights in the End Matter. The Laplace transform of Eq.~(\ref{volterra}) for $\mathrm{Re}\,z>0$ is
\begin{equation}
 H_\kappa(z)=\frac{G(z)}{1+\kappa G(z)/2},\quad
 G(z)=\int\frac{d\mu(\omega)}{z+\ii\omega}.
 \label{res}
\end{equation}
The denominator familiar from single-particle absorption~\cite{Thiel,Trap} and free-fermion injection~\cite{Krap} now contains the interacting equilibrium spectrum. A local loss can itself renormalize impurity scattering~\cite{Froml}.

Let $h_\circ$ solve Eq.~(\ref{volterra}) with $\mu$ restricted to $|\omega|<2\Lambda$ at its original weight. The gap to the passband bounds the omitted part of $G$ by $1/\Lambda$. Positivity of $\mathrm{Re}\,G$ and an estimate at both ends of the gate give, uniformly in time (Secs.~S9--S10),
\begin{equation}
 \left|\sqrt{Y_b(t)}-\sqrt{\kappa\!\int_0^t |h_\circ(s)|^2ds}\right|
 \le C_b\sqrt{\kappa}.
 \label{banderr}
\end{equation}

\begin{figure}[t]
\centering\mkfig{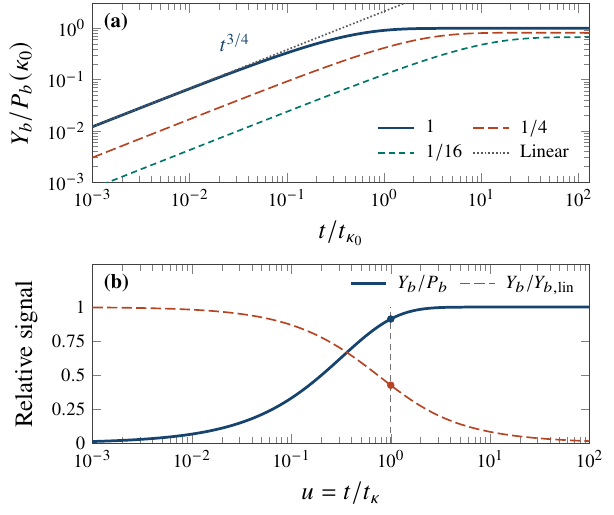}
\caption{Growth and saturation at $\eta=7/8$. (a) The three curves use common units $t_{\kappa_0}$ and $P_b(\kappa_0)$. The legend gives $\kappa/\kappa_0$. Reducing the rate by four delays the crossover by $4^{8/7}$ and lowers the plateau by a factor $4^{-1/7}$. The dotted line extrapolates the $t^{3/4}$ linear response at $\kappa_0$. (b) At each rate the same excess count is divided by its plateau (blue) or its linear prediction (red). At $u=1$ the count has reached $91.2\%$ of saturation but only $42.6\%$ of the linear prediction. Both fractions survive the weak-loss limit (Sec.~S22).}
\label{fig:traces}
\end{figure}

The pure edge $A_0|\omega|^{-\eta}$ gives $g_*(s)=c\,s^{\eta-1}$ for $s>0$, with $c=2A_0\Gamma(1-\eta)\sin(\pi\eta/2)$. Its transform $c\Gamma(\eta)z^{-\eta}$ makes the two terms in the denominator of Eq.~(\ref{res}) comparable on the scale $t_\kappa=[2/(\kappa c\Gamma(\eta))]^{1/\eta}$. In these units the return has transform $(1+z^\eta)^{-1}$. Replacing the restricted density by this edge costs $o(\kappa^{p/2})$ in the square root of the count (Sec.~S11), with $p=1/\eta-1<1$. Together with Eq.~(\ref{banderr}) this gives the weak-loss limit
\begin{equation}
 \begin{aligned}
 \frac{\kappa t_\kappa}{4}Y_b(u t_\kappa)&\ \longrightarrow\
 \mathcal A_0(u)=\int_0^u F_\eta(x)^2dx,\\
 F_\eta(x)&=x^{\eta-1}E_{\eta,\eta}(-x^\eta),
 \end{aligned}\label{collapse}
\end{equation}
where $E_{\eta,\eta}$ is the Mittag-Leffler function. Convergence is uniform up to and including the plateau (Secs.~S12--S13). Beyond the microscopic time and $\Lambda^{-1}$, the regime $t\to\infty$ with $t/t_\kappa\to0$ probes the onset of this curve. A relative error estimate (Sec.~S13) gives $Y_b(t)\sim Y_{b,\rm lin}(t)\sim\kappa c^2 t^\beta/\beta$ with $\beta=2\eta-1$. Taking $t\to\infty$ first at fixed rate in the cold bulk system, then weakening the loss, gives
\begin{equation}
 P_b\sim\frac{4I_\eta}{\kappa t_\kappa},\qquad
 I_\eta=\mathcal A_0(\infty)=
 -\frac{\cot(\pi\eta/2)}{\eta\sin(\pi/\eta)} .
 \label{height}
\end{equation}
Since $t_\kappa\propto\kappa^{-1/\eta}$, eliminating the equilibrium exponent $\eta$ gives Eq.~(\ref{powers}).

At $t=u t_\kappa$ with $u>0$ fixed, every return contributes at the same order because $\kappa c t^\eta$ stays finite. The ratio $Y_b/Y_{b,\rm lin}$ tends to $\beta\Gamma(\eta)^2\mathcal A_0(u)/u^\beta$, strictly between zero and one (Sec.~S13f). At $\eta=7/8$ and $u=1$ it is $0.42557$ [Fig.~\ref{fig:traces}]. Exponentiating this linear count gives $1-\exp(-Y_{b,\rm lin})$, whose ratio to $Y_{b,\rm lin}$ tends to one.

For the balanced gas the leading right-moving fermion vertex separates into charge and spin factors~\cite{Lee,Liang,Orgad}. Its charge powers are $a_\pm=(K_c+K_c^{-1}\pm2)/8$ and spin rotation invariance fixes $a_s=1/2$. Integrating over position at $k_F$ removes one power of inverse time. The velocities enter the prefactor, leaving $1-\eta=a_++a_-+a_s-1$ (Secs.~S14 and S21a), or
\begin{equation}
 \alpha=1-\eta=\frac{K_c+K_c^{-1}-2}{4},\quad
 \beta=1-2\alpha,\quad p=\frac{\alpha}{1-\alpha}.
 \label{charge}
\end{equation}
At fixed density, Galilean invariance gives $K_c=v_F/v_c$ from the equilibrium charge velocity. A free orbital saturates exponentially. With increasing repulsion the Bethe ansatz gives $K_c\to1/2$~\cite{Lee,Guan}, and the growth of $Y_b$ approaches $\kappa t^{3/4}$ up to a prefactor [Fig.~\ref{fig:protocol}(b)]. The corresponding return time and plateau scale as $\kappa^{-8/7}$ and $\kappa^{1/7}$, respectively [Fig.~\ref{fig:protocol}(c)]. Spin coherence requires taking weak loss at each finite repulsion before increasing $\gamma$. Multiplicative logarithms can shift $t_\kappa$ while preserving the limiting exponents from fixed time or rate ratios (Sec.~S13d).

\begin{figure}[!tbp]
\centering\includegraphics[width=.924\columnwidth]{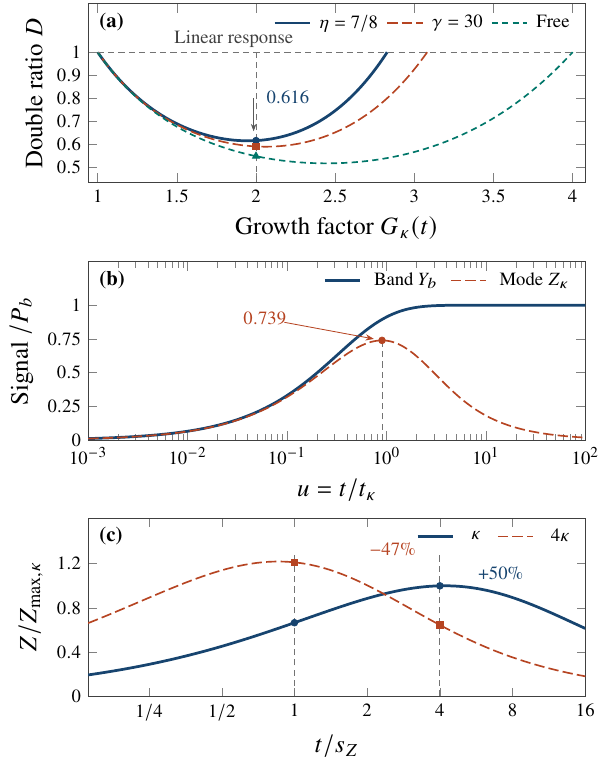}
\caption{Tests at two loss rates. (a) Band counting. For gates $t$ and $4t$, plot the double ratio against the growth factor at the weaker rate. Increasing $t$ moves each curve from right to left. At $G_\kappa=2$ the circle, square and triangle give $D=0.616$, $0.590$ and $0.548$ for strong repulsion, $\gamma=30$ and the free pole. The horizontal line gives linear response. (b) Optional coherent detection. For $\eta=7/8$ the band count saturates while the constant temporal mode peaks at $0.739P_b$ near $0.902t_\kappa$. (c) With the same exponent, both signals use the weaker rate's peak as unit. Between $s_Z$ and $4s_Z$ the mode occupation difference grows by $50\%$ at $\kappa$ and falls by $47\%$ at $4\kappa$ (Secs.~S19a--S19b and S22).}
\label{fig:test}
\end{figure}

\emph{Testing the crossover.}---Sampling the linear growth law at $t\propto\kappa^{-8/7}$ already gives an apparent $\kappa^{1/7}$ dependence. We propose first measuring the crossover at moderate repulsion, using one fixed detection band and the same two gates at both rates. Writing $Y_\kappa(t)=Y_b(t;\kappa)$ for this comparison, define
\begin{equation}
 G_\kappa(t)=\frac{Y_\kappa(4t)}{Y_\kappa(t)},\qquad
 D(t)=\frac{G_{4\kappa}(t)}{G_\kappa(t)} .
 \label{double}
\end{equation}
Any linear signal $\kappa f(t)$ gives $D=1$. At fixed gates all separable gains $g_1(\kappa)g_2(t)$ cancel in $D$, while $G_\kappa$ requires a relative calibration of the two gates. For a symmetric edge, write $\mathcal G_4(u)=\mathcal A_0(4u)/\mathcal A_0(u)$. At fixed $0<u<\infty$ we obtain $G_\kappa\to\mathcal G_4(u)$ and $D\to\mathcal G_4(4^{1/\eta}u)/\mathcal G_4(u)<1$. The logarithmic slope of $\mathcal A_0$ decreases strictly from $\beta$ to zero (Sec.~S13a), so $\mathcal G_4$ falls from $4^\beta$ to one. Plotting $D$ against $G_\kappa$ eliminates the unknown time scale [Fig.~\ref{fig:test}(a)].

Our primary test uses the full two-rate band-count curve in Fig.~\ref{fig:test}(a) or a second scan of its characteristic time. For $\beta>1/2$, $\mathcal G_4(u_2)=2$ has a unique solution. A pilot scan locates $G_\kappa(s_\kappa)=2$ near the crossover, so $s_\kappa/t_\kappa\to u_2$. At $\gamma=30$, $D(s_\kappa)\to0.590$ and $4s_\kappa\simeq0.665t_\kappa$. The spin-coherent strong-repulsion limits are $0.616$ and $0.493t_\kappa$. A free pole also gives $D<1$ at doubling. Locating $s_{4\kappa}$ independently tests the plateau exponent through $s_{4\kappa}/s_\kappa\to4^{-1-p}$ (Secs.~S19a--S19b).
An optional coherent receiver~\cite{Pulse} projects the unfiltered output onto the constant temporal mode $1/\sqrt t$ on $[0,t]$ in the frame of the chemical potential. With a stable phase reference its excess occupation is $Z_\kappa(t)=(\kappa/t)|\int_0^t h_\kappa(s)\,ds|^2$. The width narrows as $1/t$. It suffices that $\mu(\{0\})=0$ and the weights in $0<\pm\omega\le w$ each approach $A_0 w^{1-\eta}/(1-\eta)$ in ratio as $w\downarrow0$ (Secs.~S13b--S13c). Uniformly for $u>0$,
\begin{equation}
 \frac{\kappa t_\kappa}{4} Z_\kappa(u t_\kappa)\longrightarrow
 \mathcal M(u)=\frac{1}{u}\left[\int_0^u F_\eta(x)\,dx\right]^2 .
\label{modecurve}
\end{equation}

The scaling function rises as $u^\beta$ and falls as $u^{-1}$. Its unique maximum fixes the peak time $t_m\propto\kappa^{-1-p}$ and height $Z_{\max}\propto\kappa^p$. For $\eta=7/8$, $t_m/t_\kappa\to0.902$ and, for the symmetric density in Eq.~(\ref{threshold}), $Z_{\rm max}/P_b\to0.739$ [Fig.~\ref{fig:test}(b)].
Choose $s_Z$ near the crossing $Z_\kappa(4s_Z)/Z_\kappa(s_Z)=3/2$. At $\eta=7/8$ the same gates give $Z_{4\kappa}(4s_Z)/Z_{4\kappa}(s_Z)\to0.5330$ [Fig.~\ref{fig:test}(c)]. A free pole also shows this reversal. Quadrupling the rate multiplies the peak height and time by $1.219$ and $0.205$ at strong repulsion, compared with $1$ and $1/4$ for a free pole (Sec.~S19b).

Both experiments require coherent coupling of the entire orbital to one port, for example by a particle-conserving rotation~\cite{Geier,Cuadra,Murmann}. The band test requires a fixed output filter. Finer frequency resolution also reveals which side of the threshold carries more equilibrium weight (End Matter). Calibration of the port and receiver is described in Secs.~S20--S20c.

Bragg spectroscopy~\cite{Bragg} sets $K_c$ and the spin scale $E_s=\hbar k_F v_s$. Stronger repulsion brings $p$ closer to $1/7$ but reduces $E_s$~\cite{Disrupt}. Both band gates must lie well above $\max\{\hbar/E_s,\Lambda^{-1},t_{\rm micro}\}$ and well below the shortest thermal, propagation or lifetime cutoff $t_{\rm max}$ (End Matter). At fixed positive temperature a rounded density in $L^2(-2\Lambda,2\Lambda)$ gives $P_b\propto\kappa$. The cold crossover survives under the spectral condition in Sec.~S18b with $k_{\rm B}Tt_\kappa/\hbar\to0$. At $T/T_F=10^{-3}$ the thermal time in units of $\hbar/E_s$ falls from $381$ at $\gamma=30$ to $64.4$ at $\gamma=200$. A two-rate scan at moderate repulsion therefore offers a shorter test before extrapolating toward $3/4$ and $1/7$ (Sec.~S20d).

After the pilot scan, randomize the eight combinations of preparation, rate and duration. At $\gamma=30$ a few percent precision per count difference separates the doubling signal from linear response. Distinguishing it from the free pole calls for about $1\%$ relative precision and control of differential backgrounds and gain drift (Secs.~S19b and S20b).

The equilibrium threshold exponent determines the growth exponent $\beta$ of the excess count and the plateau exponent $p$ in loss rate. The link survives repeated returns that change the signal by a finite fraction even at arbitrarily weak loss. Unequal spectral weights leave this relation intact and reveal themselves through a larger excess on the weaker side. For equal weights, $\eta$ fixes the entire normalized crossover, so gases and chains with different excitation spectra can share a single curve (Secs.~S21a--S21c). These conclusions apply to loss from one extended orbital at zero temperature with a filter isolating a single threshold. Additional coupled orbitals, overlapping edges or thermal rounding can change the plateau or the crossover.

\begin{acknowledgments}
This work is supported by the National Natural Science Foundation of China (Grant No. 12674355) and Beijing National Laboratory for Condensed Matter Physics (\mbox{2025BNLCMPKF017}).
\end{acknowledgments}

\onecolumngrid
\clearpage
\section*{End Matter}
\twocolumngrid
\thispagestyle{article}
\emph{Unequal spectral weights.}---A band count can conceal an imbalance between positive and negative detunings. For Eq.~(\ref{threshold}) let $\phi=\pi\eta/2$ and $\tan\delta=(A_--A_+)\cot\phi/(A_++A_-)$, with $|\delta|\le\pi/2-\phi$. The ideal threshold gives $g_*(t)=|c_\delta|\e^{\ii\delta}t^{\eta-1}$ at $t>0$. Replacing $c$ by $|c_\delta|$ in $t_\kappa$ fixes the time scale. Interchanging the weights conjugates the return and preserves the integrated signal in an even band (Sec.~S12a).

To recover the sign, compare mirrored output bins after saturation. For $\omega>0$ the two causal amplitudes are $G_{*,\pm}=M\e^{\ii(\delta\pm\phi)}$ with $M=|c_\delta|\Gamma(\eta)\omega^{-\eta}$. Although their real parts $\pi A_\pm\omega^{-\eta}$ differ, the dispersive parts give equal moduli. Emission times interfere in the preparation difference, so Eq.~(\ref{signal}) probes $|H_{\kappa,*}|^2$. Its numerator $M^2$ is the same on both sides. The denominator $1+\kappa\,\mathrm{Re}\,G_{*,\pm}+\kappa^2 M^2/4$ suppresses the side with larger equilibrium weight more strongly. A related denominator occurs in single-channel tunneling, where the numerator instead samples the spectral density~\cite{Dual}.

For $x=\omega t_\kappa$, let $S_\pm(x)$ denote the limiting densities of the two scaled excess plateaus. Taking weak loss in fixed scaled bins before narrowing them gives
\begin{equation}
 \frac{S_+(x)-S_-(x)}{S_+(x)+S_-(x)}
 =\frac{\sin\phi\sin\delta}{\cosh(\eta\ln x)+\cos\phi\cos\delta}.
 \label{contrast}
\end{equation}
For $A_+>A_-$ one has $\delta<0$, so the negative-frequency bin carries the larger excess, $S_->S_+$. The absolute contrast peaks at $x=1$ for unequal weights. The balanced gas has zero leading contrast. Section S12b relates this effect to the marginal band edge of a single-particle trap~\cite{Trap,Krap}.

A second rate removes the need to match gains on opposite sides. With $r(x)=S_+(x)/S_-(x)$ and $q=a^{1/\eta}$, the ratio of positive-to-negative excess ratios measured in the same bins at $a\kappa$ and $\kappa$ tends to $r(x/q)/r(x)$. For unequal weights it crosses unity at $|\omega|=1/\sqrt{t_\kappa t_{a\kappa}}$. Sections S12c and S22b--S22c give finite-resolution bounds and a model check (Fig.~S2).

\emph{Comparing two loss rates.}---For a symmetric threshold at $t=u t_\kappa$, the ratio $Y_{a\kappa}(t)/Y_\kappa(t)$ tends to $a^p\mathcal A_0(qu)/\mathcal A_0(u)$. It decreases from $a$ to $a^p$ because the logarithmic slope of $\mathcal A_0$ decreases strictly. At $\eta=7/8$ and $a=4$, the weaker count reaches $98.36\%$ of its plateau at $u=2$, yet the inferred exponent is $8.35\%$ above $1/7$. At $u=4$ the bias falls to $0.70\%$ (Sec.~S19).

A full time scan provides a consistency check even with unequal weights. At fixed $\kappa$, Frullani's integral~\cite{Frullani} gives $\int_0^\infty[-\ln D(t)]\,\dd t/t=(\ln4)\ln[4P_b(\kappa)/P_b(4\kappa)]$. The two limits of the rate ratio determine this signed integral. It tends to $(1-p)(\ln4)^2$ as loss weakens. The doubling test needs a shorter time window (Sec.~S19a).

\emph{Spin coherence and resolution.}---At strong repulsion $1-7p\sim(72\ln2/7\pi^2)E_s/E_F$ (Sec.~S15). Both gates must fit below $t_{\rm max}=\min\{\hbar/(k_{\rm B}T),L/v_c,(v_c\delta k)^{-1},\tau_{\rm life}\}$ for propagation length $L$ and momentum width $\delta k$. At $\gamma=200$ and $T/T_F=10^{-3}$ the isothermal estimate of $K_c$ shifts by only five parts per million, yet the thermal time is just $64.4\hbar/E_s$ (Secs.~S16--S18b). The gates $0.01t_\kappa$ and $4t_\kappa$ span a factor of $400$. Even the doubling test can be demanding. Imposing $4\hbar\kappa/E_s\le0.1$ and $P_b(4\kappa)\le0.1$ requires $4s_\kappa\gtrsim525\hbar/E_s$ at $\gamma=200$ and $4s_\kappa\gtrsim630\hbar/E_s$ at $\gamma=30$, both beyond the respective thermal times at this temperature (Sec.~S20d).

\onecolumngrid
\clearpage
\input{sm}
\end{document}

%% file: sm.tex
\makeatletter
\def\ps@suppl{%
  \def\@oddhead{\small\itshape Single-orbital loss at a Fermi point\hfil\normalfont\small Supplemental Material\hspace{1.5em}\thepage}%
  \let\@evenhead\@oddhead\let\@oddfoot\@empty\let\@evenfoot\@empty}
\makeatother
\pagestyle{suppl}
\newcommand{\norm}[1]{\lVert #1\rVert}
\newcommand{\ac}[2]{\{#1,#2\}}
\newcounter{smsec}
\newcommand{\sect}[1]{\stepcounter{smsec}\pdfbookmark[1]{#1}{smsection.\arabic{smsec}}\par\addvspace{8pt}\noindent{\large\bfseries #1\par}\nobreak\medskip}
\renewcommand{\paragraph}[1]{\par\addvspace{7pt}\noindent\textbf{#1}\enspace\ignorespaces}
\setcounter{equation}{0}
\renewcommand{\theequation}{S\arabic{equation}}
\renewcommand{\theHequation}{supp.\arabic{equation}}
\raggedbottom
\fontsize{10.8pt}{13.6pt}\selectfont
\setlength{\parindent}{1.3em}
\setlength{\parskip}{2pt}
\setlength{\abovedisplayskip}{7pt}
\setlength{\belowdisplayskip}{7pt}
\newcommand{\nexts}[1]{\clearpage\sect{#1}}
\newcommand{\tr}{\mathrm{Tr}}
\newcommand{\one}{\mathbf 1}
\newcommand{\cA}{\mathcal A}
\newcommand{\cB}{\mathcal B}
\newcommand{\cK}{\mathcal K}
\newcommand{\cT}{\mathcal T}
\hypertarget{supplement}{}
\pdfbookmark[0]{Supplemental Material}{suppl}
\begin{center}
{\large\scshape Supplemental Material}\\[6pt]
{\Large\bfseries Universal Relation between Growth and Plateau Exponents\\[1pt]for Single-Orbital Loss at a Fermi Point}\\[6pt]
{\normalsize Daoguang Li, Yansheng Liu, Mingdi Xu, and Lei Pan}\\[2pt]
{\small\itshape School of Physics, Nankai University, Tianjin 300071, China}\\[1pt]
{\small\href{mailto:panlei@nankai.edu.cn}{panlei@nankai.edu.cn}}
\end{center}

\noindent The plateau $P_b(\kappa)$ refers to a fixed detection band with filter amplitude $b(\omega)$, and $P_1(\kappa)$ to broadband detection ($b\equiv1$). We use $\beta$ for the growth exponent in time and $p$ for the plateau exponent in loss rate. Appendix~A (Secs.~A1--A9) treats the continuum limit and uses $\beta_T$ for inverse temperature.

\sect{S1. Hamiltonians and the non-Hermitian perturbation}
With $\hbar=1$ and frequencies measured from the chemical potential $\mu_{\rm ch}$, fermions with internal states $\sigma,\sigma'$ in an interval of length $\ell$ have Hamiltonian
\begin{align*}
 H_{\rm g}&=\sum_\sigma\int\dd x\,\psi_\sigma^\dagger(x)
  \left(-\frac{\partial_x^2}{2m_{\rm at}}-\mu_{\rm ch}\right)\psi_\sigma(x)\\
 &\quad+\frac12\sum_{\sigma\sigma'}\int\dd x\,\dd y\,U_{\sigma\sigma'}(x-y)
 \psi_\sigma^\dagger(x)\psi_{\sigma'}^\dagger(y)\psi_{\sigma'}(y)\psi_\sigma(x).
\end{align*}
The real potential satisfies $U_{\sigma\sigma'}(r)=U_{\sigma'\sigma}(-r)$. Antisymmetry eliminates the contact term for polarized fermions, for which we consider a finite range (A1). In a balanced mixture, the choice $U_{\uparrow\downarrow}=U_{\downarrow\uparrow}=g_{\rm 1D}\delta(r)$ with $g_{\rm 1D}>0$ and zero diagonal entries defines the repulsive Yang--Gaudin gas (A2--A9). In S21 we compare the gas with the half-filled spinless chain
\begin{equation*}
 H_{\rm lat}=-J\sum_j(c^\dagger_{j+1}c_j+\mathrm{H.c.})
   +V\sum_j(n_j-\tfrac12)(n_{j+1}-\tfrac12),\quad J>0,\quad 0<V<2J .
\end{equation*}
For either number-conserving Hamiltonian $H_0$, the loss port couples to one normalized orbital
\begin{equation*}
 d=\int\dd x\,w(x)\psi_\sigma(x),\quad \int\dd x\,|w(x)|^2=1,
 \qquad\text{or}\qquad d=\sum_jw_jc_j,\quad \sum_j|w_j|^2=1
\end{equation*}
with $d^2=0$ and $\{d,d^\dagger\}=1$. In Secs.~S1--S8, $n=d^\dagger d$ is the orbital occupation projector. Sections S14--S18 use $n$ for the total line density. We prepare the orbital in a stationary, gauge-invariant gas and count atoms transferred to an empty reservoir.

In the notation of Refs.~[1,2,9] the non-Hermitian Hamiltonian and vacuum Langevin correlations are
\begin{align}
 H_{\rm NH}(s)&=H_0-\ii\gamma_{\rm loss} O^\dagger O+O^\dagger\xi(s)+\xi^\dagger(s)O,\qquad
 O=d\ \text{or}\ d^\dagger,\\
 \av{\xi(s)\xi^\dagger(s')}_{\rm in}&=2\gamma_{\rm loss}\delta(s-s'),\qquad
 \av{\xi^\dagger(s)\xi(s')}_{\rm in}=\av{\xi(s)\xi(s')}_{\rm in}=0 .
\end{align}
We use the rate convention for the bosonic bath in Ref.~[2], Supplemental Material I, Eqs.~(S6)--(S9) and (S15)--(S21) of the public version. For fermions, each transfer changes the parity of the gas. A reservoir field $\xi$ that anticommutes with the odd gas fields preserves total parity in the exchange [3].

Independent incident modes represent a reservoir with a flat spectrum over the relevant band, with the coherent shift absorbed into $H_0$. The It\^o prescription evaluates the fields just before each exchange and includes the same-branch noise contraction in the drift $-\gamma_{\rm loss}O^\dagger O\,\dd s$ of the propagator (Sec.~S2).

\nexts{S2. From fermion noise to the trace-preserving generator}
Each interval of width $\dd s$ carries an independent fermionic mode $c_{\rm in}$ with $\ac{c_{\rm in}}{c_{\rm in}^\dagger}=1$. Its state is diagonal in occupation, with probabilities $1-f(s),f(s)$ for piecewise continuous $0\le f\le1$. With $\dd B_s=\sqrt{\dd s}\,c_{\rm in}$ and $\kappa=2\gamma_{\rm loss}$ the vacuum noise satisfies $\xi(s)\dd s=\sqrt\kappa\,\dd B_s$. A number-conserving exchange followed by propagation under $H_0$ gives the step
\begin{equation}
 U_s=\e^{-\ii H_0\dd s}\e^{-\ii\sqrt{\kappa} V_s},\qquad
 V_s=d^\dagger\dd B_s+\dd B_s^\dagger d .
\end{equation}
An empty incident mode gives $O=d$. For a filled mode, the hole vacuum $c_{\rm h}=-c_{\rm in}^\dagger$ gives the same exchange with $O=d^\dagger$ because $d c_{\rm h}+c_{\rm h}^\dagger d^\dagger=d^\dagger c_{\rm in}+c_{\rm in}^\dagger d$. For arbitrary filling,
\begin{equation*}
 \av{\dd B_s^\dagger \dd B_s}=f(s)\dd s,\qquad
 \av{\dd B_s \dd B_s^\dagger}=[1-f(s)]\dd s,\qquad
 \ac{\dd B_s}{\dd B_s^\dagger}=\dd s.
\end{equation*}
Anticommutation gives $V_s^2=\dd s[n(1-c_{\rm in}^\dagger c_{\rm in})+(1-n)c_{\rm in}^\dagger c_{\rm in}]$. Moving the bath fields past an even system observable $X$ and contracting them gives
\begin{align*}
 \av{V_s^2}_{\rm in}&=[(1-f)n+f(1-n)]\dd s,\\
 \av{V_s X V_s}_{\rm in}&=[(1-f)d^\dagger Xd+f dXd^\dagger]\dd s .
\end{align*}
Since $\av{V_s}_{\rm in}=0$, the leading corrections to $U_s^\dagger XU_s$ come from the two contractions above. The second-order terms on the two branches multiply $X$ from the left and right by $-\kappa\av{V_s^2}_{\rm in}/2$, while the first-order terms on opposite branches give $\kappa\av{V_s X V_s}_{\rm in}$. For $X$ in the domain of the free generator,
\begin{align*}
 \frac{\av{U_s^\dagger XU_s}_{\rm in}-X}{\dd s}
 &=\ii[H_0,X]+\kappa(1-f)\D^\dagger[d]X+\kappa f\D^\dagger[d^\dagger]X+o(1),\\
 \D^\dagger[O]X&=O^\dagger XO-\tfrac12\ac{O^\dagger O}{X}.
\end{align*}
For vacuum input the It\^o propagator $\e^{-\ii H_0\dd s}[1-\gamma_{\rm loss}O^\dagger O\dd s-\ii\sqrt{\kappa}(O^\dagger\dd B_s+\dd B_s^\dagger O)]$ and its adjoint give the same reduced step through order $\dd s$. At $X=1$ the cross term cancels the two drift terms, ensuring trace preservation.

With $\D[O]\rho=O\rho O^\dagger-\tfrac12\{O^\dagger O,\rho\}$, the dual evolution of even states at fixed $\kappa$ is
\begin{equation}
 \partial_s\rho=-\ii[H_0,\rho]+\kappa(1-f)\D[d]\rho+\kappa f\D[d^\dagger]\rho .
\end{equation}
The interaction-picture remainder $O((\kappa\dd s)^{3/2})$ per step sums to a vanishing error at fixed observation time. For unbounded $H_0$ we keep its propagation intact in the integral equation, using strong continuity of the interaction-picture fields and dominated convergence in matrix elements. S7 retains the reservoir fermions to evolve odd fields.

\nexts{S3. Two preparations and one loss measurement}
The preparation pulse couples the equilibrium gas to an independent auxiliary fermion $a$ of occupation $i=0$ or $1$ by a number-conserving rotation
\begin{equation*}
 W=\exp[-\ii\varphi(d^\dagger a+a^\dagger d)],\qquad
 W^\dagger d W=d\cos\varphi-\ii a\sin\varphi,\qquad r=\sin^2\varphi>0.
\end{equation*}
Two commutations of $d$ with $d^\dagger a+a^\dagger d$ return $d$, generating the sine and cosine. The difference between the mean gas populations after the pulse is $r$ for any initial filling, with $r=1$ for a full swap. After tracing out the auxiliary, we couple the gas to the vacuum reservoir for time $t$ and count atoms emitted during this interval.

Let $P_t$ multiply by $\one_{[0,t]}$ and let $\mathcal B$ multiply by $b(\omega)$ in the Fourier representation $\widehat f(\omega)=\int\e^{\ii\omega s}f(s)\dd s$ with inverse measure $\dd\omega/(2\pi)$. For the emitted one-particle density matrix $C_i(s,s')=\av{a_{\rm out}^\dagger(s')a_{\rm out}(s)}_i$, extending the collected field by zero outside the gate gives
\begin{equation}
 \av{Q_i(t)}=\tr(\mathcal B P_t C_i P_t\mathcal B^\dagger),\qquad
 Y_b(t)=\frac{\av{Q_1(t)}-\av{Q_0(t)}}{r},\qquad
 P_b=\lim_{t\to\infty}Y_b(t).
\end{equation}
The full notation is $Y_b(t;\kappa)$ and $P_b(\kappa)$, with $\kappa$ suppressed at fixed loss rate. In rate comparisons at a fixed band we abbreviate $Y_b(t;\kappa)$ to $Y_\kappa(t)$. A passive receiver with $|b|\le1$ and vacuum in the unused ports measures the mean by counting all transmitted atoms, including late arrivals. Energy analysis acts on the collected field and leaves the reservoir dynamics unchanged. Broadband detection ($b\equiv1$) integrates the emission rate, while a finite band probes coherence between emission times.

\paragraph{Unprepared controls.}
Starting directly from equilibrium, compare the mean orbital occupations $n_-(t)$ and $n_+(t)$ for permanently empty and filled incident modes. In a system of size $L$, define
\begin{equation*}
 \Delta_{\kappa,L}(t)=n_+(t)-n_-(t),\quad
 j(t)=\kappa n_-(t),\qquad m(t)=\int_0^t j(s)\dd s .
\end{equation*}
If a particle--hole transformation $d\mapsto d^\dagger$ preserves the Hamiltonian and initial state, then $n_+=1-n_-$ and $\Delta_{\kappa,L}=1-2j/\kappa$. Since $\lim_L\Delta_{\kappa,L}=Y_1$ (Secs.~S6 and S8), a single loss current in the unprepared gas determines the bulk broadband contrast. S4 gives the corresponding finite-size constraints.

We first take the bulk limit with an extended orbital at fixed observation time, then cool the contact gas (A9). With the detection band held fixed, the plateau requires $t\to\infty$ at fixed $\kappa>0$ followed by $\kappa\to0$, while the growth law holds for $t\to\infty$ with $t/t_\kappa\to0$. S13b treats a single temporal mode, and S19a--S20d describe experimental controls.

\nexts{S4. Conservation of particles and the momentum sum}
For any jump $l$ the adjoint generator satisfies
\begin{equation*}
 2\D^\dagger[l]O=l^\dagger[O,l]+[l^\dagger,O]l .
\end{equation*}
The commutators $[N,d]=-d$ and $[N,d^\dagger]=d^\dagger$ give $\partial_t\av N_-=-\kappa n_-$ and $\partial_t\av N_+=\kappa(1-n_+)$. On a lattice with $L$ spin orbitals the capacity bound $0\le N\le L$ then implies
\begin{equation*}
 m(t)=\av N_0-\av N_-(t),\qquad
 \kappa\int_0^t [1-\Delta_{\kappa,L}(s)]\dd s
 =\av N_+(t)-\av N_-(t)\le L .
\end{equation*}
At fixed $L$ the bounded lattice generator makes the nonnegative integrand Lipschitz continuous. Repeated excursions above any positive level would force disjoint time intervals of fixed minimum area, exceeding the integral bound. It follows that
\begin{equation*}
 \lim_{L\to\infty}\lim_{t\to\infty}\Delta_{\kappa,L}(t)=1\qquad(\kappa>0).
\end{equation*}
This limit relies on the finite capacity of the lattice and concerns the unprepared controls. A continuum box accommodates arbitrarily many particles. The relation to $Y_1$ in S6 and S8 takes the bulk limit first, the order used in S9--S13. For fixed initial number $N_0$ at finite $L$, the broadband loss count has the distribution of $N_0-N(t)$ since each emission removes one particle.

\paragraph{Opening all orbitals.}
Let $d_q=\sum_j U_{qj}c_j$ with $U$ unitary. The identities $\sum_q d_q\rho d_q^\dagger=\sum_j c_j\rho c_j^\dagger$ and $\sum_q n_q=N$ imply
\begin{equation}
 \partial_t\av N=-\kappa\av N,\qquad \av{N(t)}=\av{N(0)}\e^{-\kappa t}
\end{equation}
for equal loss rates. More generally the probability $p_a$ of $a$ survivors obeys $\dot p_a=\kappa[(a+1)p_{a+1}-ap_a]$, so its generating polynomial $f(z,t)=\sum_a p_a(t)z^a$ satisfies $\partial_t f=\kappa(1-z)\partial_z f$. Solving along characteristics gives $f(z,t)=f(1+(z-1)\e^{-\kappa t},0)$. For fixed initial number $N_0$ the resulting binomial law holds for any number-conserving interaction.

\paragraph{Monitoring several orbitals.}
The response kernel for the control contrast is $K_{kq}(s)=\av{(\D^\dagger[d_q^\dagger]-\D^\dagger[d_q])n_k(s)}$. With $\sum_k n_k(s)=N$, summing over all measured orbitals gives
\[
 \sum_k K_{kq}=1,\qquad \sum_k\av{\D^\dagger[d_q]n_k(s)}=-\av{n_q}.
\]
The second equality includes changes induced in the other orbitals by interactions. Summing separate loss runs reproduces simultaneous loss at first order in $\kappa$, while the next order includes successive actions of different channels.

\nexts{S4a. Linear response and the quasistatic approximation in Ref. [1]}
Write the dissipative coupling $\gamma$ of Ref.~[1] as $\gamma_{\rm loss}$, with $\kappa=2\gamma_{\rm loss}$. For jumps $O_j$ the first insertion of the interaction-picture generator changes an observable $W$ relative to the closed evolution by
\[
 \delta\av{W(t)}=\kappa\sum_j\int_0^t\!\dd s\,
 \left[\av{O_j^\dagger(s)W(t)O_j(s)}_0
 -\tfrac12\av{\{O_j^\dagger(s)O_j(s),W(t)\}}_0\right]+O_t(\kappa^2).
\]
Here $0$ denotes the unperturbed state and dynamics. In Eq.~(4) of Ref.~[1] the two Langevin vertices supply the first term and the drift on both branches supplies the second. The remainder holds at fixed time, for example at finite volume and particle number for loss and density jumps.

For $W=n_k=a_k^\dagger a_k$ in the Bose gas of Ref.~[1], loss jumps $O_j=a_j$ involve four fields, while density jumps $O_j=n_j$ dephase at fixed particle number and involve six. Reference~[1] retained interacting two-point functions and neglected higher irreducible correlations. Equations~(16) and (22) of its Supplementary Information also approximate
\[
 \int\dd\omega\,n_B(\omega)A_k(\omega)\e^{\ii\omega s}
 \simeq n_k(0)\,g_k(s),\qquad
 g_k(s)=\int\dd\omega\,A_k(\omega)\e^{\ii\omega s}.
\]
This second approximation replaces the Bose weight $n_B$ by the mean initial occupation $n_k(0)$ inside the first-order term, with $A_k$ normalized as in Ref.~[1].

\paragraph{Quasistatic evolution.}
Set $X_k=n_k$ for loss and $X_k=n_k-\bar n$ for dephasing at mean filling $\bar n$. With $f_k(s)=|g_k(s)|^2$ and $F_k(t)=\int_0^t f_k(s)\dd s$, the first-order change becomes
\[
 \delta X_k^{(1)}(t)\simeq-\kappa X_k(0)F_k(t).
\]
Replacing $X_k(0)$ by $X_k(t)$ in the time derivative gives the quasistatic evolution of Ref.~[1], Eqs.~(8)--(12),
\[
 \dot X_k(t)=-\kappa f_k(t)X_k(t),\qquad
 X_k(t)=X_k(0)\exp[-\kappa F_k(t)] .
\]
The exponential reproduces the first-order term and assigns all higher coefficients through the quasistatic assumption, starting with $\kappa^2 X_k(0)F_k(t)^2/2$. For simultaneous equal losses the sum rule $\sum_k\delta n_k^{(1)}=-\kappa t\av N_0$ (Sec.~S4) requires $\sum_k n_k(0)F_k(t)=t\av N_0$ if the approximation is used for every orbital. The two preparations in S3 select the return amplitude of a single orbital, whose dynamics we derive in S5--S8.

\nexts{S5. Anticommutators of an extended orbital}
On $L$ sites in dimension $\mathsf d$ assume polynomial volume growth, uniformly bounded even finite-range interactions and $\max_j|w_j|\le c_0/\sqrt L$. Take a stationary, gauge-invariant state with convergent orbital two-point functions. For even local $A,B$ of bounded norm and fixed support size, including charged even operators, assume their connected expectation vanishes uniformly with distance. Algebraic clustering suffices, as does decay of the spatial average of the absolute connected expectation. Keep the interval $[-T,T]$ fixed.

Restricting the Hamiltonian to a ball of radius $R$ about $j$ and applying the fermionic Lieb--Robinson estimate [4] to the boundary terms in Duhamel's formula approximates $c_j(t)$ by an odd operator with error at most $C_T\e^{-\lambda_{\rm LR} R}$. Differences of successive approximations define odd shells $a_{j,r}$ with $\norm{a_{j,r}}\le C_T\e^{-\lambda_{\rm LR} r}$ for some $\lambda_{\rm LR}>0$ after adjusting constants. Disjoint shells anticommute, so at radii $r,q$ the weighted terms in either $\ac{d_t}{d_s^\dagger}$ or $\ac{d_t}{d_s}$ have total norm bounded by
\begin{equation*}
 C'_T L^{-1}\sum_j\sum_{|k-j|\le r+q}\e^{-\lambda_{\rm LR}(r+q)}
 \le C''_T(1+r+q)^{\mathsf d}\e^{-\lambda_{\rm LR}(r+q)} .
\end{equation*}
The bound is summable in $r,q$ uniformly in $L$ for any fixed number of orbitals per site.

\paragraph{Fluctuations.}
Center either anticommutator to form $Z_L$. Truncation at $r,q\le R$ gives $Z_L^{(R)}=L^{-1}\sum_j A_j$, where each $A_j$ is centered, even and supported on a ball of radius at most $3R$, with norm bounded in terms of $R,T$. Splitting the variance at distance $M>6R$ gives
\begin{equation*}
 \av{(Z_L^{(R)})^\dagger Z_L^{(R)}}\le C_{R,T}(2M+1)^{\mathsf d}/L+
 \sup_{|j-k|>M}|\av{A_j^\dagger A_k}| .
\end{equation*}
Taking $L\to\infty$, then $M\to\infty$ and finally $R\to\infty$ makes the variance vanish in both orders of the product. Commuting $Z_L$ through $d_v$ or $d_v^\dagger$ selects overlapping supports and contributes a third weight of order $L^{-1/2}$. The number of overlaps grows at most polynomially in the radii, giving $\norm{[Z_L,d_v^{(\dagger)}]}\le C_T L^{-1/2}$ after summation.

For fixed products $U,V$ of orbital fields, commuting $Z_L$ through $V$ costs $O_T(L^{-1/2})$, while Cauchy--Schwarz and $\norm{UV}\le1$ give $|\av{UVZ_L}|\le\sqrt{\av{Z_L^\dagger Z_L}}$. Inside each such matrix element we may therefore make the replacements
\begin{equation}
 \ac{d_t}{d_s^\dagger}\rightsquigarrow g(t-s)=\lim_L\av{\ac{d_t}{d_s^\dagger}},\qquad
 \ac{d_t}{d_s}\rightsquigarrow 0 .
\end{equation}
Gauge invariance fixes the second mean at zero, and the spatial extent of the orbital suppresses the fluctuations.

\nexts{S6. Mean response at arbitrary loss rate}
Assign a fugacity $z$ to each recycling term in the interaction picture. At order $a$, the ordered time simplex and $\norm d=1$ bound the absolute contribution to a norm-one observable by $[(1+|z|)\kappa T]^a/a!$. This summable majorant permits the S5 substitutions under the integrals and sum. At $z=1$ the bilinear evolution closes on two-point functions.

For $O=d_u^\dagger d_v$ the limiting algebra gives $[O,d_s]=-g(s-u)d_v$ and $[d_s^\dagger,O]=-g(v-s)d_u^\dagger$. The identity in S4 gives
\begin{align*}
 \D^\dagger[d_s]O&=-\tfrac12[g(s-u)d_s^\dagger d_v+g(v-s)d_u^\dagger d_s],\\
 \D^\dagger[d_s^\dagger]O&=\D^\dagger[d_s]O+g(s-u)g(v-s).
\end{align*}
The last term comes from reordering $d_s d_u^\dagger$ and $d_v d_s^\dagger$. At $s=0$ and $u=v=t$ the control kernel of S4 reduces to $|g(t)|^2$, with linear susceptibility $\chi(t)=\int_0^t|g(s)|^2\dd s$.

\paragraph{Backward evolution.}
For $0\le s\le t$ define $h=h_\kappa$ and $x_s$ by
\begin{align}
 h(x)&=g(x)-\frac\kappa2\int_0^x g(x-y)h(y)\dd y,\qquad x\ge0,\\
 x_s&=d_t-\frac\kappa2\int_s^t h(t-v)d_v\dd v .
\end{align}
Since $|g|\le1$, the Volterra series converges on every compact interval. Substitution gives $\ac{x_s}{d_s^\dagger}=h(t-s)$, $\partial_s x_s=(\kappa/2)h(t-s)d_s$ and $x_t=d_t$, so
\begin{equation*}
 \partial_s(x_s^\dagger x_s)=\tfrac\kappa2[h(t-s)^*d_s^\dagger x_s+h(t-s)x_s^\dagger d_s].
\end{equation*}
The derivative cancels the loss adjoint, leaving the source $\kappa|h(t-s)|^2$ in the gain run. Integrating the total derivative of the interaction-picture expectation gives $n_-=\av{x_0^\dagger x_0}$ and $n_+=\av{x_0^\dagger x_0}+\kappa\int_0^t|h(x)|^2\dd x$. Subtraction isolates
\begin{equation}
 \Delta_\kappa(t)=\lim_L\Delta_{\kappa,L}(t)=\kappa\int_0^t|h_\kappa(x)|^2\dd x .
\end{equation}
The centered anticommutators of S5 vanish inside these expectations in the bulk limit at fixed $T$. The linear term follows by replacing $h$ with $g$.

\nexts{S7. Langevin solution for a time-dependent incident occupation}
To form even products in the limiting algebra of S6, we evolve each odd field under the unitary exchange of S2, retaining the reservoir fermions.

In the interaction picture write $V_s=d_s^\dagger\dd B_s+\dd B_s^\dagger d_s$. Since $[AB,C]=A\{B,C\}-\{A,C\}B$ for three odd fields, S5 gives
\begin{equation*}
 [V_s,d_t]=-g(t-s)\dd B_s,\qquad [V_s,\dd B_s]=-d_s\dd s,\qquad
 [V_s,[V_s,d_t]]=g(t-s)d_s\dd s .
\end{equation*}
The second identity uses the filling-independent anticommutator of the incident mode. With $U_{<s}$ the ordered product of earlier exchanges, set $D_s=U_{<s}^\dagger d_s U_{<s}$. The next exchange changes the field at $t$ by the conjugate under $U_{<s}$ of
\begin{equation*}
 \e^{\ii\sqrt{\kappa}V_s}d_t\e^{-\ii\sqrt{\kappa}V_s}-d_t
 =-\ii\sqrt{\kappa}g(t-s)\dd B_s-\tfrac{\kappa}{2}g(t-s)d_s\dd s
 +O((\kappa\dd s)^{3/2}).
\end{equation*}
Since $U_{<s}$ is even and commutes with the new mode, the sum telescopes. As the mesh vanishes the total remainder tends to zero, leaving
\begin{equation}
 D_t=d_t-\frac\kappa2\int_0^t g(t-s)D_s\dd s-\ii\sqrt{\kappa}\int_0^t g(t-s)\dd B_s .
\end{equation}

\paragraph{Causal inversion.}
On positive times let $T_g u=g*u$. The absolutely convergent Volterra series on bounded intervals gives $R_g=(1+\kappa T_g/2)^{-1}=1-\kappa T_h/2$ and $R_gT_g=T_h$ by S6. Applying $R_g$ gives
\begin{equation*}
 D_t=x_0(t)-\ii\sqrt{\kappa}\int_0^t h(t-s)\dd B_s,\qquad
 x_0(t)=d_t-\frac\kappa2\int_0^t h(t-s)d_s\dd s .
\end{equation*}

The system contribution equals the backward field at $s=0$ in S6. Independence and zero input mean remove the cross terms from $\av{D_t^\dagger D_t}$, leaving the contraction $\av{\dd B_s^\dagger\dd B_s}=f(s)\dd s$ in the noise term,
\begin{equation}
 n_f(t)=\av{x_0^\dagger(t)x_0(t)}_0+\kappa\int_0^t |h(t-s)|^2 f(s)\dd s .
\end{equation}
The Langevin noise completes the canonical normalization $\ac{D_t}{D_t^\dagger}=1$ since $\ac{x_0(t)}{x_0^\dagger(t)}=1-\kappa\int_0^t|h(s)|^2\dd s$. Each occupation depends on the initial two-point functions. Their common contribution cancels along every convergent subsequence, leaving a difference determined by $g$ for specified inputs. For $f(s)=\one_{[0,\tau]}(s)$ and $t>\tau$, the excess over permanently empty input is $\Delta_\kappa(t)-\Delta_\kappa(t-\tau)$.

\nexts{S8. The emitted one-particle density matrix}
In the algebra of S5 the rotation of S3 with $0<\varphi\le\pi/2$ acts on $d_s$ as
\begin{equation*}
 W^\dagger d_s W=d_s+(\cos\varphi-1)g(s)d-\ii\sqrt r\,g(s)a ,
\end{equation*}
because $d_s-g(s)d$ anticommutes with $d,d^\dagger,a,a^\dagger$ and commutes with the even generator $G=d^\dagger a+a^\dagger d$. Since $G^3=G$, the pulse is a finite polynomial covered by S5. The inverse in S7 turns the coefficient of $a$ in the evolving field into $-\ii\sqrt r\,h_\kappa(s)$. In the white-noise limit the outgoing field obeys
\begin{equation*}
 \dd B_{{\rm out},s}=\dd B_s-\ii\sqrt\kappa D_s\dd s.
\end{equation*}
The emitted amplitude from $a$ is $-\sqrt{r\kappa}\,h_\kappa(s)$. All other terms agree between runs, and their cross terms with $a$ average to zero. The resulting change in the one-particle density matrix has rank one,
\begin{align}
 P_t(C_1-C_0)P_t&=r\kappa\, |P_t h_\kappa\rangle\langle P_t h_\kappa|,\\
 Y_b(t)&=\kappa\norm{\mathcal B P_t h_\kappa}_2^2,\qquad
 Y_1(t)=\kappa\int_0^t|h_\kappa(s)|^2\dd s=\Delta_\kappa(t).
\end{align}
Here $h_\kappa(s)$ vanishes for $s<0$. The common background cancels in the mean count.

\paragraph{Coherence between emission times.}
For a vacuum emission record $0<s_1<\cdots<s_m<t$, put $s_0=0$. Up to a common sector phase the amplitude is
\begin{equation*}
 \kappa^{m/2}U_0(t,s_m)\left[\prod_{j=m}^{1}d_{s_j}U_0(s_j,s_{j-1})\right]W,\qquad
 U_0(v,u)=\mathcal T\exp\left[-\frac\kappa2\int_u^v d_s^\dagger d_s\dd s\right],
\end{equation*}
with later times on the left. For $C_i(s,s')$ we mark $s$ and $s'$ on opposite branches, including the permutation sign of each insertion among the $m-1$ common times. Expanding the no-jump propagators on both branches and integrating those times in order bounds the absolute contribution by
$\kappa^m\e^{\kappa t}t^{m-1}/(m-1)!$ uniformly in volume, including $s=s'$.

Summability in $m$ permits dominated convergence. On the lattice the bound on $\norm{[H_0,d]}$ in S9 gives equicontinuity and a diagonal subsequence for all word expectations. A2--A9 give convergence directly for the contact gas. In each subsequential limit the substitutions in S5 hold inside ordered products. The exchange of S7 gives the same linear evolution on every time mesh and, by convergence of the series, in continuous time. Every subsequence gives the same contrast because only $g$ and the preparation occupation enter. Integration against the bounded kernel of $\mathcal B^\dagger\mathcal B$ on the gate gives the band count, while the diagonal gives the broadband count.

\nexts{S9. Spectrum, stability and the infinite-time response}
The Lehmann representation gives $g(t)=\int \e^{-\ii\omega t}\dd\mu(\omega)$ for a positive measure of unit mass. On the lattice, $\norm{[H_0,d]}^2$ is bounded by the norm of the anticommutator of $[H_0,d]$ with its adjoint. Only overlapping local terms contribute, giving a volume-independent bound and continuity at the origin. In the continuum the free phase and summable interaction correction in A1 or the spectral tail in A8 give continuity. On $\mathcal H=L^2(\dd\mu)$ let $\Omega$ multiply by $\omega$, set $e(\omega)=1$, and define
\begin{equation*}
 A=-\ii\Omega-\tfrac\kappa2|e\rangle\langle e|,\quad
 G(z)=\int\frac{\dd\mu(\omega)}{z+\ii\omega},\quad
 H_\kappa(z)=\frac{G(z)}{1+\kappa G(z)/2},\qquad \mathrm{Re}\,z>0 .
\end{equation*}
Duhamel's formula gives $h_\kappa(t)=\langle e,\e^{At}e\rangle$ by S6, with Laplace transform $H_\kappa$. For $\xi$ in the domain of $A$, $\partial_t\norm{\e^{At}\xi}^2=-\kappa|\langle e,\e^{At}\xi\rangle|^2$. Integrating and extending to $\xi=e$ by density and strong continuity gives
\begin{equation}
 \Delta_\kappa(t)=1-\norm{\e^{At}e}^2,\quad
 P_1=\lim_{t\to\infty}\Delta_\kappa(t)=\kappa\norm{h_\kappa}_{2,+}^2\le1 .
\end{equation}
Here $\norm{\cdot}_{2,+}$ is the $L^2(0,\infty)$ norm. The broadband plateau $P_1(\kappa)$ is the $b\equiv1$ case of $P_b(\kappa)$ (Sec.~S3). For an arbitrary finite positive measure the bound on $P_1$ becomes $\norm e^2=\mu(\mathbb R)$.

\paragraph{Boundary formula.}
For the original unit-mass measure, write $a=\dd\mu_{\rm ac}/\dd\omega$, $G_\omega=G(0^+-\ii\omega)$ and use the same boundary convention for $H_\kappa$. The limits exist almost everywhere, with $\mathrm{Re}\,G_\omega=\pi a(\omega)$ by the Poisson kernel. Since $\mathrm{Re}\,G\ge0$, we have $\mathrm{Re}\,H_\kappa\ge0$ and $|H_\kappa|\le2/\kappa$. The Poisson formula for the bounded real part gives
\begin{equation*}
 x\,\mathrm{Re}\,H_\kappa(x)=\frac1\pi\int\frac{x^2}{x^2+\omega^2}\mathrm{Re}\,H_\kappa(0^+-\ii\omega)\dd\omega
 \longrightarrow 1\quad(x\to\infty).
\end{equation*}
Here $xG(x)\to1$. By monotone convergence $\int\mathrm{Re}\,H_\kappa(0^+-\ii\omega)\dd\omega=\pi$. Splitting the integrand into $\pi a/|1+\kappa G_\omega/2|^2$ and $\kappa|H_\kappa|^2/2$ and applying Plancherel's identity on the causal half-line gives
\begin{equation}
 P_1=1-\int\frac{a(\omega)\dd\omega}{|1+\kappa G_\omega/2|^2}.
\end{equation}
An absolutely continuous component of positive weight therefore implies $P_1<1$. For a unit pole at zero, $h_\kappa=\e^{-\kappa t/2}$ gives $\Delta_\kappa=1-\e^{-\kappa t}$, fixing the factor of two in the denominator.

As $\kappa\downarrow0$, the integrand approaches $a$ almost everywhere and is bounded by $a$. The broadband plateau therefore tends to the singular spectral weight,
\[
 \lim_{\kappa\downarrow0}P_1=1-\int a(\omega)\dd\omega=\mu_{\rm sing}(\mathbb R).
\]
Moving weight $w$ from an absolutely continuous density at $|\omega|>2\Lambda$ to a pole at $\Omega>2\Lambda$ makes the broadband plateau tend to $w$ if the remaining measure is absolutely continuous. The local spectrum around zero retains its leading laws for the band count (S10--S13) and temporal mode (S13b--S13c).

\nexts{S10. A fixed output band isolates the low-energy threshold}
Take a smooth, real, even transmission amplitude $|b|\le1$ equal to one for $|\omega|\le\Lambda/2$ and zero for $|\omega|\ge\Lambda$. Assume absolute continuity with $a(\omega)\le C|\omega|^{-\eta}$, $1/2<\eta<1$, in $|\omega|<2\Lambda$ and allow arbitrary exterior spectral weight. Denote the restriction to this interval by $\mu_\circ$, retaining its original mass, and its solution at rate $\kappa$ by $h_\circ$. The error in isolating this spectrum satisfies
\begin{equation}
 \sup_{\kappa>0,\ t>0}\norm{\mathcal B P_t h_\kappa-P_t h_\circ}_2\le C_b .
 \label{gate}
\end{equation}
The constant depends on the filter and local spectral bound. Both $|h_\kappa|$ and $|h_\circ|$ are bounded by one by S9.

On $\mathrm{Re}\,z>0$, $|\mathrm{Im}\,z|\le\Lambda$, the exterior frequencies give $|G-G_\circ|\le1/\Lambda$. The identity
\begin{equation*}
 H_\kappa-H_\circ=\frac{G-G_\circ}{(1+\kappa G/2)(1+\kappa G_\circ/2)}
\end{equation*}
transfers the bound to $H_\kappa-H_\circ$ since both denominator factors have modulus at least one. For $(1-b)H_\circ$ on the boundary, use $|H_\circ|\le|G_\circ|$ and split $\mu_\circ$ at $|\omega|=\Lambda/4$. On $|\omega|\ge\Lambda/2$ the inner contribution to $G_\circ$ is bounded by the square-integrable function $1/(|\omega|-\Lambda/4)$. The outer density lies in $L^2$, as does its causal transform by Plancherel's identity. Combining both regions gives $\norm{\mathcal B h_\kappa-h_\circ}_2\le C$.

\paragraph{Gate edges.}
The operator $\mathcal B$ convolves with $\check b$, and the symmetric difference of $[0,t]$ and $[v,t+v]$ has length at most $2|v|$. Minkowski's inequality gives
\begin{equation*}
 \norm{[\mathcal B,P_t]h_\kappa}_2
 \le \int |\check b(v)|\sqrt{2|v|}\dd v <\infty .
\end{equation*}
Together these estimates establish (\ref{gate}), including its extension to $g,g_\circ$ at $\kappa=0$ by continuity of the Volterra series at fixed $t$. In terms of counts,
\begin{equation*}
 \left|\sqrt{Y_b(t)}-\sqrt\kappa\norm{P_t h_\circ}_2\right|\le C_b\sqrt\kappa,\qquad
 Y_{b,\rm lin}(t)=\kappa\norm{\mathcal B P_t g}_2^2 .
\end{equation*}
For $\kappa>0$ the $L^2(0,\infty)$ bound in S9 allows us to take $t\to\infty$ and obtain
\begin{equation}
 P_b=\frac{\kappa}{2\pi}\int |b(\omega)|^2
 \frac{|G_\omega|^2}{|1+\kappa G_\omega/2|^2}\dd\omega,\qquad
 0\le Y_b(t)\le\Delta_\kappa(t)\le1 .
\end{equation}
Interference at the gate edges can produce fringes even though the limiting curve in S12 increases monotonically.

\paragraph{Two separated thresholds.}
For comparison, let a unit absolutely continuous spectrum have two symmetric edges with the same $\eta$ and be square integrable away from them. Choose disjoint smooth bands $b_1,b_2$, each equal to one near its edge, and shift the frequency origin separately in each calculation. The omitted part of the broadband plateau is
\[
 P_1-P_{b_1}-P_{b_2}
 =\frac{\kappa}{2\pi}\int(1-|b_1|^2-|b_2|^2)|H_\kappa(0^+-\ii\omega)|^2\dd\omega=O(\kappa).
\]
For each edge, restrict the singular part to a smaller interval strictly inside the region $b_j=1$. Its transform is bounded on the remaining frequencies by the gap and decays as $1/|\omega|$ at infinity. The rest is in $L^2$ by Plancherel, and $|H_\kappa|\le |G|$. As $p<1$, both edges enter the leading broadband coefficient additively, while a single band retains only its own contribution (Secs.~S11--S12).

\nexts{S11. Controlling spectral corrections over the entire time axis}
Here and in Sec.~S12, $\Delta_\kappa$ and $P_1$ denote the unfiltered response and plateau for the input measure, which can be the restricted $\mu_\circ$ of Sec.~S10. Assume a finite absolutely continuous measure with
\begin{equation*}
 a(\omega)=a_*(\omega)[1+o(1)],\quad a_*(\omega)=A_0|\omega|^{-\eta}\quad(\omega\to0),\quad
 \tfrac12<\eta<1,\qquad p=1/\eta-1 .
\end{equation*}
Require $a\in L^{1+s}$ outside each neighborhood of zero for some $p<s\le1$. The restriction in S10 satisfies this condition with $s=1$. For broadband detection it limits competing edges. Define the discrepancy
\begin{equation*}
 d_\kappa=\int_{\mathbb R}\min\{|\delta|,\pi\kappa|\delta|^2\}\dd\omega,\qquad \delta=a-a_* .
\end{equation*}
Substituting $\omega=\kappa^{1/\eta}y$ near zero in fixed microscopic units gives an integrand for $d_\kappa/\kappa^p$ that vanishes for $y\ne0$ in the limit and is bounded by the integrable function $C\min(|y|^{-\eta},|y|^{-2\eta})$. Outside this neighborhood the contribution to $d_\kappa$ is at most $(\pi\kappa)^s\int|\delta|^{1+s}\dd\omega=o(\kappa^p)$ since $\eta(1+s)>1$. Combining the regions gives $d_\kappa=o(\kappa^p)$.

\paragraph{Square-integrable differences.}
The causal convolution $T_g f=g*f$ on $[0,T]$ satisfies
\[
2\mathrm{Re}\langle f,T_gf\rangle=\int|\int_0^T f(t)\e^{\ii\omega t}\dd t|^2\dd\mu\ge0 .
\]
The inverse $R_g=(I+\kappa T_g/2)^{-1}$ is therefore a contraction. For a second return $f$, commutativity of Volterra convolution gives $h_g-h_f=R_gR_f(g-f)$. A real density difference $\delta_0\in L^2$ then satisfies, by Plancherel's identity and reflection,
\begin{equation*}
 \sqrt\kappa\norm{h_g-h_f}_{2,+}\le\sqrt{\pi\kappa}\norm{\delta_0}_2 .
\end{equation*}

\paragraph{A perturbation of small mass.}
For a positive finite measure $\rho$ set $x=\kappa G_\mu/2$ and $y=\kappa G_\rho/2$. Adding $\rho$ to $\mu$ changes the transform by $(2/\kappa)y/[(1+x)(1+x+y)]$. Both denominator factors have modulus at least one, giving $|1+y|\le |1+x+y|+|x|\le 2|1+x+y||1+x|$. The modulus of the change is bounded by $2|H_{\kappa,\rho}|$. In the time domain, Sec.~S9 and Plancherel give a bound $2\sqrt{\rho(\mathbb R)}$ in the norm $\sqrt\kappa\norm{\cdot}_{2,+}$.

On $\pi\kappa|\delta|>1$ replace both densities by their pointwise minimum. The removed masses $m_1,m_2$ contribute at most $2\sqrt{m_1}+2\sqrt{m_2}$ to the error, while the complement contributes at most $\sqrt{d_\kappa-m_1-m_2}$. Cauchy--Schwarz yields
\begin{equation}
 \sup_{t\ge0}|\sqrt{\Delta_\kappa(t)}-\sqrt{\Delta_*(t)}|
 \le\sqrt\kappa\norm{h_\kappa-h_*}_{2,+}\le 3\sqrt{d_\kappa}.
\end{equation}
For the ideal density $a_*$ of infinite mass, impose a common frequency cutoff first. The omitted tails vanish in $L^2$ for $a_*$ and in $L^1$ for $a$, so the estimates above extend to the limit.

\nexts{S12. The crossover function and the plateau exponent}
With $\alpha=1-\eta$ and $\phi=\pi\eta/2$, the positive-frequency integral regularized by $\e^{-\epsilon\omega}$ equals $\Gamma(\alpha)(\epsilon+\ii t)^{-\alpha}$. Adding its conjugate and restoring $A_0$ gives
\begin{equation*}
 g_*(t)=c|t|^{-\alpha},\quad c=2A_0\Gamma(1-\eta)\sin\phi,\qquad
 G_*(z)=c\Gamma(\eta)z^{-\eta}.
\end{equation*}
Since $\eta>1/2$ the singularity at $t=0$ is locally square integrable. Balancing the two terms in the resolvent denominator gives
\begin{equation}
 t_\kappa=[2/(\kappa c\Gamma(\eta))]^{1/\eta},\qquad u=t/t_\kappa,\qquad
 H_{\kappa,*}(z)=\frac{2/\kappa}{1+(zt_\kappa)^\eta}.
\end{equation}
Termwise inversion of the large-$z$ expansion gives a series in $u^\eta$. Deforming the contour around the negative real axis on the principal sheet gives the integral representation,
\begin{align}
 h_*(t)&=\frac{2}{\kappa t_\kappa}F_\eta(u),\qquad
 F_\eta(x)=\sum_{j\ge0}\frac{(-1)^j x^{(j+1)\eta-1}}{\Gamma((j+1)\eta)}
 =x^{\eta-1}E_{\eta,\eta}(-x^\eta),\\
 F_\eta(x)&=\frac{\sin(\pi\eta)}{\pi}
 \int_0^\infty\frac{\e^{-rx}r^\eta\dd r}{1+2r^\eta\cos(\pi\eta)+r^{2\eta}} .
\end{align}
The jump across the cut is $-2\ii r^\eta\sin(\pi\eta)/|1+r^\eta\e^{\ii\pi\eta}|^2$. The positive kernel makes $F=F_\eta$ decreasing, and its transform at zero gives $\int_0^\infty F=1$. For $\cA(u)=\cA_0(u)=\int_0^u F^2$ and $I_\eta=\cA(\infty)$, Plancherel's identity gives
\begin{equation*}
 I_\eta=\frac{1}{\pi\eta}\int_0^\infty\frac{y^{1/\eta-1}\dd y}{(y+\e^{\ii\phi})(y+\e^{-\ii\phi})}
 =-\frac{\cot\phi}{\eta\sin(\pi/\eta)} .
\end{equation*}
For $0<a<1$, partial fractions and $\int_0^\infty y^{a-1}/(y+\zeta)\dd y=\pi\zeta^{a-1}/\sin(\pi a)$ give $\pi\sin[(1-a)\phi]/[\sin\phi\sin(\pi a)]$ for the integral with power $y^{a-1}$. This expression continues to $0<a<2$ through a removable singularity at $a=1$, allowing $a=1/\eta$.

The ideal count $\Delta_*(t)=4\cA(u)/(\kappa t_\kappa)$ is $O(\kappa^p)$ uniformly in time. By S11 the two square roots differ by $o(\kappa^{p/2})$ and their sum is $O(\kappa^{p/2})$. Multiplying these estimates gives
\begin{equation}
 \sup_{u\ge0}\left|\frac{\kappa t_\kappa}{4}\Delta_\kappa(t_\kappa u)-\cA(u)\right|\longrightarrow0,\qquad
 P_1\sim4I_\eta[c\Gamma(\eta)/2]^{1/\eta}\kappa^{p}.
\end{equation}
The supremum controls the plateau even for oscillatory corrections to the microscopic return.

\nexts{S12a. Unequal threshold weights and the emitted spectrum}
Keep the assumptions of S10 and let $a(\pm\omega)=\omega^{-\eta}[A_\pm+o(1)]$ as $\omega\downarrow0$, with $A_\pm\ge0$ and $A_++A_->0$. This includes a one-sided singularity. Write $\phi=\pi\eta/2$, $\lambda=\pi/2-\phi$, and
\[
 c_\delta=\Gamma(1-\eta)(A_+\e^{-\ii\lambda}+A_-\e^{\ii\lambda})
 =|c_\delta|\e^{\ii\delta},\qquad
 \tan\delta=\frac{A_--A_+}{A_-+A_+}\cot\phi,\qquad |\delta|\le\lambda .
\]
For the ideal edge $a_*(\pm\omega)=A_\pm\omega^{-\eta}$, the Fourier convention in S9 gives $g_*(t)=c_\delta t^{\eta-1}$ at $t>0$. Put $t_\kappa=[2/(\kappa |c_\delta|\Gamma(\eta))]^{1/\eta}$. The resolvent in S9 and inversion as a series give
\[
 H_{\kappa,*}(z)=\frac{2/\kappa}{1+\e^{-\ii\delta}(zt_\kappa)^\eta},\qquad
 h_*(t)=\frac{2F_{\eta,\delta}(t/t_\kappa)}{\kappa t_\kappa},\qquad
 F_{\eta,\delta}(u)=\e^{\ii\delta}u^{\eta-1}E_{\eta,\eta}(-\e^{\ii\delta}u^\eta).
\]
Here $|\arg z|<\pi/2$ implies $|\eta\arg z-\delta|\le\pi/2$. The boundary transform is square integrable since $2\eta>1$. In S11 the discrepancy from $a_*$ is $o(|\omega|^{-\eta})$ on each side, including a side with zero leading weight. Use $a-a_*$ as the density discrepancy in S11, reserving $\delta$ here for the phase. The same majorant gives $d_\kappa=o(\kappa^p)$. Combining S10 and S11 yields
\[
 \frac{\kappa\sqrt{t_\kappa}}2\sup_{t>0}\norm{\mathcal B P_t h_\kappa-P_t h_*}_2
 \le\epsilon_\kappa=\frac{\sqrt{\kappa t_\kappa}}2(C_b\sqrt\kappa+3\sqrt{d_\kappa})=o(1).
\]
The scaled count tends to $\int_0^u|F_{\eta,\delta}|^2$ through saturation. The relative estimate in S13 replaces $c^2$ by $|c_\delta|^2$, preserving $\beta=2\eta-1$ and $p=1/\eta-1$. Complex conjugation sends $\delta$ to $-\delta$, so the curve is even in $\delta$. Sections S13a--S13c use equal weights.

The suppression relative to linear response persists for every fixed $u>0$. Write $F=F_{\eta,\delta}$ and $q(x)=\e^{\ii\delta}x^{\eta-1}/\Gamma(\eta)$. Since $F+q*F=q$, on $[0,u]$ one has $\norm q_2^2-\norm F_2^2=2\mathrm{Re}\langle F,q*F\rangle+\norm{q*F}_2^2>0$. The first term is nonnegative by S11 applied to the positive edge measure with a cutoff followed by $L^2_{\rm loc}$ convergence. The second is positive since $(q*F)(x)\sim\e^{2\ii\delta}x^{2\eta-1}/\Gamma(2\eta)$ at zero.

\paragraph{Resolving the sign.}
Split the transmitted excess plateau into $P_{b,\pm}$ at positive and negative frequencies. With $x=|\omega|t_\kappa>0$, the densities $|\kappa b(\pm x/t_\kappa)H_\kappa(0^+\mp\ii x/t_\kappa)/2|^2/(2\pi)$ of $\kappa t_\kappa P_{b,\pm}/4$ converge in $L^1(\dd x)$ to
\[
 S_\pm(x)=\frac{1}{2\pi[1+2x^\eta\cos(\phi\pm\delta)+x^{2\eta}]},\qquad
 \frac{\kappa t_\kappa}{4}P_{b,\pm}\longrightarrow
 \frac{\sin[p(\phi\pm\delta)]}{2\eta\sin(\pi p)\sin(\phi\pm\delta)} .
\]
The sign follows from the detector phase $\e^{+\ii\omega t}$ in S3. Plancherel and Cauchy--Schwarz give a combined $L^1$ error at most $\epsilon_\kappa(2\norm{F_{\eta,\delta}}_{2,+}+\epsilon_\kappa)$, valid for arbitrary bins after the smooth filter. Integration with $y=x^\eta$ gives the stated limits by S12. Each integral increases strictly with its angle in $(0,\pi/2]$. The larger excess therefore occurs on the side with smaller equilibrium weight. For known $\eta$ the plateau ratio determines the relative weights uniquely.

Taking the weak-loss limit at fixed mirrored bins in $x$, then narrowing them around $x$, gives
\[
 \frac{S_+(x)-S_-(x)}{S_+(x)+S_-(x)}
 =\frac{\sin\phi\sin\delta}{\cosh(\eta\ln x)+\cos\phi\cos\delta}.
\]
For unequal weights the absolute contrast peaks uniquely at $x=1$. Its maximum over $|\delta|\le\lambda$ is $\sin(\pi\eta)/[2+\sin(\pi\eta)]$, attained for a one-sided threshold. For $\eta=7/8$ and $A_-=0$, the peak contrast is $-0.16061$ and the contrast integrated over the two half bands is $-0.10206$. Absolute contrasts need relative calibration. Sections S12b and S12c explain the sign and a test using two loss rates.

\nexts{S12b. Why the weaker equilibrium side emits the larger excess}
The detector collects a time record starting at the preparation pulse. To fix its frequency convention, take $g(t)=\e^{-\ii\Omega t}$. The detector phase $\e^{+\ii\omega t}$ of S3 gives $|H_\kappa(0^+-\ii\omega)|^2=[(\kappa/2)^2+(\omega-\Omega)^2]^{-1}$. A pole at $+\Omega$ therefore emits a line at $+\Omega$. Negative frequencies below refer to detunings below the chemical potential. An empty output channel must accept atoms on both sides of this reference.

For $\omega>0$ and $\sigma=\pm1$ define $G_\sigma=G(0^+-\ii\sigma\omega)$. The causal integral gives, at almost every frequency in the band,
\[
 G_\sigma=\pi a(\sigma\omega)+\ii\,{\rm PV}\int
          \frac{\dd\mu(\nu)}{\sigma\omega-\nu},\qquad
 \frac{\dd P_{b,\sigma}}{\dd\omega}
 =\frac{\kappa|b(\sigma\omega)|^2}{2\pi}
 \frac{|G_\sigma|^2}{1+\kappa\pi a(\sigma\omega)+\kappa^2|G_\sigma|^2/4}.
\]
Here the derivative denotes the positive density in the absolute detuning. The first equation follows from the Poisson kernel and its harmonic conjugate. The second follows by squaring the resolvent in S9. In particular the measured quantity is a difference of output populations for two preparations. Its numerator contains the full complex amplitude because emission times interfere within that difference (S8).

For the ideal edge, take $z\to0^+-\ii\sigma\omega$ in $G_*(z)=c_\delta\Gamma(\eta)z^{-\eta}$. With $M=|c_\delta|\Gamma(\eta)\omega^{-\eta}$,
\[
 G_{*,\sigma}=M\e^{\ii(\delta+\sigma\phi)},\qquad
 |G_{*,\sigma}|=M,\qquad
 M\cos(\phi+\sigma\delta)=\pi A_\sigma\omega^{-\eta}.
\]
The last equality also follows by inserting $c_\delta$ and using the reflection formula. Thus the in-phase part can be smaller on one side while the dispersive part is larger. Even for $A_-=0$, the negative side has a purely imaginary return of modulus $M$. The extra atom was prepared by a swap into an orbital with a distribution of energies. The sudden opening of a broadband port permits this transient to radiate below the edge. A stationary probe injecting particles of a specified energy would sample different weights.

At matched $|\omega|$, both the numerator and the term quadratic in $\kappa$ are identical for the ideal edge. The cross term $\kappa\,{\rm Re}\,G_{*,\sigma}$ in $|1+\kappa G_{*,\sigma}/2|^2$ is larger on the stronger equilibrium side. This is the effect of the negative drift in the return equation. For $A_+>A_-$ the positive-frequency amplitude is suppressed more strongly, giving $\delta<0$ and $S_+<S_-$. The two denominators differ most in relative terms when $\kappa M/2=1$, or $x=1$. At fixed nonzero detuning the drift correction vanishes as $\kappa\to0$. The assertion for an actual spectrum uses the $L^1$ limit of S12a in scaled bins. Subleading spectral weight may control an individual fixed frequency or a raw count in either preparation.

\paragraph{Related kernels.}
Different edge weights and the associated return phase enter the first-detection problem [20], and a single absorber has the resolvent of S9 [21]. A useful boundary check comes from a unit-hopping chain with a trap of amplitude strength $\Gamma_{\rm tr}$ at the initial site. Equations (3.19)--(3.20) of [22] at zero distance and Eq.~(38) of [23] have integrands $(\Gamma_{\rm tr}+\sqrt{4-y^2})^{-2}$ inside the band and $(\Gamma_{\rm tr}^2+y^2-4)^{-1}$ outside. At $y=2\mp\Gamma_{\rm tr}^2 x/4$, multiplication by $\Gamma_{\rm tr}^2$ and passage to weak trapping give $(1+\sqrt x)^{-2}$ and $(1+x)^{-1}$. At $x=1$ the outside-to-inside contrast is $1/3$. The marginal exponent $\eta=1/2$ has a logarithmic integral and lies outside S12a. A related denominator occurs in single-channel tunneling [24], where the current numerator contains the spectral density. In optical emission [25] a structured second reservoir modifies a radiative line. The mirror comparison here concerns the coherent excess in the very port producing the drift.

\nexts{S12c. A two-rate check of the spectral sign with finite resolution}
Let $N_\sigma(\kappa)$ be the excess count in the positive or negative member of a mirrored pair of frequency bins. Keep their physical detunings fixed between the two rates $\kappa,a\kappa$, with $a>1$. Along the weak-loss sequence choose their absolute frequencies in $[l,h]/t_\kappa$ for fixed $0<l<h$. In a narrow bin centered at $x=|\omega|t_\kappa$, the stronger rate samples $x/q$ with $q=t_\kappa/t_{a\kappa}=a^{1/\eta}$. Write $r(x)=S_+(x)/S_-(x)$. In the plateau limit of S12a, taking weak loss before narrowing the bins gives
\[
 \mathcal Q=\frac{N_+(a\kappa)N_-(\kappa)}{N_-(a\kappa)N_+(\kappa)}
 \longrightarrow\frac{r(x/q)}{r(x)},\qquad
 r(x)=\frac{\cosh(\eta\ln x)+\cos(\phi-\delta)}
             {\cosh(\eta\ln x)+\cos(\phi+\delta)} .
\]
A different constant gain on each side and a common gain at each rate cancel. If $A_+>A_-$, $r$ increases strictly with $|\ln x|$. The limiting ratio is above one for $x<\sqrt q$ and below one for $x>\sqrt q$. Interchanging the weights reverses this ordering. The unique finite crossing for unequal weights is at $|\omega|=1/\sqrt{t_\kappa t_{a\kappa}}$. Equal leading weights give unity throughout (Fig.~S2).

\paragraph{Finite bins.}
Set $k_\sigma=\cos(\phi+\sigma\delta)\ge0$ and $y=x^\eta$. The stronger-to-weaker ratio of densities per unit physical frequency is $R_\sigma(x)/a$ with
\[
 R_\sigma(x)=\frac{S_\sigma(x/q)}{S_\sigma(x)}
 =\frac{1+2k_\sigma y+y^2}{1+2k_\sigma y/a+y^2/a^2},\qquad
 \frac{R_+(l)}{R_-(h)}\le\mathcal Q_\infty\le\frac{R_+(h)}{R_-(l)} .
\]
The derivative numerator in $y$ is $2[k_\sigma(1-a^{-1})+y(1-a^{-2})+k_\sigma y^2(a^{-1}-a^{-2})]>0$. Each rate ratio is a positive weighted average, proving the bounds for the limiting plateau even with a fixed efficiency profile on each side. The profile must be the same at both rates up to separable gains, bounded and with nonvanishing integrated sensitivity in each scaled bin. Differential backgrounds must be subtracted.

\paragraph{Finite gates.}
Write $F_0=F_\eta$ and $F=F_{\eta,\delta}$. The inverse transform of S12a has no pole on the principal sheet since $\pi\eta+|\delta|<\pi$. The jump across the cut gives
\[
 \begin{aligned}
 F(s)&=\frac{\sin(\pi\eta)}{\pi}\int_0^\infty
 \frac{\e^{-rs}\dd r}{\e^{-\ii\delta}r^\eta+2\cos(\pi\eta)+\e^{\ii\delta}r^{-\eta}},\\
 \left|\int_u^\infty \e^{\ii\sigma xs} F(s)\dd s\right|
 &\le B_\delta F_0(u)/x,\qquad
 B_\delta=\frac{1+\cos(\pi\eta)}{\cos\delta+\cos(\pi\eta)} .
 \end{aligned}
\]
The inequality $r^\eta+r^{-\eta}\ge2$ makes the real part of the denominator at least its $\delta=0$ value divided by $B_\delta>0$. Integrating in $s$ gives a factor of modulus $\e^{-ru}/|r-\ii\sigma x|\le\e^{-ru}/x$.

For a common gate $t=u t_\kappa$ put $m(z)=\min_\sigma\sqrt{2\pi S_\sigma(z)}$. Both plateau amplitude moduli decrease with $z$, so relative amplitude errors are at most $\rho_1=B_\delta F_0(u)/[l\,m(h)]$ and $\rho_2=qB_\delta F_0(qu)/[l\,m(h/q)]$. For $\rho_j<1$ multiply the lower bound on $\mathcal Q_\infty$ by $L=\prod_j[(1-\rho_j)/(1+\rho_j)]^2$ and divide the upper bound by $L$. This follows by squaring the amplitude bounds before integration. The $L^2$ estimate in S12a passes these inequalities to scaled finite gates up to $o(1)$ in the ratios.

At $\eta=7/8$, $A_-=0$, $a=4$ and $u=8$, $B_\delta\simeq1.33766$, $F_0(8)\simeq0.00460004$ and $F_0(8q)\simeq0.00013812$. The resulting bounds in the scaling limit are $\mathcal Q>1.039$ for $[0.95,1.05]$ and $\mathcal Q<0.942$ for $q[0.95,1.05]$. These are sufficient conditions for resolving the sign using two windows. The crossing formula itself uses the narrow-bin plateau limit.

\nexts{S13. Growth in time and scaling of the plateau with loss rate}
The first series term gives $F(x)\sim x^{\eta-1}/\Gamma(\eta)$ near zero. For large $x$ the small-$r$ end of the integral in S12 and the reflection formula give $F(x)\sim\eta x^{-1-\eta}/\Gamma(1-\eta)$. Integrating the square,
\begin{align*}
 \cA(u)&\sim \frac{u^\beta}{\beta\Gamma(\eta)^2}\quad(u\downarrow0),\qquad
 \beta=2\eta-1,\qquad \nu=2(1-\eta),\\
 I_\eta-\cA(u)&\sim\frac{\eta^2}{(1+2\eta)\Gamma(1-\eta)^2}u^{-1-2\eta}
 \quad(u\to\infty),\qquad p=\frac{1-\beta}{1+\beta}=\frac{\nu}{2-\nu}.
\end{align*}
The second line describes the scaling limit. At fixed $\kappa$ even a weak additional spectral edge can alter the late-time tail.

\paragraph{Relative accuracy in the growth regime.}
The early signal is small compared with the plateau, so we need a relative bound. At large $T$ set $\lambda=T^{-\eta}$ in fixed units and split $\delta$ as in S11 using $\lambda$ in place of $\kappa$. The large part has mass $o(\lambda^p)$ and the small part has squared $L^2$ norm $o(\lambda^{p-1})$. Their Fourier transforms on $[0,T]$ have $L^2$ norms at most $\sqrt T\,o(\lambda^p)$ and $o(\lambda^{(p-1)/2})$, respectively. Both are $o(T^{\eta-1/2})$ on either frequency half-axis, giving
\begin{equation*}
 T^{1-\eta}g(Tx)\longrightarrow c x^{\eta-1}\quad\text{in }L^2(0,1),\qquad
 \chi(T)\sim c^2T^\beta/\beta .
\end{equation*}
On $[0,T]$, Young's inequality gives $\norm{T_g}\le\norm{g}_{1,[0,T]}=O(T^\eta)$ and S11 gives $\norm{h_\kappa-g}_2\le(\kappa/2)\norm{T_g}\norm g_2$. The relative error vanishes for $T\to\infty$ with $\kappa T^\eta\to0$, so
\begin{equation*}
 \Delta_\kappa(T)\sim\kappa c^2T^\beta/\beta .
\end{equation*}
Here $\chi(T)=\int_0^T|g(s)|^2\dd s$, and the estimates apply in particular to $\mu_\circ$ of S10.

The S10 error relative to the leading square root of the count is $O_b(T^{-\beta/2})$ during growth and $O_b(\kappa^{(1-p)/2})$ at the crossover. Both vanish, giving
\begin{align}
 &Y_b(T)\sim Y_{b,\rm lin}(T)\sim \kappa c^2 T^\beta/\beta
 \quad (T\to\infty,\ T/t_\kappa\to0),\\
 &\sup_{0\le u\le\infty}\left|\frac{\kappa t_\kappa}{4}Y_b(u t_\kappa)-\cA(u)\right|\longrightarrow0 .
\end{align}
At fixed $u>0$ the same rescaling of $g$ gives $Y_{b,\rm lin}(ut_\kappa)\sim\kappa c^2(ut_\kappa)^\beta/\beta$, so both counts vanish with a finite ratio. At switch-on, continuity and $h_\kappa(0)=1$ give $Y_1(t)\sim\kappa t$ and $Y_b(t)\sim\kappa t^2\int|b|^2\dd\omega/(2\pi)$ before algebraic growth begins. At particle--hole symmetry the unfiltered current deficit $\kappa Y_1/2$ carries an additional power of the rate.

\nexts{S13a. Monotonicity of the logarithmic slopes}
Uniform convergence in S13 lets us compare finite gate ratios through the slopes of the limiting curves. Set $\cA=\cA_0$, $F=F_\eta$ and
\begin{equation*}
 \ell(x)=-x F'(x)/F(x),\qquad m(x)=xF(x)^2/\cA(x).
\end{equation*}
Differentiating the series and integral in S12 at positive $x$ gives the limits $1-\eta$ and $1+\eta$ of $\ell$ at zero and infinity, respectively. Near zero,
\[
 \ell(x)=1-\eta+\eta\frac{\Gamma(\eta)}{\Gamma(2\eta)}x^\eta+O(x^{2\eta}).
\]

Write $F(x)=\int_0^\infty \e^{-rx}k(r)\dd r$ with
$k=(\sin\pi\eta/\pi)r^\eta/D_r$ and $D_r=1+2r^\eta\cos(\pi\eta)+r^{2\eta}$. Since $rk(r)\e^{-rx}$ vanishes at both endpoints for $x>0$, integration by parts gives
\begin{equation*}
 [\ell(x)-a]F(x)=\int_0^\infty\e^{-rx}k(r)
 \left[1-a+\eta\,\frac{1-r^{2\eta}}{D_r}\right]\dd r .
\end{equation*}
For $1-\eta<a\le1$ the expression in brackets has numerator, in terms of $y=r^\eta$,
\[
 (1-a+\eta)+2(1-a)\cos(\pi\eta)y+(1-a-\eta)y^2 .
\]
The positive constant and negative quadratic coefficient imply a single sign change from positive to negative at $r=r_a>0$. Multiplying the integral by $\exp(r_a x)$ makes it strictly increasing, since differentiation supplies the factor $r_a-r$ with the sign of the numerator. The endpoint limits of $\ell$ guarantee a unique upward crossing of $a$. At $a=1-\eta$ the numerator is linear with negative slope, so the same argument and the small-$x$ expansion give $\ell>1-\eta$ everywhere. By continuity $\ell$ increases strictly up to $1$ and remains above $1$ thereafter.

\paragraph{Two measured growth factors.}
For $j=1,2$ let $A_j^\sharp(x)=\int_0^x F^j$ and $m_j=xF^j/A_j^\sharp$, so $m_2=m$. Since $xF^j(x)$ vanishes at zero, integrating its derivative gives
\begin{equation*}
 m_j(x)=\frac{\int_0^x[1-j\ell(y)]F^j(y)\dd y}{\int_0^x F^j(y)\dd y},
 \qquad
 \frac{\dd\ln m_j}{\dd\ln x}=1-j\ell(x)-m_j(x).
\end{equation*}
Until $\ell$ crosses $1/j$, the weighted average exceeds its endpoint value $1-j\ell(x)$. Thereafter $m_j>0$ and $1-j\ell\le0$, so each $m_j$ decreases strictly from $1-j(1-\eta)$ to zero. The logarithmic slopes of $\cA=A_2^\sharp$ and $\mathcal M=(A_1^\sharp)^2/x$ (Sec.~S13c) are $m_2$ and $2m_1-1$, which start at $\beta$ and end at zero and $-1$, respectively. For either function $X$ and $h>1$,
\begin{equation}
 \mathcal G_h^X(u)=\frac{X(hu)}{X(u)},\qquad
 \frac{\dd\ln \mathcal G_h^X}{\dd\ln u}=m_X(hu)-m_X(u)<0,\qquad m_X=\frac{\dd\ln X}{\dd\ln u}.
\end{equation}
The band ratio $\mathcal G_h=\mathcal G_h^{\cA}$ falls from $h^\beta$ to one on the limiting curve, while the temporal-mode ratio falls from $h^\beta$ to $1/h$.

\nexts{S13b. A single temporal mode and an integrated spectral criterion}
In the frame rotating at the chemical potential, the normalized temporal mode $f_t(s)=\one_{[0,t]}(s)/\sqrt t$ has fermionic occupation zero or one. Dividing the mean occupation difference in S8 by the preparation probability $r$ gives
\begin{equation}
 Z_\kappa(t)=\frac{\langle f_t,(C_1-C_0) f_t\rangle}{r}
 =\frac{\kappa}{t}\left|\int_0^t h_\kappa(s)\dd s\right|^2
 =\frac{4|J_\kappa(t)|^2}{\kappa t},\qquad
 J_\kappa(t)=\frac\kappa2\int_0^t h_\kappa(s)\dd s .
\end{equation}
Cauchy--Schwarz bounds the occupation contrast by $Z_\kappa(t)\le Y_1(t)\le1$. The peak of this signal probes the integrated spectral weight near the threshold.

Let $\mu_\pm$ be the restrictions of $\mu$ to the open half-axes, with the negative side reflected onto the positive axis. Assume
\begin{equation}
 \mu(\{0\})=0,\qquad
 \mu_\pm((0,w])\sim (A_0/\alpha)w^\alpha,\qquad
 0<\alpha=1-\eta<1/2,\qquad w\downarrow0.
 \label{massin}
\end{equation}
Integrating the density of S11 gives (\ref{massin}), which also permits discrete or singular structure near zero. Given $\mu(\{0\})=0$, the weight asymptotics follow from the imaginary-time addition and removal correlators if
$g_{E,\pm}(\tau)=\int_0^\infty \e^{-\omega\tau}\dd\mu_\pm(\omega)\sim A_0\Gamma(\alpha)\tau^{-\alpha}$ as $\tau\to\infty$.

Rescale the measure to $\nu_t(\dd q)=t^\alpha\mu(\dd(q/t))$. On the positive half-axis the pushforward of $\e^{-q}\nu_t(\dd q)$ under $x=\e^{-q}$ has moments $t^\alpha g_{E,+}((j+1)t)$, $j\ge0$. Their limits equal the moments of the pushforward of $A_0 q^{\alpha-1}\e^{-q}\dd q$. Polynomial approximation on $[0,1]$ gives weak convergence since the zeroth moment controls the mass. The limiting measure gives the boundary of $q\le1$ zero weight, so removing the bounded exponential factor there gives (\ref{massin}) at $w=1/t$. Reflection covers the negative half-axis.

\paragraph{Scaled resolvent.}
Set $C_0=c\Gamma(\eta)$ with $c$ from S12. Finite total mass and (\ref{massin}) imply $\nu_t([-R,R])\le C R^\alpha$ for all $R,t>0$, leading to
\begin{equation*}
 X_t(z)=\frac{G(z/t)}{C_0 t^\eta}=\frac1{C_0}\int\frac{\dd\nu_t(q)}{z+\ii q}
 \ \longrightarrow\ \frac{A_0}{C_0}\int\frac{|q|^{\alpha-1}\dd q}{z+\ii q}=z^{-\eta}
 \qquad(\mathrm{Re}\,z>0).
\end{equation*}
On bounded intervals the distribution functions converge by (\ref{massin}). For $R>2|z|$, each shell $R<|q|\le2R$ contributes at most $C R^{\alpha-1}$. Summing over dyadic shells gives locally uniform convergence in the right half-plane, where S12 evaluates the limiting integral.

\nexts{S13c. Uniform convergence and the global maximum}
For $R\ge1$ the mass bound in S13b gives
\begin{equation*}
 \int_{-R}^R |X_t(1+\ii y)|\dd y\le C R^\alpha\log(\e R).
\end{equation*}
For $|q|\le2R$ the integral of $[1+(y+q)^2]^{-1/2}$ is at most $2\operatorname{arsinh}(R)$. For $|q|>2R$ the bound $4R/|q|$ permits summation over shells as in S13b. Let $\lambda=(t/t_\kappa)^\eta=\kappa C_0t^\eta/2$ and $W=\lambda X_t/(1+\lambda X_t)$. By the definition of $J_\kappa$ in Sec.~S13b, its Laplace transform is $\kappa H_\kappa(z)/(2z)$. Inversion along $\mathrm{Re}\,z=1/t$ gives
\begin{equation}
 J_\kappa(t)=\int_{\mathbb R}\frac{\dd y}{2\pi}\,
 \frac{\e^{1+\ii y}}{1+\ii y}\,W(1+\ii y).
 \label{Jinv}
\end{equation}
Positivity of $\mathrm{Re}\,X_t$ implies $|W|\le\min(1,\lambda|X_t|)\le\lambda^\theta|X_t|^\theta$ for $0<\theta\le1$. By H\"older's inequality the absolute contribution of $R\le|y|\le2R$ is at most
$C_\theta\lambda^\theta R^{-\eta\theta}\log^\theta(\e R)$.
The sum over $R=2^j$, $j\ge0$, converges absolutely, with an additional $O(\lambda^\theta)$ from the central interval. Taking $\theta=1$ and $1/2$ gives
\begin{equation*}
 |J_\kappa(t)|\le C\min(u^\eta,u^{\eta/2}),\qquad
 \frac{\kappa t_\kappa}{4}Z_\kappa(t)\le C'\min(u^{2\eta-1},u^{\eta-1}),\qquad u=t/t_\kappa .
\end{equation*}
Since $1/2<\eta<1$, these bounds on the scaled occupation vanish at the respective endpoints.

On compact intervals of positive $u$, the tails in (\ref{Jinv}) are uniformly negligible and $X_t(z)\to z^{-\eta}$. Combining inversion as in S12 with the endpoint bounds yields
\begin{equation*}
 J_\kappa(u t_\kappa)\to J_0(u)=\int_0^u F(x)\dd x=1-E_{\eta,1}(-u^\eta),\qquad
 \sup_{u>0}\left|\frac{\kappa t_\kappa}{4} Z_\kappa(ut_\kappa)-\frac{J_0(u)^2}{u}\right|\to0 .
\end{equation*}
For $t\to\infty$ with $u\to0$, divide (\ref{Jinv}) by $\lambda$ and use $\theta=1$. The limiting inverse of $z^{-1-\eta}$ at unit time is $1/\Gamma(1+\eta)$, giving $Z_\kappa(t)\sim\kappa c^2t^\beta/\eta^2$. Under the band hypotheses of S10--S13 the ratio $Z_\kappa/Y_b$ thus approaches $\beta/\eta^2=1-p^2$, or $48/49$ at $\eta=7/8$ for calibrated relative gains.

For $\mathcal M(u)=J_0(u)^2/u$, the derivative $\mathcal M'(u)$ has the sign of $N(u)=2uF(u)-J_0(u)$. Since $N(0)=0$, $N(\infty)=-1$ and $N'=F(1-2\ell)$ changes sign once from positive to negative by S13a, $N$ has a unique positive zero $u_m$. For large $u$, $\mathcal M(u)\sim 1/u$. The finite-rate signal is continuous and vanishes at both endpoints. Uniform convergence and the endpoint bounds therefore imply for every global maximizer
\begin{equation}
 t_m/t_\kappa\to u_m,\qquad Z_{\rm max}\sim 4\mathcal M(u_m)/(\kappa t_\kappa),
 \qquad \kappa t_m Z_{\rm max}\to4J_0(u_m)^2 .
\end{equation}
Condition (\ref{massin}) suffices for this peak law. With the additional density hypothesis of S10--S13 the ratio to the band plateau satisfies $Z_{\rm max}/P_b\to\mathcal M(u_m)/I_\eta$.

\nexts{S13d. Stability of the exponents under logarithmic corrections}
Marginal interactions can multiply the spectral weight by a slowly varying factor $L(x)$. In fixed microscopic units take $L$ smooth, positive and bounded away from zero and infinity on bounded intervals, with $\dd\ln L/\dd\ln x\to0$ as $x\to\infty$, for example $L(x)=[\ln(\e+x)]^\zeta$. Integrating the logarithmic derivative outside a compact interval gives
\begin{equation*}
 \frac{L(cx)}{L(x)}\to1 \quad (c>0\text{ fixed}),\qquad
 \frac{L(y)}{L(x)}\le C_\epsilon\max[(y/x)^\epsilon,(x/y)^\epsilon].
\end{equation*}
Choose $0<\epsilon<\min(\eta-1/2,1-\eta)$ and define $t_\kappa$ as the large solution of
\[
 \tfrac{\kappa}{2}c\Gamma(\eta)t_\kappa^\eta L(t_\kappa)=1 .
\]
With $c$ from S12 the left side eventually increases. At fixed $a>0$ the ratio bound confines $t_{a\kappa}/t_\kappa$ between positive constants. Integrating the logarithmic derivative over this bounded range of log times gives $t_{a\kappa}/t_\kappa\to a^{-1/\eta}$.

\paragraph{Band.}
Assume absolute continuity in $|\omega|<2\Lambda$ with $a(\omega)\sim A_0|\omega|^{-\eta}L(1/|\omega|)$ near zero and $a\in L^2$ on $\delta_0<|\omega|<2\Lambda$ for each $\delta_0>0$. The near-zero bound with exponent $\eta+\epsilon<1$ and the outer $L^2$ bound suffice for S10. In S11 compare this restricted density with $A_0|\omega|^{-\eta}L(t_\kappa)$. Setting $y=\omega t_\kappa$ makes the integrand of $\kappa t_\kappa d_\kappa$ equal to $\min(|\kappa\delta|,\pi|\kappa\delta|^2)$, which vanishes in the limit for fixed $y\ne0$. Near the edge its majorant is $C|y|^{-\eta-\epsilon}$ for $|y|\le1$ and $C|y|^{-2\eta+2\epsilon}$ otherwise. Outside a fixed edge neighborhood the contribution is $O(\kappa^2 t_\kappa[1+L(t_\kappa)^2])=o(1)$, so S11 recovers the same normalized curve at the new $t_\kappa$. Repeating the split with $L(t)$ and $\lambda=t^{-\eta}/L(t)$ gives mass $o((\lambda t)^{-1})$ for the large part and squared $L^2$ norm $o((\lambda^2t)^{-1})$ for the small part. As $\kappa/\lambda\to0$ for $t\to\infty$, $t/t_\kappa\to0$, the relative estimate of S13 gives $Y_b\sim\kappa c^2t^\beta L(t)^2/\beta$.

\paragraph{Temporal mode.}
Assume $\mu(\{0\})=0$ and multiply the two weight asymptotics of S13b by $L(1/w)$. Dividing $\nu_t$ and $X_t$ by $L(t)$ gives the same local limit by the ratio bound, with $\nu_t([-R,R])/L(t)\le C R^{\alpha+\epsilon}$ for $R\ge1$. For $R$ comparable to or larger than $t$, this follows from unit mass and $1/L(t)\le C(1+t^\epsilon)$. In S13c the shell bound now has exponent $\eta-\epsilon>0$ and $\lambda=u^\eta L(t)/L(t_\kappa)$. The scaled signal is bounded by $C u^{2(\eta-\epsilon)-1}$ below one and $C u^{\eta+\epsilon-1}$ above one, so the bounds vanish at zero and infinity, respectively. On compact positive intervals of $u$, $\lambda\to u^\eta$ gives the same peak and ratios. The early growth acquires the factor $L(t)^2$ found for the band count.

For either receiver the height ratio at rates $a\kappa$ and $\kappa$ tends to $a^p$, allowing fixed-ratio measurements of the exponent even with logarithmic prefactors.

\nexts{S13e. Matching the linear response to the crossover}
With the convention of Ref.~[1], the contribution of a one-sided edge $A_k(\epsilon_k+x)\propto\Theta(x)x^{-\eta}$ to $g_k(s)$ scales as $\e^{\ii\epsilon_k s}s^{\eta-1}$ because, for $s>0$,
\[
 \lim_{\epsilon\downarrow0}\int_0^\infty x^{-\eta}\e^{-(\epsilon-\ii s)x}\dd x
 =\Gamma(1-\eta)\e^{\ii\pi(1-\eta)/2}s^{\eta-1}.
\]
For a dominant edge with $1/2<\eta<1$, $F_k(t)\propto t^{2\eta-1}$ beyond microscopic times. In S4a this power describes the first-order change in occupation and, under the quasistatic approximation, the stretching exponent. Equation~(19) of Ref.~[1] absorbs a spectral amplitude into $\kappa$, which here denotes the bare loss rate.

For density dephasing with $F_k(t)=F(t)$, weighting the occupation change in S4a by $k^2$ and summing at fixed total number gives the response of $M_2(t)=\sum_k k^2 n_k(t)/\sum_k n_k(t)$,
\[
 \delta M_2^{(1)}(t)\simeq\kappa F(t)[M_{2,\mathrm{flat}}-M_2(0)] .
\]
Here $M_{2,\mathrm{flat}}$ is the second moment of a uniform distribution over the lattice Brillouin zone. Equation~(20) and Fig.~2(a) of Ref.~[1] use the second-moment increment. During broadening its square root scales as $t^{\eta-1/2}$ in the weak-response regime, while the change in root-mean-square width equals the increment divided by $\sqrt{M_2(t)}+\sqrt{M_2(0)}$ for $M_2(0)>0$.

\paragraph{A fixed detection interval.}
With $U_t=\mathcal B P_t$, the two preparations in S8 give $Y_b=\kappa\norm{U_t h_\kappa}_2^2$ and $Y_{b,\rm lin}=\kappa\norm{U_t g}_2^2$. For the equilibrium anticommutator $g$ in S5, the return equation of S6 and $|g|,|h_\kappa|\le1$ from S9 imply $|h_\kappa(s)-g(s)|\le\kappa s/2$. By contractivity of $\mathcal B$,
\[
 |Y_b-Y_{b,\rm lin}|
 \le 2\kappa\sqrt t\,\norm{P_t(h_\kappa-g)}_2
 \le 2\kappa\sqrt t\left(\int_0^t\frac{\kappa^2s^2}{4}\dd s\right)^{1/2}
 =\frac{(\kappa t)^2}{\sqrt3}.
\]
The fixed-time linear coefficient is the squared norm of the filtered amplitude. For broadband detection it reduces to $\int_0^t|g(s)|^2\dd s$. For the symmetric threshold in S11 the estimates of S10 and S13 give
\[
 \norm{U_t g}_2\sim\frac{c}{\sqrt{2\eta-1}}t^{\eta-1/2},\qquad
 Y_b(t)\sim\frac{\kappa c^2}{2\eta-1}t^{2\eta-1}
 \qquad(t\to\infty,\ t/t_\kappa\to0).
\]
After the microscopic and filter resolution times, $\eta=7/8$ gives growth exponents $3/8$ for the norm and $3/4$ for the count. The earlier onset is linear for broadband detection and quadratic for a fixed band (Sec.~S13).

\nexts{S13f. A comparison at the same rate and observation time}
With $(g*g)(s)=\int_0^s g(s-v)g(v)\dd v$, one iteration of the return equation in S6 gives
\[
 h_\kappa(s)=g(s)-\frac{\kappa}{2}(g*g)(s)+r_\kappa(s),
 \qquad |r_\kappa(s)|\le\frac{(\kappa s)^2}{8}.
\]
The remainder bound follows by integrating the estimate for $h_\kappa-g$ in S13e. Interference between the two leading amplitudes gives
\[
 Y_b=Y_{b,\rm lin}-\kappa^2\,\mathrm{Re}\,\langle U_t g,U_t(g*g)\rangle_{L^2}
       +O((\kappa t)^3).
\]
The quasistatic prescription of Ref.~[1] concerned momentum occupations. For comparison, exponentiating the linear count as $1-\exp(-Y_{b,\rm lin})$ would give a second-order coefficient $-\norm{U_t g}_2^4/2$. For a free orbital $g(s)=\exp(-\ii\epsilon s)$, so $g*g=sg$ and the coefficients agree for broadband detection, where S6 gives $Y_1=1-\exp(-\kappa t)$.

\paragraph{Relative correction in the weak-loss limit.}
In the cold bulk limit choose the fixed band of S10 and the threshold of S11. At fixed $0<u=t/t_\kappa<\infty$, substituting $\kappa c\Gamma(\eta)t_\kappa^\eta=2$ in S13 gives, as $\kappa\downarrow0$ with $\beta=2\eta-1$,
\[
 \frac{\kappa t_\kappa}{4}Y_{b,\rm lin}(ut_\kappa)\longrightarrow
 \frac{u^\beta}{\beta\Gamma(\eta)^2},\qquad
 \mathcal R_\eta(u)\equiv\lim_{\kappa\downarrow0}\frac{Y_b(ut_\kappa)}{Y_{b,\rm lin}(ut_\kappa)}
 =\frac{\beta\Gamma(\eta)^2}{u^\beta}\int_0^u F_\eta(x)^2\dd x .
\]
For $q(x)=x^{\eta-1}/\Gamma(\eta)$, the Laplace transforms $z^{-\eta}$ and $(1+z^\eta)^{-1}$ of $q$ and $F_\eta$ imply $F_\eta=q-q*F_\eta$. Positivity in S12 gives $0<F_\eta(x)<q(x)$ for $x>0$. Integrating the squares gives $0<\mathcal R_\eta(u)<1$ at every fixed $u>0$.

Using $F_\eta(x)=q(x)-x^{2\eta-1}/\Gamma(2\eta)+O(x^{3\eta-1})$ from S12 in the limiting ratio yields
\[
 \mathcal R_\eta(u)=1-\frac{2\beta\Gamma(\eta)}{(3\eta-1)\Gamma(2\eta)}u^\eta
 +O(u^{2\eta})\qquad(u\downarrow0).
\]
The ratio approaches one during early growth but reaches $\mathcal R_{7/8}(1)\simeq0.42557$ at the crossover. There $Y_{b,\rm lin}=O(\kappa^{1/\eta-1})\to0$, so a smooth extrapolation $Y_{b,\rm lin}+O(Y_{b,\rm lin}^2)$ with fixed coefficients would give a limiting ratio of one. The finite relative change arises because repeated returns interfere before the count is formed.

\nexts{S14. Low-energy fermion vertex and the two exponents}

For polarized fermions with finite-range repulsion the gapless bulk vertex is the one in S21. Galilean invariance gives $vK=\pi n_{\rm 1D}/m_{\rm at}$ for line density $n_{\rm 1D}$. The regulator in Sec.~A1 can break this symmetry, in which case an equilibrium measurement supplies $K$. Antisymmetry eliminates the two-body contact term for identical fermions.

For the balanced repulsive gas, $k_F=\pi n_{\rm 1D}/2$. The rotation $\varphi_{c,s}=(\varphi_\uparrow\pm\varphi_\downarrow)/\sqrt2$ and the corresponding dual fields give a right mover of either spin squared projections $1/2$ onto both sectors. At the spin-rotation-invariant fixed point $K_s=1$. With the Fermi phase removed and a short-distance cutoff $a_0$, the leading addition correlator is proportional to [5--7]
\begin{equation*}
 (a_0+\ii v_c t-\ii x)^{-a_+}
 (a_0+\ii v_c t+\ii x)^{-a_-}
 (a_0+\ii v_s t-\ii x)^{-1/2},\qquad
 a_\pm=\frac{K_c+K_c^{-1}\pm2}{8}.
\end{equation*}
At imaginary time $\tau>0$ introduce positive Laplace variables $q_+,q_-,q_s$ for the three factors as in S21. Fourier transformation at $k_F$ fixes $q_-=q_++q_s$, giving, up to a positive factor,
\[
 \int_0^\infty\!\!\int_0^\infty
 q_+^{a_+-1}(q_++q_s)^{a_--1}q_s^{-1/2}
 \e^{-2a_0(q_++q_s)-\tau[2v_c q_++(v_c+v_s)q_s]}\dd q_+\,\dd q_s .
\]
Set $y=q_++q_s$ and $q_+=yz$. The angular weight $z^{a_+-1}(1-z)^{-1/2}$ is integrable and the radial power $y^{a_++a_--3/2}$ gives a decay $\tau^{-\alpha}$ with $\alpha=a_++a_--1/2>0$ at finite repulsion. Resolving the excitation energy $2v_c q_++(v_c+v_s)q_s$ gives the density $\propto\omega^{\alpha-1}$ at the fixed point (Sec.~S21a). In the notation of the Letter,
\begin{equation}
 \alpha=\frac{K_c+K_c^{-1}-2}{4},\qquad
 \eta=1-\alpha,\quad \nu=2\alpha,\quad \beta=1-2\alpha,\quad
 p=\frac{\alpha}{1-\alpha}.
\end{equation}
Conjugating the vertex preserves the leading weight at $k_F$. The two preparations in Sec.~S3 remove the initial occupation, which also depends on high-energy spectral weight.

Galilean invariance fixes $K_c=\pi n_{\rm 1D}/(2m_{\rm at}v_c)$. At strong repulsion the ground-state energy per length approaches $\pi^2 n_{\rm 1D}^3/(6m_{\rm at})$ [6,8]. The relation $v_c^2=(n_{\rm 1D}/m_{\rm at})\partial_{n_{\rm 1D}}^2(E/\ell)$ then gives $K_c\to1/2$, $\alpha\to1/8$, and $(\nu,\beta,p)\to(1/4,3/4,1/7)$. The charge projection accounts for the factor of two between the spinful and spinless formulas for $\alpha$. S21a--S21c match the normalized crossover to the spinless chain at each finite gas coupling and in the strong-repulsion limit.

At each finite repulsion the spin scale $E_s$ must exceed $k_{\rm B}T$, $1/t$ and $1/t_\kappa$. Raising the coupling at fixed temperature can drive the gas into the spin-incoherent regime [10]. The vertex calculation uses the lowest harmonic and linear dispersion. Section S13d treats multiplicative logarithms. The closure in Appendix~A (A2--A9) precedes this choice of low-energy spectrum.

\nexts{S15. Ground-state equations for the balanced gas}
Write $m=m_{\rm at}$, $n=n_{\rm 1D}$ and $\mu=\mu_{\rm ch}$ in the thermodynamic equations. Set $c_{\rm B}=mg_{\rm 1D}/\hbar^2$ and $\gamma=c_{\rm B}/n$, reserving $c$ for the return amplitude. In units $\hbar=2m=1$ the contact interaction between unlike spins is $2c_{\rm B}\delta(x)$. At balance the component densities $n/2$ give $k_F=\pi n/2$, $v_F=\pi n$ and $E_F=k_{\rm B}T_F=(\pi n/2)^2$.

At zero magnetic field the spin rapidities fill the real line. Eliminating their density by Fourier transformation gives the two kernels [6]
\begin{equation*}
 R(q)=\frac{1}{\pi c_{\rm B}}\int_0^\infty\frac{\cos(yq/c_{\rm B})}{1+\e^y}\dd y,\qquad
 s(q)=\frac{1}{2c_{\rm B}\cosh(\pi q/c_{\rm B})}.
\end{equation*}
With $(R_Q f)(k)=\int_{-Q}^Q R(k-k')f(k')\dd k'$, the charge equations take the form
\begin{align}
 (1-R_Q)Z&=1,\qquad n=\frac1{2\pi}\int_{-Q}^Q Z(k)\dd k,\qquad
 e_0=\frac1{2\pi}\int_{-Q}^Q k^2Z(k)\dd k,\\
 (1-R_Q)\varepsilon&=k^2-\mu,\qquad \varepsilon(\pm Q)=0,\qquad
 (1-R_Q)D=2k .
\end{align}
The charge root density is $Z/(2\pi)$. Differentiating the dressed energy and integrating by parts using $\varepsilon(\pm Q)=0$ gives $D=\varepsilon'$. At fixed $c_{\rm B}$ the endpoints contribute $Z(Q)/\pi$ to $\partial_Q n$. For the integrand, $(1-R_Q)\partial_Q Z=[R(k-Q)+R(k+Q)]Z(Q)$. By self-adjointness of $R_Q$ this adds $Z(Q)[Z(Q)-1]/\pi$, giving $\partial_Q n=Z(Q)^2/\pi$. The identity $\partial_\mu\varepsilon=-Z$ at the solution and the boundary condition imply $\partial_Q\mu=D(Q)/Z(Q)$. The resulting velocity and charge parameter are
\begin{equation}
 v_c=\frac{D(Q)}{Z(Q)},\qquad K_c=\frac{Z(Q)^2}{2}=\frac{v_F}{v_c}.
\end{equation}
The dressed momentum derivative equals $2\pi$ times the root density, giving a slope $D(Q)/Z(Q)$ at $Q$. Combining the boundary derivatives with $v_c^2=2n\partial_n\mu$ reproduces the Galilean relation $v_c Z(Q)^2=2\pi n$.

\paragraph{Spin velocity.}
At the spin boundary $\lambda\to+\infty$, the derivative of the spin energy and $2\pi$ times the spin density are convolutions of $s$ with $D$ and $Z$, respectively. The exponential tail of $s$ cancels in their ratio. Using the parity of $D$ and $Z$ gives
\begin{equation*}
 v_s=\frac{\int_{-Q}^Q \sinh(\pi k/c_{\rm B})D(k)\dd k}
 {\int_{-Q}^Q \cosh(\pi k/c_{\rm B})Z(k)\dd k}.
\end{equation*}
As a check, integration by parts rewrites the numerator as $-(\pi/c_{\rm B})\int_{-Q}^Q\cosh(\pi k/c_{\rm B})\varepsilon(k)\dd k$.

For $\gamma\gg1$, the expansion $R=\ln2/(\pi c_{\rm B})+O(Q^2/c_{\rm B}^3)$ throughout the charge sea gives $Q=\pi n(1-2\ln2/\gamma+\cdots)$, $Z(Q)=1+2\ln2/\gamma+\cdots$ and $D(k)=2k+\cdots$. Inserting these expressions into the velocity ratio yields $v_s/v_F=2\pi^2/(3\gamma)+O(\gamma^{-2})$. The exponents of S14 then obey
\begin{equation*}
 K_c=\tfrac12+\frac{2\ln2}{\gamma}+O(\gamma^{-2}),\quad
 \beta=\tfrac34+\frac{3\ln2}{\gamma}+O(\gamma^{-2}),\quad
 p=\tfrac17-\frac{96\ln2}{49\gamma}+O(\gamma^{-2}).
\end{equation*}
Eliminating $\gamma$ through $E_s/E_F=2v_s/v_F$ yields the relation between $p$ and the spin energy in the End Matter.
\nexts{S16. Low-temperature correction to the equilibrium parameters}
The ground-state compressibility determines $K_c$. Applying the same conversion to the equation of state measured at low temperature defines an equilibrium estimate $K_\chi(T)$. Restoring units, let $f$ be the Helmholtz free energy per length and $\chi_n=(\partial n/\partial\mu)_{T,g_{\rm 1D}}$ at zero magnetic field. Then
\begin{align*}
 \chi_n^{-1}&=\partial_n^2 f,\qquad
 v_T=\sqrt{n/(m\chi_n)},\qquad
 K_\chi(T)=\frac{v_F}{v_T}=\frac{\pi\hbar}{2}\sqrt{\frac{n\chi_n}{m}} .
\end{align*}
The isothermal stiffness expressed as a velocity $v_T$ approaches $v_c$ on cooling. At finite temperature, response velocities and thermodynamic estimates of $K_c$ can have different corrections.

At fixed finite repulsion in the spin-coherent regime, the two gapless sectors give the free energy [6, Eq.~(49) and Appendix C]
\begin{equation*}
 f=e_0-\frac{\pi(k_{\rm B}T)^2}{6\hbar}\left(\frac1{v_c}+\frac1{v_s}\right)+o(T^2).
\end{equation*}
Each sector contributes the integral of $k_{\rm B}T\ln(1-\e^{-\hbar v|q|/(k_{\rm B}T)})$ over $\dd q/(2\pi)$. We assume that the first two density derivatives of the remainder are also $o(T^2)$ locally at the chosen density. The marginal spin coupling can slow the convergence of the thermal coefficient, which motivates the direct evaluation of $\chi_n$ in S17.

Writing $\tau=k_{\rm B}T/E_F$ and using $e_0''=m v_c^2/n$, two density derivatives at fixed coupling and expansion of the square root give
\begin{equation}
 \frac{K_\chi}{K_c}-1=C_\chi\tau^2+o(\tau^2),\qquad
 C_\chi=\frac{\pi E_F^2}{12\hbar e_0''}
 \left.\partial_n^2\left(\frac1{v_c}+\frac1{v_s}\right)\right|_{c_{\rm B}} .
\end{equation}
At this order $v_T$ has the opposite fractional shift. Keeping $c_{\rm B}$ fixed makes $\gamma=c_{\rm B}/n$ vary with density. The leading term $1/v_s\sim3mc_{\rm B}/(\pi^3\hbar n^2)$ gives $C_\chi=3\gamma/128+O(1)$, so the temperature expansion loses uniformity as $v_s\to0$.

Substituting $K_\chi=K_c+\delta K$ into the zero-temperature formulas of S14 defines $\beta_\chi$ and $p_\chi$. To first order,
\begin{align*}
 \beta_\chi-\beta&=\tfrac12(K_c^{-2}-1)\delta K+O(\delta K^2),\\
 p_\chi-p&=\frac{1-K_c^{-2}}{4(1-\alpha)^2}\delta K+O(\delta K^2).
\end{align*}
These shifts measure sensitivity to thermometry. Thermal rounding acts separately on the correlation function over times of order $\hbar/(k_{\rm B}T)$ (Sec.~S18b).
\nexts{S17. Direct finite-temperature thermodynamic Bethe ansatz}
At zero magnetic field we retain the spin strings and set $\hbar=2m=k_{\rm B}=1$. In terms of $L_T(y)=T\ln(1+\e^{y/T})$, the nested equations [6, Eqs.~(4)--(9)] can be written as
\begin{align}
 \varepsilon(k)&=k^2-\mu-R*L_T(-\varepsilon)-s*L_T(\phi_1),\nonumber\\
 \phi_1&=s*L_T(\phi_2)-s*L_T(-\varepsilon),\nonumber\\
 \phi_j&=s*[L_T(\phi_{j-1})+L_T(\phi_{j+1})],\quad j\ge2,\qquad
 \lim_{j\to\infty}\phi_j/j=0,\\
 \mathcal P&=\frac1{2\pi}\int_{\mathbb R}L_T(-\varepsilon(k))\dd k,\quad
 n=\partial_\mu\mathcal P,\quad \chi_n=\partial_\mu^2\mathcal P .
\end{align}
The convolutions extend over the real line with the kernels of S15, and $\mathcal P$ denotes the equilibrium pressure. At large spin rapidity the driving term vanishes, leaving the solution $\phi_j^\infty=T\ln[j(j+2)]$. We subtract these constants before transforming the spin convolutions and include the resulting term $-T\ln2$ in the charge equation.

To obtain the compressibility directly, we iterate each field $y$ together with $y_\mu$ and $y_{\mu\mu}$. Writing $l=(1+\e^{-y/T})^{-1}$ gives
\begin{equation*}
 (L_T(y))_\mu=l y_\mu,\qquad
 (L_T(y))_{\mu\mu}=l y_{\mu\mu}+l(1-l)y_\mu^2/T .
\end{equation*}
The explicit charge source contributes $-1$ and $0$ to the respective derivatives, while the kernels are independent of $\mu$. After each converged solution we update $\mu\leftarrow\mu+(n_{\rm target}-n)/\chi_n$ until the prescribed density is reached, then evaluate $K_\chi=\pi\sqrt{n\chi_n/2}$.

\begin{center}
\begin{tabular}{@{}rrrrrrr@{}}
\toprule
$\gamma$ & $K_c$ & $v_c/v_F$ & $v_s/v_F$ & $\beta$ & $p$ & $C_\chi$\\
\midrule
30  &0.5464584&1.82997&0.19056&0.81179&0.10388&0.90934\\
100 &0.5139357&1.94577&0.06310&0.77015&0.12985&2.53770\\
200 &0.5069526&1.97257&0.03222&0.76024&0.13621&4.87859\\
\bottomrule
\end{tabular}\par\medskip
\begin{tabular}{@{}rrrrr@{}}
\toprule
$\gamma$ & $K_\chi(10^{-3}T_F)$ & $10^6(K_\chi/K_c-1)$ & $10^6(\beta_\chi-\beta)$ & $10^6(p_\chi-p)$\\
\midrule
30 &0.54645889&0.912&0.585&$-0.357$\\
100&0.51393700&2.558&1.831&$-1.169$\\
200&0.50695507&4.970&3.642&$-2.351$\\
\bottomrule
\end{tabular}
\end{center}
The upper table uses the ground state and the low-temperature expansion. The lower table uses the nested equations at finite temperature. At $\gamma=200$ and $\tau=10^{-3}$ the two approaches give shifts of $4.879$ and $4.970$ parts per million, respectively.
\nexts{S18. Numerical control of the equilibrium input}

At unit density Gauss--Legendre quadrature with the endpoint $Q$ as a zero-weight node gives $D(Q)$ and $Z(Q)$ at each Newton update of $Q$ (Sec.~S15). For $R$, 108 nodes cover $0\le y\le48$, leaving a tail bounded by $\e^{-48}/(\pi c_{\rm B})$. We check $K_c v_c=\pi n$ and the two forms of $v_s$. A centered five-point derivative at fixed $c_{\rm B}$ gives $C_\chi$. Reducing the density spacing from $0.002$ to $0.0015$ and increasing the charge nodes from 40 to 48 changes $C_\chi$ by less than $10^{-6}$ at all three couplings. Bisection of $7p(\gamma)=0.95$ gives $\gamma=185.82$, where $p$ comes within $5\%$ of $1/7$.

\paragraph{Finite temperature.}
By parity the charge grid starts at zero, with breakpoints $Q+\zeta T/D(Q)$ for $\zeta=-40,-12,-4,\allowbreak 4,12,40$ and 26 Gauss--Legendre nodes per interval. The thermal occupation is exponentially small at the final point. For spin rapidity $x=\lambda/c_{\rm B}$ we use spacing $1/20$ on $[-16,16)$. Spin convolutions use the Fourier kernel $1/[2\cosh(q/2)]$, with $q$ conjugate to $x$, and charge--spin convolutions use the rapidity kernel. The recursion retains $M=40$ strings and ends at $\phi_{M+1}=\phi^\infty_{M+1}$.

With $W_j=\phi_j-\phi_j^\infty$, define $A_{ij}=\delta_{i,j-1}+\delta_{i,j+1}$ and a diagonal matrix $\mathsf D_{jj}=1-(j+1/2)^{-2}$ on the retained strings. Adding and subtracting $s*A\mathsf DW$ in the recursion allows us to invert $I-\widehat s\,A\mathsf D$ at each Fourier node by diagonalizing $(\mathsf D)^{1/2}A(\mathsf D)^{1/2}$. The compensating term in the iterated source preserves the fixed point. We require residuals below $2\times10^{-10}$ for the original equations and both chemical-potential derivatives in the chosen units, with $|n-1|<2\times10^{-13}$.

At each coupling in S17 we repeated the calculation at $\tau=0.0005,0.001,0.002$ with 60 strings, spacing $1/24$, half-width 24 and 30 charge nodes per subinterval. Comparing the asymptotic closure and $\phi_{M+1}=T\ln[(M+1)^2-1]$ on this finer grid with the original results gave a maximum change of $2.1\times10^{-10}$ in $K_\chi$. At $\gamma=200$, the ratio of $[e_0-(\mu n-\mathcal P)]/T^2$ to $\pi(1/v_c+1/v_s)/6$ decreased from $1.00745$ to $1.00196$ as $\tau$ fell from $0.002$ to $0.0005$. We also evaluated the pressure at $\mu\pm h$ and $\mu\pm2h$ with $h=0.003$ at $\tau=0.001$. A centered five-point second derivative of the pressure gave $K_\chi$ within $8\times10^{-9}$ of S17 for all three couplings, independently of the propagated derivatives.

For $x_s=E_s/E_F$ with $E_s=\hbar k_F v_s$, Secs.~S15--S16 give $C_\chi x_s^2\sim(\pi^2/32)x_s$ at strong coupling. At fixed small $k_{\rm B}T/E_s$ the leading thermodynamic shift decreases with $x_s$ even as the available temperature range in units of $T_F$ narrows.
\nexts{S18a. Equilibrium calibration and the spin energy}
\begin{center}
 \includegraphics[width=.79\linewidth]{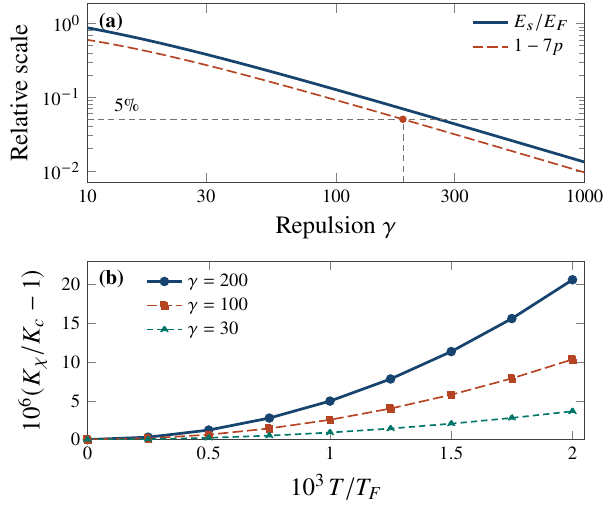}
\end{center}
\noindent\textbf{Figure S1.} Equilibrium scales of the balanced gas. (a) The spin energy and the fractional distance of $p$ from its limiting value decrease with increasing repulsion. (b) Shift of the isothermal estimate of the charge parameter relative to its zero-temperature value at the same interaction. Symbols use the thermodynamic integral equations at fixed density (Sec.~S22).

At strong repulsion S15 yields $1-7p\sim96\ln2/(7\gamma)$ and $E_s/E_F\sim4\pi^2/(3\gamma)$. Their ratio gives the coefficient $72\ln2/(7\pi^2)$ in the End Matter. The full ground-state equations give $1-7p=0.05$ at $\gamma\simeq185.8$. For $\gamma=200$ they yield $K_c=0.50695$, $\beta=0.76024$ and $p=0.13621$. Using the isothermal estimate $K_\chi$ at $T/T_F=10^{-3}$ shifts the predicted $p$ by about $-2.4\times10^{-6}$, much less than the effect of finite repulsion. The double ratio in S19a varies more slowly than $p$ over this range, making it useful for a first test of repeated returns at weaker coupling (Sec.~S20d).

The interacting gas curves in the Letter use the ground-state $K_c$, which can be inferred by extrapolating the isothermal estimate according to S16. The effect of thermal rounding on a time-dependent correlation requires an additional estimate, given in S18b.

\nexts{S18b. Temperature and the observation window}

Let $t_g$ be the longest gate and $g_T$ the equilibrium anticommutator at temperature $T$ after the spatial limit, with cold limit $g_0$. For $X=Y_b$ or $Z_\kappa$, the detection map on amplitudes has norm at most one. The contraction in Sec.~S11 gives
\begin{equation*}
 \sup_{0<t\le t_g}\left|\sqrt{X_T(t)}-\sqrt{X_0(t)}\right|
 \le\sqrt\kappa\,\norm{h_{\kappa,T}-h_{\kappa,0}}_{2,[0,t_g]}
 \le\sqrt\kappa\,\norm{g_T-g_0}_{2,[0,t_g]} .
\end{equation*}
For fixed gates the right-hand side vanishes along the cold subsequence of A9, even for a singular spectral measure. If the largest gate scales as $t_g=U t_\kappa$, the maximum error in the square root of the scaled signal is bounded by
\begin{equation}
 \frac{\kappa\sqrt{t_\kappa}}{2}\norm{g_T-g_0}_{2,[0,U t_\kappa]}
 \le\frac{\sqrt U}{2}\kappa t_\kappa
 \sup_{0\le s\le U t_\kappa}|g_T(s)-g_0(s)|.
\end{equation}
Vanishing of the left side for each fixed $U$ suffices for convergence of the scaled signals. This condition probes time-dependent correlations, while $K_\chi$ measures an equilibrium derivative.

\paragraph{A sufficient spectral condition.}
Set $\vartheta=k_{\rm B}T/\hbar$. Suppose the measure is absolutely continuous on $|\omega|<2\Lambda$ with $a_T(\omega)\le C|\omega|^{-\eta}$ uniformly at low temperature and
\[
 \frac{a_T(\omega)}{A_0|\omega|^{-\eta}}\longrightarrow1
 \quad\text{when}\quad |\omega|\to0,\qquad \vartheta/|\omega|\to0 .
\]
The center may be thermally rounded. For $\kappa\to0$ and $\vartheta t_\kappa\to0$, the bounds in Sec.~S10 are uniform. After rescaling $\omega=\kappa^{1/\eta}y$ in Sec.~S11, pointwise convergence for $y\ne0$ with the same integrable majorant gives the normalized band law up to the plateau. Early growth uses $\vartheta t\to0$. The density bound also gives convergence against compactly supported tests in Sec.~S13b and a uniform mass bound $C R^\alpha$ on rescaled intervals. The shell estimates of Sec.~S13c then give convergence of the temporal peak and the crossings at positive scaled times.

At fixed $T>0$ with a square-integrable density on $|\omega|<2\Lambda$, the inner spectrum has an $L^2$ causal transform and the exterior spectrum contributes a bounded term on the band. Since $|1+\kappa G_\omega/2|\ge1$, dominated convergence in Sec.~S10 gives $P_b/\kappa\to\int|b(\omega)G_\omega|^2\dd\omega/(2\pi)$, a finite coefficient. The two orders of limits therefore have distinct rate dependences.

\nexts{S19. Testing the zero-temperature signal}

For the zero-temperature scaling curve put $Q(x)=x^{\eta-1}/\Gamma(\eta)$, $a_\eta=\Gamma(\eta)/\Gamma(2\eta)$ and $L(u)=u^\beta/[\beta\Gamma(\eta)^2]$. The identity $F=Q-Q*F$ and $0\le F\le Q$ give $Q-Q*Q\le F\le Q$, with $(Q*Q)(x)=a_\eta x^\eta Q(x)$. It follows that
\begin{equation*}
 0\le1-\frac{\cA_0(u)}{L(u)}
 \le \frac{2a_\eta\beta}{\beta+\eta}u^\eta,\qquad
 \frac{u\cA'_0(u)}{\cA_0(u)}\ge\beta(1-a_\eta u^\eta)^2
 \quad(a_\eta u^\eta\le1).
\end{equation*}
After rescaling the Volterra equation to $[0,1]$, $\cA_0(u)/u^\beta=\norm{(I+u^\eta T_Q)^{-1}Q}_2^2$. For $0<\lambda_1<\lambda_2$, $(I+\lambda_2 T_Q)^{-1}(I+\lambda_1 T_Q)$ is a convex combination of the identity and a contraction (Sec.~S11). The norm decreases with $u$, bounding the logarithmic slope above by $\beta$. At $\eta=7/8$ the lower bound limits the relative slope error to $4.2\%$ for $u\le0.01$.
\begin{center}
\begin{tabular}{@{}rrrr@{}}
\toprule
$u$ & $\cA_0(u)/I_\eta$ & $\cA_0(u)/L(u)$ & $u\cA'_0(u)/\cA_0(u)$\\
\midrule
0.01 & 0.06648 & 0.98081 & 0.73312\\
0.10 & 0.33096 & 0.86834 & 0.63059\\
1 & 0.91212 & 0.42557 & 0.18131\\
2 & 0.98356 & 0.27286 & 0.05020\\
3 & 0.99578 & 0.20382 & 0.01562\\
4 & 0.99861 & 0.16473 & 0.00558\\
6 & 0.99974 & 0.12167 & 0.00107\\
\bottomrule
\end{tabular}
\end{center}
The table uses $\eta=7/8$. Since microscopic oscillations can affect pointwise slopes, logarithmic secants over separated gates are preferable. A sufficient window for the stated precision on the scaling curve is $\max(t_{\rm micro},\Lambda^{-1})\ll t\lesssim0.01t_\kappa$. A shorter window favors the crossover test in S19a.

Positivity gives a unique solution of $\cA_0(u_{1/2})=I_\eta/2$. Uniform convergence and the strict increase of the limiting curve control the first half-height time even with finite-time fringes (Sec.~S21c). At $\eta=7/8$, $u_{1/2}=0.2012528$ and $\kappa t_\kappa P_b\to4I_\eta=2.0957542$, so $\kappa P_b t_{1/2}\to0.4217764$ for calibrated counts. A common transfer or detection efficiency cancels in a plot of $Y_b(t)/P_b$ against $t/t_{1/2}$, with predicted shape $\cA_0(u_{1/2}t/t_{1/2})/I_\eta$.

\paragraph{A common gate for a rate sweep.}
Choosing $t\propto\kappa^{-8/7}$ gives the apparent rate power $1/7$ even for continued linear growth. A direct test checks saturation by extending the gate at fixed rate, then scans the rate at a common gate $t_g$. At $\eta=7/8$, doubling the gate from $2t_\kappa$ to $4t_\kappa$ increases the limiting signal by a factor $1.01531$. With $u=t_g/t_\kappa$ the logarithmic slope of the scaling curve is
\begin{equation*}
 \left.\partial_{\ln\kappa}\ln Y^{\rm sc}_b(t_g)\right|_{t_g}
 =p+\frac{u F(u)^2}{\eta\cA_0(u)} .
\end{equation*}
At $\eta=7/8$ the slope exceeds $p$ by $40.2\%$ at $u=2$ and $0.86\%$ at $u=6$. Finite repulsion enters through $\eta$.

For a finite rate ratio $a>1$ the common-time comparison $R_a$ in the End Matter gives
\[
 \frac{\ln R_a(u)}{\ln a}
 =p+\frac{1}{\ln a}\int_u^{a^{1/\eta}u}m(x)\,\frac{dx}{x},\qquad
 m(x)=xF(x)^2/\cA_0(x).
\]
The derivative follows as $a\downarrow1$. For $a=4$ and $\eta=7/8$, the quadrature in S22 gives $R_4(2)=1.239340$ and $R_4(4)=1.220700$, corresponding to plateau exponent estimates $0.154786$ and $0.143855$ with calibrated relative gains.
\nexts{S19a. A comparison using two rates and two gate durations}
For a fixed band write $Y_\kappa(t)=Y_b(t;\kappa)$ and take rate ratio $a>1$ and gate ratio $h>1$. The determinant of any separable signal $f(\kappa)g(t)$ vanishes, including linear response during filter transients. At $t=u t_\kappa$ the ratio $t_\kappa/t_{a\kappa}$ equals $a^{1/\eta}$ for a pure power and tends to it in Sec.~S13d. With $\mathcal G_h(u)=\cA_0(hu)/\cA_0(u)$, Secs.~S13--S13a give, uniformly on compact intervals of positive $u$,
\begin{equation}
 G_\kappa(t)=\frac{Y_\kappa(ht)}{Y_\kappa(t)}\to \mathcal G_h(u),\qquad
 D(t)=\frac{Y_{a\kappa}(ht)Y_\kappa(t)}{Y_{a\kappa}(t)Y_\kappa(ht)}
 \to\frac{\mathcal G_h(a^{1/\eta}u)}{\mathcal G_h(u)}<1 .
\end{equation}
The double ratio returns to one at either endpoint. Plotting it against $G_\kappa$ eliminates $A_0$ and $t_\kappa$. A value below one detects nonseparability, with a free orbital providing a second control (Sec.~S19b).

For $1<g<h^\beta$ there is a unique solution of $\mathcal G_h(u_g)=g$. An independent pilot scan locates a downward crossing $s_\kappa$ of the mean ratio $G_\kappa$ near the crossover. On a compact interval bracketing $u_g$ the limiting curve stays a positive distance from $g$ outside each neighborhood of $u_g$. Continuity and uniform convergence give both existence and convergence of all scaled crossings in that interval. Repeating the scan at each rate gives
\begin{equation}
 \frac{s_{a\kappa}}{s_\kappa}\to a^{-1-p},\qquad
 \frac{Y_{a\kappa}(s_{a\kappa})}{Y_\kappa(s_\kappa)}\to a^p,\qquad
 \kappa s_\kappa Y_\kappa(s_\kappa)\to 4u_g\cA_0(u_g).
\end{equation}
With relative gate gains calibrated, the time ratio requires only the rate ratio. Comparing counts also requires relative gains at the two rates, and the product uses absolute normalization.
\begin{center}
\begin{tabular}{@{}rrrrrrr@{}}
\toprule
$\gamma$ & $u_2$ & $4u_2$ & $D(s_\kappa)$ & $s_{4\kappa}/s_\kappa$ & $4^p$ & $4u_2\cA_0(u_2)$\\
\midrule
30 &0.16625&0.6650&0.59008&0.21647&1.15490&0.13773\\
100&0.13695&0.5478&0.60620&0.20882&1.19723&0.10999\\
200&0.13013&0.5205&0.61065&0.20698&1.20783&0.10364\\
$\infty$&0.12315&0.4926&0.61553&0.20508&1.21901&0.09718\\
\bottomrule
\end{tabular}
\end{center}
Here $a=h=4$ and $g=2$ (requiring $\beta>1/2$), with the last row taken along the spin-coherent limiting sequence. In units of the weaker plateau, the four predicted counts in that row, ordered by rate and then by gate, are $0.37655,0.75311,0.98109,1.20779$. The stronger plateau is $1.21901$ in the same units. Nearby choices $g=1.85$ and $2.15$ give $D=0.61818$ and $0.63014$, respectively, so Fig.~3(a) should be compared at the measured $G_\kappa$.

\paragraph{An endpoint check independent of the curve shape.}
For $a,h>1$ put $R(t)=Y_b(t;a\kappa)/Y_b(t;\kappa)$. The band count is positive for $t>0$ since the gated transform is entire and $h_\kappa(0)=1$. As $D(t)=R(ht)/R(t)$, the product over gates $t_0h^j$ for $-m\le j\le n$ telescopes to $R(t_0h^{n+1})/R(t_0h^{-m})$. Sending $m,n\to\infty$ gives $P_b(a\kappa)/[aP_b(\kappa)]$, which tends to $a^{p-1}$ as loss weakens.
The first limit uses $Y_b(t;\kappa)\sim\kappa t^2\int |b|^2\dd\omega/(2\pi)$ as $t\downarrow0$. The second uses the plateau law, including S12a. For the continuous scan put $f=\ln R$. At fixed rate, translation on the log-time axis gives Frullani's integral [26],
\[
 -\int_{t_-}^{t_+}\!\ln D(t)\frac{\dd t}{t}
 =\int_{t_-}^{ht_-}\!f(t)\frac{\dd t}{t}
 -\int_{t_+}^{ht_+}\!f(t)\frac{\dd t}{t}
 \ \longrightarrow\ \ln h\ln\!\frac{aP_b(\kappa)}{P_b(a\kappa)} .
\]
As $t_-\downarrow0$ and $t_+\uparrow\infty$ the two boundary averages converge separately. Weak loss then gives $(1-p)\ln a\ln h$. The integral is signed. Endpoint convergence suffices even if $D$ crosses unity. Separable gains cancel.

On the symmetric limiting curve $D<1$, so cutting off either end biases the area estimate of $p$ upwards. At $\eta=7/8$ and $a=h=4$, scanning $0.01\le u\le1$ captures $88.65\%$ of the area and gives $p_{\rm app}=0.2401$ from $1-\mathrm{area}/(\ln4)^2$. For $0.001\le u\le2$ the corresponding values are $98.44\%$ and $0.1562$. Including both gates requires a duration span $4u_{\max}/u_{\min}$. Direct quadrature in $\ln u$ and integration over the two end intervals agree within $10^{-9}$.

\nexts{S19b. A test with one temporal mode and a free reference}
For the coherent receiver set $X=\mathcal M$ in S13a. After relative gate calibration we measure
\[
 G_\kappa^Z(s)=Z_\kappa(4s)/Z_\kappa(s),\qquad
 D_Z=G_{4\kappa}^Z(s)/G_\kappa^Z(s).
\]
At the weaker rate the limiting ratio decreases from $4^\beta$ to $1/4$. For $4^\beta>3/2$, as in both liquids, it crosses $3/2$ at a unique scaled gate $u_Z$. Denote the corresponding physical gate by $s_Z$. At the stronger rate the same two durations advance by a factor $4^{1/\eta}$ in scaled time, giving
\begin{equation}
 \mathcal M(4u_Z)=\tfrac32\mathcal M(u_Z),\qquad
 G_{4\kappa}^Z(s_Z)\longrightarrow
 \frac{\mathcal M(4^{1+1/\eta}u_Z)}{\mathcal M(4^{1/\eta}u_Z)} .
\end{equation}
The crossing argument of Sec.~S19a gives $s_Z/t_\kappa\to u_Z$. The ratio $D_Z$ stays below one throughout the limiting curve at positive times. The weak-rate signal rises and the strong-rate signal falls between $s_Z$ and $4s_Z$ for the states in the table. These gates differ from those of the band test.
\begin{center}
\begin{tabular}{@{}lrrrrrr@{}}
\toprule
State & $u_Z$ & $4u_Z$ & $G_{4\kappa}^Z$ & $D_Z$ & $Z_{\max,4\kappa}/Z_{\max,\kappa}$ & $t_{m,4\kappa}/t_{m,\kappa}$\\
\midrule
$\gamma=30$  &0.25863&1.03454&0.49287&0.32858&1.15490&0.21647\\
$\gamma=100$ &0.22970&0.91879&0.51920&0.34613&1.19723&0.20882\\
$\gamma=200$ &0.22285&0.89139&0.52590&0.35060&1.20783&0.20698\\
$\eta=7/8$ &0.21579&0.86317&0.53301&0.35534&1.21901&0.20508\\
Free pole &0.38855&1.55421&0.40035&0.26690&1&0.25\\
\bottomrule
\end{tabular}
\end{center}
The first four rows require only the integrated threshold in S13b. Independent scans locate the maxima, so the two peak ratios in the last columns are independent of the chosen gate ratio and can be measured directly with the temporal receiver.

\paragraph{Two distinct controls.}
A separable response gives $D_Z=D=1$. A free resonant fermion provides a useful second control because it already exhibits saturation. For $\mu=\delta_0$ and $u=\kappa t/2$, S6 yields
\begin{equation*}
 h_\kappa(t)=\e^{-u},\qquad Y_1=1-\e^{-2u},\qquad Z_\kappa=2(1-\e^{-u})^2/u .
\end{equation*}
At fixed $u$, rescaling the Fourier integral in S8 and applying dominated convergence gives the same limiting count as $Y_1$ for a fixed band equal to one near zero. Its doubling point gives $D=0.54784$, and the positive root of $\e^u=1+2u$ locates the free temporal peak.

A reversal or a double ratio below one detects nonseparability. At their respective doubling points the band predictions for $\eta=7/8$ and the free pole are separated by $|\ln(0.61553/0.54784)|\simeq0.1165$. With independent shots, a known reference and negligible calibration error, equal relative errors $\epsilon$ on four count differences give a standard error $2\epsilon$ in $\ln D$ (Sec.~S20b). A separation of three standard errors therefore requires $\epsilon\lesssim0.1165/6\simeq1.94\%$. At $\gamma=30$ the separation is $|\ln(0.59008/0.54784)|\simeq0.0743$, giving $\epsilon\lesssim1.24\%$. A scan of the crossing time with rate provides a second test through $s_{4\kappa}/s_\kappa$ (Sec.~S19a). For the temporal mode compare the peak height and time ratios with $4^p$ and $4^{-1-p}$ predicted by the independently measured $K_c$. The critical peak vanishes at weak loss, whereas a pole of fixed residue at resonance can leave a finite peak.

\nexts{S20. Measuring the low-energy response of the gas}

For the band test, first choose a finite interaction and check the available gate durations against Sec.~S20d. Use the same filter and the same two durations at both rates to measure $D$ (Sec.~S19a). A separate measurement of $G_{4\kappa}=2$ locates the second crossing for the time ratio. The optional temporal mode in Sec.~S20a requires a phase-stable receiver. Both protocols use a common empty port coupled by $\sum_j\Omega_j a^\dagger c_j+\mathrm{H.c.}$ with $\Omega_j\propto w_j$ to select one orbital. One can map $d$ to the port by a number-conserving rotation, apply a local exchange and reverse the rotation [11,12]. These rotations must be fast on microscopic scales. Continuous coupling with the same spatial profile relaxes the timing requirement.

\paragraph{Calibrating the spatial profile.}
At each rate consider a positive one-body loss matrix $\Gamma$ on $M$ addressable orbitals. Initial loss on $|i\rangle$ gives $\Gamma_{ii}$. Choose a bright reference $j$ with $\Gamma_{jj}>0$. For each $i\ne j$ the state $(|i\rangle+\e^{\ii\phi}|j\rangle)/\sqrt2$ has initial rate $(\Gamma_{ii}+\Gamma_{jj})/2+\mathrm{Re}(\e^{\ii\phi}\Gamma_{ij})$. The phases $0,\pi/2$ recover $\mathrm{Re}\,\Gamma_{ij}$ and $-\mathrm{Im}\,\Gamma_{ij}$. These $3M-2$ states determine $v=\Gamma|j\rangle$ and the trace in
\[
 R_j=\Gamma-\frac{vv^\dagger}{\Gamma_{jj}}\succeq0,\qquad
 \norm{R_j}_{\rm op}\le\tr R_j=\sum_i\left(\Gamma_{ii}-\frac{|\Gamma_{ij}|^2}{\Gamma_{jj}}\right).
\]
For $u=\Gamma^{1/2}|j\rangle/\sqrt{\Gamma_{jj}}$ we have $R_j=\Gamma^{1/2}(I-|u\rangle\langle u|)\Gamma^{1/2}$. Zero trace certifies rank one within this subspace. For the intended port $\Gamma_{ik}=\kappa w_i^*w_k$, so $v/\norm v$ fixes the conjugate profile up to phase. Experimental bounds should propagate the uncertainties in the measured entries to an upper limit on the residual trace and test the profile at both rates.

At fixed density, spin and charge Bragg measurements [13] set $v_s$ and $v_c$. The equation of state in Sec.~S16 supplies a second estimate of $K_c$, while the first half-height time fixes $t_\kappa$ for a given spectrum (Sec.~S19).

\paragraph{Resolution in energy and time.}
Center the band on the chemical potential with $t_\kappa^{-1}\ll\Lambda$ and $|\omega|<2\Lambda$ inside the threshold region. Repeating the test with a second symmetric band checks the predicted insensitivity to bandwidth. A uniform transmission-amplitude error $\epsilon$ changes $\sqrt{Y_b}$ by at most $\epsilon\sqrt{Y_1}$ by the triangle inequality.

Let $t_{\rm lo}$ exceed $\Lambda^{-1}$, $\hbar/E_s$ and the remaining microscopic times. Combining the early fit in Sec.~S19 with a relative bias below $1\%$ in the local rate slope at $\eta=7/8$ gives
\begin{equation}
 t_{\rm lo}\ll 0.01t_\kappa,\qquad
 6t_\kappa\ll\min\big\{\hbar/(k_{\rm B}T),\,L/v_c,\,(v_c\delta k)^{-1},\,\tau_{\rm life}\big\}
\end{equation}
For a fourfold rate comparison the longer time falls to $4t_\kappa$ (Sec.~S19). At $\gamma=200$ and $T/T_F=10^{-3}$ the thermal and spin times differ by a factor $64.4$, well below the factors of $600$ and $400$ between these gates. The doubling test needs a factor of four, subject to the absolute time and signal constraints in Sec.~S20d.
\nexts{S20a. Collecting a temporal mode in one auxiliary level}
A separate receiver collects the unfiltered output with a phase reference at the chemical potential. Let $o_j$ annihilate the normalized constant mode in interval $j$ of duration $\Delta$, with $\{o_i,o_j^\dagger\}=\delta_{ij}$. A number-conserving rotation updates the downstream memory $a$, distinct from the preparation auxiliary,
\begin{equation}
 a_j=\sqrt{(j-1)/j}\,a_{j-1}+o_j/\sqrt j,\qquad
 o'_j=-a_{j-1}/\sqrt j+\sqrt{(j-1)/j}\,o_j .
\end{equation}
Discarding the second output after each step leaves $a_N=N^{-1/2}\sum_{j=1}^N o_j$, the mode $f_t$ at $t=N\Delta$. Each run ends with one occupation measurement $a_N^\dagger a_N$ at the selected gate.

A continuous realization sends the emitted field unidirectionally into a second port. In a resonant rotating frame, choose $\Gamma_{\rm rec}(s)=1/(s+t_0)$ with $t_0>0$ and absorb a constant phase into the downstream memory. Using the integrating factor $\sqrt{s+t_0}$ gives
\begin{align*}
 \dd a&=-\tfrac12\Gamma_{\rm rec}(s)a\,\dd s+\sqrt{\Gamma_{\rm rec}(s)}\,\dd B_{{\rm out},s},\\
 a(t)&=\frac{\sqrt{t_0}\,a(0)+\int_0^t\dd B_{{\rm out},s}}{\sqrt{t+t_0}} .
\end{align*}
The offset $t_0$ bounds the initial coupling. For a memory initialized independently in the same state in both runs, the contrast divided by $r$ is $tZ_\kappa(t)/(t+t_0)$. This factor cancels in $D_Z$ at common $t_0$, while a peak or crossing measurement requires correcting each gate first. Reference [19] describes a bosonic receiver. The proposed atomic implementation requires coherent one-way transfer with a stable phase and negligible or compensated dispersion.

\paragraph{Calibration.}
A frequency error $\delta$ changes the mode to $\e^{-\ii\delta s}f_t$, with squared overlap $\operatorname{sinc}^2(\delta t/2)$, where $\operatorname{sinc} x=\sin(x)/x$. For a normalized realized mode $\tilde f$, the reverse triangle and Cauchy--Schwarz inequalities applied to S8 bound the error in the square root of the signal by
$\sqrt{Y_1(t)}\inf_\phi\norm{\tilde f-\e^{\ii\phi} f_t}_2$.
A single occupied calibration pulse in the intended mode measures the overlap. Phase stability is most stringent at the longest gate, since the rotation preserves interference across the whole record. At equal gate durations in separate measurements with calibrated relative efficiencies, S12 and S13b give $Z_\kappa/Y_b\to\mathcal M(u)/\cA_0(u)$ for a symmetric edge. Inserting $F_\eta(x)\sim x^{\eta-1}/\Gamma(\eta)$ gives $\lim_{u\downarrow0}\mathcal M(u)/\cA_0(u)=\beta/\eta^2=1-p^2$, or $48/49$ at $\eta=7/8$. Resolving this small deficit requires percent-level precision.

\begin{center}
\begin{tabular}{@{}rrrrr@{}}
\toprule
$\gamma$&$u_m$&$Z_{\rm max}/P_b$&$\kappa t_m Z_{\rm max}$&$Y_b(t_m)/P_b$\\
\midrule
30&0.99552&0.76065&1.55303&0.90055\\
100&0.93281&0.74633&1.44751&0.89618\\
200&0.91764&0.74278&1.42258&0.89513\\
$\infty$&0.90188&0.73905&1.39690&0.89403\\
\bottomrule
\end{tabular}
\end{center}
The last row is the spin-coherent limit from finite repulsion. Ratios involving $P_b$ use the local density of S10--S13, while $u_m$ and $\kappa t_m Z_{\rm max}$ require only the integrated weights of S13b.

\nexts{S20b. Counting precision and systematic errors}

At fixed density and orbital, locate $G_\kappa(s)\simeq2$ for the band or $G_\kappa^Z(s_Z)\simeq3/2$ for the temporal mode in an independent pilot scan. Fix both gates and randomize the eight combinations of preparation, rate and duration within each block. Check backgrounds for both preparations and $\Gamma$ at both rates. Repeat at a second bandwidth and at weaker rates with the same ratio inside the cold window.

Let $d_j$ denote detected mean differences ordered by rate and then gate. For transfer probability $r$ and efficiency $\epsilon_d$, $d_j=r\epsilon_d X_j$, with $X_j$ the ideal contrast. Any gain $g_i f_l$ in rate row $i$ and gate column $l$ cancels in $d_1d_4/(d_2d_3)$, while $G_\kappa$ retains $f_2/f_1$. Small fractional errors $\delta_j$ bias $\ln D$ by $\delta_1-\delta_2-\delta_3+\delta_4$ to first order. Subtraction cancels a common background. A differential offset enters $\delta_j$ divided by $d_j$, and a change in orbital profile changes the signal itself.

For example, at $\eta=7/8$ and $u_2$ of Sec.~S19a, the derivatives $\partial_{\ln s}\ln G_\kappa$ and $\partial_{\ln s}\ln D$ are $-0.24873$ and $-0.03085$ on the limiting curve. The first is $m(4u_2)-m(u_2)$ with $m$ from Sec.~S13a and the second subtracts this from the corresponding slope at $4^{1/\eta}u_2$. A $1\%$ residual gate gain error shifts the inferred crossing time by about $4\%$ and the predicted $D$ there by about $0.12\%$ to first order.

\paragraph{Precision at fixed gates.}
With independent samples, write $V_j=\sigma_{1j}^2/N_{1j}+\sigma_{0j}^2/N_{0j}$ in terms of the detected variances and repetition numbers. For well-resolved positive differences, first-order propagation gives
\begin{equation}
 \operatorname{var}(\ln\widehat D)\simeq\sum_{j=1}^4 V_j/d_j^2 .
\end{equation}
For independent differences with common relative standard error $\epsilon$ the error in $\ln\widehat D$ is $2\epsilon$. At doubling, define $D_0$ as a known reference and $z=|\ln(D/D_0)|/(2\epsilon)$. For $\gamma=30$ the ratio $D=0.59008$ gives $z=5.27$ at $D_0=1$ and $\epsilon=5\%$. For $\eta=7/8$, $D=0.61553$ gives $z=4.85$. To separate the free value $D_0=0.54784$ by three standard errors at $\gamma=30$ requires $\epsilon\le|\ln(0.59008/0.54784)|/6\simeq1.24\%$. These estimates condition on fixed gates. Add the log-ratio variances for independent measured references. With covariance $\Sigma$ for $(\ln\widehat d_j)$ use $\mathbf v^T\Sigma\mathbf v$, $\mathbf v=(1,-1,-1,1)^T$. Resample whole blocks including shared calibrations and pilot uncertainty. For poorly resolved differences use $d_1d_4-d_2d_3$.

Band counts require measured variances. A temporal mode gives a Bernoulli outcome, so $N_j$ shots per preparation yield $V_j\le1/(2N_j)$. The sufficient budget $N_j\ge1/(2\epsilon^2d_j^2)$ gives $20\,000$ for $d_j=0.10$ and $\epsilon=0.05$. For a stronger-rate peak of $0.10$, ideal transfer and readout at $\eta=7/8$ give the following budgets at the gates of Sec.~S19b.
\begin{center}
\begin{tabular}{@{}lrrrr@{}}
\toprule
Rate and gate & $(\kappa,s_Z)$ & $(\kappa,4s_Z)$ & $(4\kappa,s_Z)$ & $(4\kappa,4s_Z)$\\
\midrule
Detected difference & 0.05466 & 0.08199 & 0.09940 & 0.05298\\
Shots per preparation & 67\,000 & 29\,800 & 20\,300 & 71\,300\\
\bottomrule
\end{tabular}
\end{center}
Rounding up to hundreds gives $376\,800$ shots over eight settings before pilot and control runs. The bound scales as $(r\epsilon_d)^{-2}$ at fixed ideal peak.

For detuning $\delta$ with $\delta t_\kappa\to d$ finite, apply integration by parts to $\int_0^u \e^{\ii\delta t_\kappa x}\dd J_\kappa(t_\kappa x)$. Uniform convergence on compact scaled intervals including zero (Sec.~S13c) gives
\[
 \frac{\kappa t_\kappa}{4} Z_{\kappa,\delta}(u t_\kappa)
 \longrightarrow u^{-1}\left|\int_0^u \e^{\ii d x}F(x)\dd x\right|^2 .
\]
Rotating by the midpoint phase and using $F>0$ places the ratio to the resonant signal between $\cos^2(du/2)$ and one for $|d|u\le\pi$. At fixed gates $|\delta|t_{\rm long}\le0.20$ limits ideal suppression to about one percent.

\nexts{S20c. A pulsed receiver using two auxiliary orbitals}
Local rotations between a resettable port $o$ and an isolated memory $a$ can replace one-way propagation. The preparation auxiliary can serve as $o$ once reset. For a gate $t=N\Delta$, repeat the following cycle at $t_j=j\Delta$, $0\le j<N$.

\begin{enumerate}
\item With $o$ empty, rotate $d$ and $o$ through $\theta$ such that $\cos\theta=\exp(-\kappa\Delta/2)$.
\item Mix the outgoing $o$ with $a$ by the rotation indexed by $j+1$ in S20a, then empty the discarded port while keeping $a$ coherent and isolated from the gas.
\item Propagate the gas freely to the next pulse, reading the memory occupation only after the final cycle.
\end{enumerate}
Each exchange conserves particle number, and resetting the discarded port implements loss from the enlarged system. Since the stored amplitude remains isolated from the gas, tracing both auxiliaries gives the same reduced gas evolution as discarding each outgoing bin immediately. This equivalence assumes instantaneous rotations, calibrated phases and a complete reset of $o$.

In the extended-orbital limit at fixed $N$, let $h_j$ be the preparation amplitude just before pulse $j$ up to a common phase. Each pulse changes its projection onto $d$ by $(\cos\theta-1)h_j$. Free propagation and the memory rotation of Sec.~S20a give
\begin{equation}
 h_j=g(t_j)-(1-\cos\theta)\sum_{l<j}g(t_j-t_l)h_l,\qquad
 Z_\Delta(t)=\frac{\sin^2\theta}{N}\left|\sum_{j=0}^{N-1} h_j\right|^2 .
\end{equation}

\paragraph{Time-step control.}
In the Hilbert space of S9 let $e_s(\omega)=\e^{\ii\omega s}$ and $\Pi_s=|e_s\rangle\langle e_s|$. The solution of
$v'=-(\kappa/2)\Pi_s v$ with $v(0)=e_0$ satisfies $h_\kappa(s)=\langle e_s,v(s)\rangle$ by the integral equation. Freezing $\Pi_s$ at each left endpoint gives $v_\Delta$ and $h_j=\langle e_{t_j},v_\Delta(t_j)\rangle$, since $\exp(-\kappa\Delta\Pi_{t_j}/2)=I+(\cos\theta-1)\Pi_{t_j}$.

Put $\epsilon_\Delta=\sup_{0\le x\le\Delta}\sqrt{2-2\mathrm{Re}\,g(x)}$. Both propagators are contractions and $\norm{\Pi_s-\Pi_{t_j}}\le\norm{e_s-e_{t_j}}\le\epsilon_\Delta$ within each step, so Duhamel's formula gives $\norm{v(s)-v_\Delta(s)}\le\kappa s\epsilon_\Delta/2$. Allowing $\kappa\Delta/2$ for motion within a step and $1-\sin\theta/\sqrt{\kappa\Delta}\le\kappa\Delta/2$ for the pulse normalization yields
\begin{equation}
 |\sqrt{Z_\Delta(t)}-\sqrt{Z_\kappa(t)}|
 \le \sqrt{\kappa t}\big[(1+\kappa t/2)\epsilon_\Delta+\kappa\Delta\big].
\end{equation}
Continuity of $g$ ensures convergence at fixed rate and gate. Since a line at $2\pi m/\Delta$ aliases to zero at fixed spacing, the pulse interval should be refined before extrapolating to weak loss.

\nexts{S20d. Checks on the available time and signal}

Let $s$ be the shorter gate in S19a or S19b. The band test uses $X_4=P_b(4\kappa)$ and the temporal test uses $X_4=Z_{\max,4\kappa}$, each at its own gate pair. With $q=4^{1/\eta}$ the scaling laws give
\begin{equation}
 \kappa s X_4\longrightarrow
 \begin{cases}
 q u_2 I_\eta & \text{band, } G_\kappa=2,\\
 q u_Z \mathcal M(u_m) & \text{temporal mode, } G_\kappa^Z=3/2 .
 \end{cases}
\end{equation}
Denoting the corresponding constant by $C$, the bound $X_4\le1$ gives $\kappa s\gtrsim C$ in the scaling window. A design targeting $X_4\le x$ and $4\hbar\kappa/E_s\le r_s$ therefore requires $s E_s/\hbar\gtrsim4C/(r_s x)$. This relates the minimum gate duration to the chosen rate and signal targets.

\begin{center}
\begin{tabular}{@{}lrrrr@{}}
\toprule
 & $\gamma=30$ & $\gamma=100$ & $\gamma=200$ & $\eta=7/8$\\
\midrule
Band $C$ & 0.39377 & 0.34090 & 0.32803 & 0.31461\\
Temporal $C$ & 0.46597 & 0.42674 & 0.41727 & 0.40744\\
\bottomrule
\end{tabular}
\end{center}

\paragraph{Two choices of interaction.}
At $\gamma=30$ and $T/T_F=10^{-3}$ the thermal time is about $381\hbar/E_s$. For illustrative gates $sE_s/\hbar=10$ and $4sE_s/\hbar=40$, one obtains $4s v_c k_F\simeq384$ and $4sk_{\rm B}T/\hbar\simeq0.105$. Both $k_F L$ and $k_F/\delta k$ must therefore greatly exceed 384. For a smooth orbital supported on length $R$, A6 and the Dirichlet Poincar\'e inequality give $\delta k\ge\pi/R$, requiring $k_F R\gg1.2\times10^3$.

At this short gate the band test requires $4\hbar\kappa/E_s\gtrsim0.158$ even with $X_4\le1$. A target $X_4\le0.1$ raises the bound to $1.58$. Conversely, $r_s=x=0.1$ requires a long gate of at least $630\hbar/E_s$, exceeding the available thermal time.

At $\gamma=200$ and the same targets, $4s E_s/\hbar\gtrsim16(0.32803)/0.01\simeq525$. Since $4s/t_\kappa\simeq0.5205$, the crossover scale is at least $1008\hbar/E_s$ to leading order. Even at this shortest scale the sufficient thermal hierarchy in Sec.~S18b requires $T/T_F\ll0.06444/1008\simeq6.4\times10^{-5}$. The estimate depends on both design targets. The limiting exponents and rates used here must be checked by a scan inside the accessible window.

At $\eta=7/8$ the log peak-height ratio is $(\ln4)/7$. Independent relative errors $\epsilon$ on each peak give a nominal separation $(\ln4)/(7\sqrt2\,\epsilon)$ from a constant peak. Three standard errors require about $4.7\%$ per peak before selection and rate errors. Resolving $\gamma=200$ from the limiting exponent requires finer precision since the log ratios differ by only $(1/7-0.13621)\ln4\simeq0.0092$.

\nexts{S21. The half-filled spinless chain}
For spinless fermions at half filling the lattice Hamiltonian is
\begin{equation*}
 H=-J\sum_j(c_{j+1}^\dagger c_j+\mathrm{H.c.})+
 V\sum_j(n_j-\tfrac12)(n_{j+1}-\tfrac12),\qquad 0<V<2J .
\end{equation*}
The transformation $c_j\mapsto(-1)^j c_j^\dagger$ interchanges the hopping terms, reverses both density factors and maps the orbital with $w_j=f_j\e^{-\ii\pi j/2}$ and real envelope $f_j$ to its adjoint. In the thermodynamic limit we narrow this orbital in momentum about $k_F=\pi/2$. A Jordan--Wigner transformation and a staggered rotation give exchange $2J$ and anisotropy $V/(2J)=\cos\gamma_0$. At zero magnetization the Bethe ansatz gives [14,15]
\begin{equation}
 K=\frac{\pi}{2(\pi-\gamma_0)},\qquad v=\pi J\frac{\sin\gamma_0}{\gamma_0}.
\end{equation}

The bulk Luttinger Hamiltonian $v\int[K(\partial_x\theta)^2+K^{-1}(\partial_x\varphi)^2]\dd x/(2\pi)$ takes canonical free-field form in the variables $\varphi/\sqrt K,\sqrt K\theta$. Removing the Fermi phase leaves a vertex proportional to $\e^{-\ii(\varphi-\theta)}$ with chiral charges $(\sqrt K\pm1/\sqrt K)/2$ up to signs. Their squares $a_R=1+\alpha/2$, $a_L=\alpha/2$, with $\alpha=(K+K^{-1}-2)/2$, set the powers of $(a_c+\ii vt\mp\ii x)^{-a_{R,L}}$ in the Gaussian correlator. For a cutoff $a_c>0$ each factor has the representation
\begin{equation*}
 (a_c+\ii vt\mp\ii x)^{-a}=\int_0^\infty\frac{q^{a-1}\dd q}{\Gamma(a)}\e^{-a_c q-\ii vqt\pm\ii qx}.
\end{equation*}
At $k=k_F$ momentum conservation imposes $q_R=q_L=q$. This constraint, absent in the local density of states, gives energy $2vq$ with weight proportional to $q^{a_R+a_L-2}=q^{\alpha-1}$. Particle--hole symmetry supplies the negative-frequency contribution, and $\eta=1-\alpha$ gives
\begin{equation}
 \nu=K+1/K-2,\qquad \beta=1-\nu,\qquad p=\nu/(2-\nu).
\end{equation}
As $V$ increases from $0$ to $2J$, $\beta$ falls from $1$ toward $1/2$ and $p$ rises from zero toward $1/3$. At $\nu=1/4$ the repulsive root $K_*=(9-\sqrt{17})/8$ corresponds to $V_*/J=-2\cos[\pi/(2K_*)]=1.689309\ldots$. These low-energy predictions combine the Bethe values of $K$ and $v$ with a linear dispersion and the leading vertex. The free endpoint has a pole, while the transition at $V=2J$ introduces marginal corrections.

\nexts{S21a. The two low-energy spectra at the selected momentum}
For both the balanced Yang--Gaudin gas ($\mathrm g$) and the half-filled spinless chain ($\ell$), we first narrow the orbital to the right Fermi point at fixed time, then take the low-energy limit at that momentum. A joint limit can retain finite ratios $v(k-k_F)/\omega$.

\paragraph{Balanced gas.}
At finite repulsion the charge powers of S14 satisfy $a_+>a_->0$, so both factors admit the Laplace representation in S21. Changing variables in S14 to $y=q_++q_s$, $z=q_+/y$ gives Jacobian $y$ and energy $y v_{\rm eff}(z)$ with
\[
 v_{\rm eff}(z)=2v_c z+(v_c+v_s)(1-z),\qquad
 \alpha_{\rm g}=a_++a_--\tfrac12=\tfrac14(K_c+K_c^{-1}-2).
\]
The substitution $\omega=y v_{\rm eff}(z)$ in the radial measure $y^{\alpha_{\rm g}-1}\dd y$ gives the addition density for $\omega>0$ with vertex normalization $C_{\rm g}>0$,
\[
 \rho_{\rm g}^{+}(\omega)= C_{\rm g}\,\omega^{\alpha_{\rm g}-1}
 \int_0^1\frac{z^{a_+-1}(1-z)^{-1/2}}{v_{\rm eff}(z)^{\alpha_{\rm g}}}
   \exp\!\left[-\frac{2a_0\omega}{v_{\rm eff}(z)}\right]\dd z .
\]
At fixed repulsion $v_{\rm eff}(z)$ lies between two positive velocities. Integrability at both endpoints in $z$ permits taking $\omega\downarrow0$ under the integral, giving a finite positive coefficient $A_{\rm g}$ of $\omega^{\alpha_{\rm g}-1}$ that depends on both velocities.

Conjugation for removal reverses the vertex charges and preserves their squares and the squared overlap. Reversing the signs of the momenta leaves $q_-=q_++q_s$ unchanged at $k=k_F$ [7], so the leading weights agree even in a microscopically asymmetric gas. Resolving the energy directly gives a density, whereas an imaginary-time power alone generally fixes only the integrated spectral weight.

\paragraph{Spinless chain.}
In a particle--hole symmetric equilibrium state the transformation of S21 reflects the addition measure into the removal measure. Setting $\omega=2vq$ in $q^{\alpha_{\ell}-1}\exp(-2a_c q)\dd q$ with $\alpha_{\ell}=(K+K^{-1}-2)/2$ gives, for $C_{\ell}>0$,
\[
 \rho_{\ell}^{+}(\omega)=C_{\ell}(2v)^{-\alpha_{\ell}}\omega^{\alpha_{\ell}-1}
             \exp(-a_c\omega/v).
\]
The charge projections $1$ in the chain and $1/\sqrt2$ in the gas enter quadratically, accounting for the factor of two between anomalous dimensions at $K=K_c$.

\paragraph{Higher harmonics.}
For a spinless harmonic at $j k_F$ with odd $j$, replacing $\varphi$ by $j\varphi$ in S21 gives twice the scaling dimension $(Kj^2+K^{-1})/2$. Folding to $+k_F$ requires $j=1+4m$, increasing twice the dimension by at least $4K$ for $m\ne0$. In the gas each current (right minus left particle number) has the parity of its spin's number change. An up-spin insertion therefore has odd $j_\uparrow$ and even $j_\downarrow$, with $j_\uparrow+j_\downarrow=1$ and $j_\uparrow-j_\downarrow=1+4m$ at $+k_F$. In charge and spin variables twice the dimension is $[K_c+K_c^{-1}+(1+4m)^2+1]/4$, an increase of at least two for $m\ne0$. At the Gaussian fixed point zero-mode neutrality separates distinct current sectors, oscillator descendants have higher dimension and momentum projection subtracts the same power for every harmonic.

The phase of the return depends on the two weights. For an ideal edge $\rho(\pm\omega)=A_\pm\omega^{-\eta}$ at $\omega>0$, S12 gives $g_*(t)=\Gamma(\alpha)t^{-\alpha}(A_+\e^{-\ii\pi\alpha/2}+A_-\e^{\ii\pi\alpha/2})$ for $t>0$. Rescaling time absorbs the magnitude, while equal weights set the phase to zero. Section S12a derives the dependence of the full curve on this phase, including the information lost when the two output frequencies are combined.

For the microscopic models we assume this symmetric leading edge and the local regularity in S10--S11 or S13d. The bound in S10 controls the remaining spectrum uniformly in time.

\nexts{S21b. A unique matching interaction at every finite gas coupling}
Writing $f(K)=K+K^{-1}-2$, the equality $\alpha_{\ell}=\alpha_{\rm g}$ of S21a becomes
\begin{equation}
 f(K)=\tfrac12 f(K_c)=1-\beta .
 \label{matchK}
\end{equation}

\paragraph{Range of the gas parameter.}
With $B=Q/c_{\rm B}$ and $Z_B(x)=Z(c_{\rm B}x)$, the charge equation in S15 reads
\[
 Z_B=1+T_B Z_B,\qquad
 (T_B h)(x)=\int_{-B}^B r(x-y)h(y)\dd y,\qquad
 r(x)=\frac{1}{2\pi}\int_{\mathbb R}\frac{\e^{\ii yx}}{1+\e^{|y|}}\dd y .
\]
Inverting the factors of the multiplier $\exp(-|y|/2)/[2\cosh(y/2)]$ gives the convolution
\[
 r(x)=\int_{\mathbb R}\frac{1}{2\pi[(x-z)^2+1/4]}\,
                 \frac{\dd z}{2\cosh(\pi z)}>0,\qquad
 \int_{\mathbb R}r(x)\dd x=\tfrac12 .
\]
The bound $\norm{T_B}_{\infty\to\infty}\le1/2$ ensures uniform convergence of $Z_B=\sum_{m\ge0}T_B^m1$ with $1\le Z_B\le2$. Translating $x=B$ to zero gives, for $m\ge1$,
\[
 (T_B^m1)(B)=\int_{[-2B,0]^m}\prod_{i=1}^m r(y_{i-1}-y_i)\,\dd y_1\cdots\dd y_m,
 \qquad y_0=0 .
\]
The domains are nested, with strict growth for $m=1$. Each term is continuous and bounded by $2^{-m}$, so $Z_B(B)$ increases continuously from $1$ as $B$ increases from zero. To find its upper limit use the density and its derivative at fixed $c_{\rm B}$ from S15,
\[
 d(B)=\frac{1}{2\pi}\int_{-B}^B Z_B(x)\dd x=\frac{n}{c_{\rm B}}=\frac1\gamma,\qquad
 d'(B)=\frac{Z_B(B)^2}{\pi}.
\]
For $|v|<1$, translating $Bv$ to zero sends both boundaries to infinity. Each term tends to $2^{-m}$, so $Z_B(Bv)\to2$ in the interior. Dominated convergence gives $d(B)/B\to2/\pi$. The increasing bounded derivative $d'$ has the same limit as its average $d(B)/B$, fixing $Z_B(B)\to\sqrt2$ at the boundary. Since $d(B)=1/\gamma$ increases from zero to infinity with $B$, $K_c=Z_B(B)^2/2$ decreases strictly and continuously from $1$ to $1/2$ as $\gamma$ increases from zero to infinity.

\paragraph{Matching the chain.}
Since $f$ decreases strictly on $0<K<1$, inversion of (\ref{matchK}) and the Bethe formula in S21 gives a unique repulsive solution,
\begin{equation}
 K=\frac{3-\beta-\sqrt{(3-\beta)^2-4}}{2},\qquad
 \frac{V}{J}=-2\cos\!\left(\frac{\pi}{2K}\right).
 \label{matchV}
\end{equation}
As $K_c$ decreases, $K$ falls from $1$ to $(9-\sqrt{17})/8$ and $V/J$ increases strictly, mapping $0<\gamma<\infty$ bijectively onto $0<V/J<V_*/J$ with $V_*/J=1.689309\ldots$. For $V_*<V<2J$ the chain has $\beta<3/4$, below the gas range.

For example, $v_c/v_F=3/2$ gives $K_c=2/3$, $K=3/4$ and $V=J$, with $\eta=23/24$, $\beta=11/12$ and $p=1/23$. Solving $Z_B(B)=\sqrt{4/3}$ gives $B\simeq0.36160237$ and $\gamma\simeq7.43080348$. Inversion of the Fourier-kernel equation in S15 and the Neumann series above agree to the displayed precision.

\nexts{S21c. Equality of the normalized crossover curves}
For the two preparations in S3, take the extended orbital limit of S5--S8 for the chain and A2--A9 for the gas. In each model assume a cold bulk spectrum at fixed repulsion, equal leading weights on both sides of the edge and a fixed band satisfying S10--S11 or S13d. For $j=\mathrm g,\ell$, denote the excess count at rate $\kappa_j$ by $Y_j(t)$, its plateau by $P_j=Y_j(\infty)$ and its first half-height time by $s_j$. Then
\begin{equation}
 \lim_{\kappa_{\rm g},\kappa_{\ell}\downarrow0}
 \sup_{x\ge0}\left|
 \frac{Y_{\rm g}(x s_{\rm g})}{P_{\rm g}}-
 \frac{Y_{\ell}(x s_{\ell})}{P_{\ell}}\right|=0
 \quad\Longleftrightarrow\quad
 \beta_{\rm g}=\beta_{\ell}.
 \label{matching}
\end{equation}
The rates tend to zero independently. The bands, velocities, spectral amplitudes and slowly varying factors may differ between systems. For the vertices in S21a the equality on the right is (\ref{matchK}).

\paragraph{Normalizing time and count.}
Suppress the system index and write $\eta=(1+\beta)/2$. In S12 and S13d, choosing $\kappa c\Gamma(\eta)t_\kappa^\eta L(t_\kappa)/2=1$ absorbs the spectral amplitude and gives the limiting transform $(1+z^\eta)^{-1}$, with $L=1$ for a pure power. Define
\[
 \cA_0(u)=\int_0^u F_\eta(v)^2\dd v,\quad
 \mathcal C_\eta(u)=\cA_0(u)/I_\eta,\qquad
 \epsilon=\sup_{0\le u\le\infty}
 \left|\frac{\kappa t_\kappa}{4}Y(ut_\kappa)-\cA_0(u)\right|.
\]
By Secs.~S10--S13d, $\epsilon\to0$ including the plateau. Dividing by the measured plateau when $\epsilon<I_\eta$ and using $0\le \mathcal C_\eta\le1$ gives
\[
 \sup_{u\ge0}\left|\frac{Y(ut_\kappa)}{P}-\mathcal C_\eta(u)\right|
 \le\frac{2\epsilon}{I_\eta-\epsilon}\equiv e .
\]
Since $F_\eta(u)>0$ for $u>0$, $\mathcal C_\eta$ rises strictly from zero to one. Let $\mathcal C_\eta(u_*)=1/2$ and $r=s/t_\kappa$. Continuity of $Y$ with $Y(0)=0$ and $P>0$ ensures a half-height crossing. Every crossing obeys $|\mathcal C_\eta(r)-1/2|\le e$, so $r\to u_*$ even with fringes. For sufficiently weak loss $r\in[u_*/2,2u_*]$, where $m_*=\min u\mathcal C_\eta'(u)>0$. Integration then gives $|\ln(r/u_*)|\le e/m_*$.

Integrating the S13a bound $0\le u\mathcal C_\eta'(u)\le\beta \mathcal C_\eta(u)\le\beta$ in log time for $x>0$ and extending by continuity to $x=0$ gives
\begin{equation}
 \sup_{x\ge0}\left|\frac{Y(xs)}{P}-\Phi_\eta(x)\right|
 \le e+\beta|\ln(r/u_*)|
 \le (1+\beta/m_*)e,\qquad \Phi_\eta(x)=\mathcal C_\eta(xu_*).
 \label{uniformmatch}
\end{equation}
For equal $\beta$ the two functions $\Phi_\eta$ coincide and the sum of the bounds in (\ref{uniformmatch}) tends to zero. Conversely, equality of the limiting curves requires equal small-$x$ powers because S13 gives $\Phi_\eta(x)\sim u_*^\beta x^\beta/[\beta\Gamma(\eta)^2 I_\eta]$ with positive coefficient. Taking $x\downarrow0$ after the weak-loss scaling limit probes times beyond the microscopic transient.

\paragraph{Strong repulsion.}
Near $7/8$ the boundary transforms $[1+(\ii\omega)^\eta]^{-1}$ are bounded by $\min(1,|\omega|^{-\eta_{\min}})$ for fixed $1/2<\eta_{\min}\le\eta$. Dominated convergence and Plancherel give $L^2$ continuity of $F_\eta$ in $\eta$. Cauchy--Schwarz gives uniform convergence of the integrated curves, and the half-height argument gives $\Phi_\eta\to\Phi_{7/8}$ uniformly. The gas approaches this curve as $\gamma$ increases after the weak-loss limit at each fixed spin scale. The chain reaches it at $V_*$.

\nexts{S22. Evaluation of the figures}
Figure~1(a) depicts the protocol of S3. Figure~1(b) shows $Y_b/P_b$ in the weak-loss limit at a common scaled time $u=t/t_\kappa$. For a free unit pole put $t_\kappa=2/\kappa$. The broadband result in S9 gives $1-\e^{-2u}$. For the fixed band the missing count is $O(\kappa/\Lambda)$ uniformly in time, by integrating $\kappa|1-\e^{(\ii\omega-\kappa/2)t}|^2/(\omega^2+\kappa^2/4)$ outside the passband with measure $\dd\omega/(2\pi)$. For the interacting curves we evaluate $\cA_0(u)/I_\eta$ with the charge parameters of S15. At $\gamma\simeq7.4308$, $30$ and in the strong-repulsion limit the slopes $\beta$ are $11/12$, $0.81179$ and $3/4$, respectively. Each curve has its own plateau and time scale. The plotted low-$u$ slopes apply beyond the microscopic and filter times. Figure~1(c) follows by inserting $K_c$ into S14 at each coupling. Figure~S1(a) compares $2v_s/v_F$ and $1-7p$. The thermal shifts in Fig.~S1(b) follow from the pressure derivatives of S17 at the same coupling.

At rate ratio $r_\kappa=\kappa/\kappa_0$ and scaled time $x=t/t_{\kappa_0}$, Fig.~2(a) plots $r_\kappa^p\,\cA_0(x r_\kappa^{1/\eta})/I_\eta$. The straight guide is $L(x)/I_\eta$, and Fig.~2(b) plots the first two ratios tabulated in S19. The value $\eta=7/8$ applies to the spin-coherent strong-repulsion limit and the chain at $V_*$ in S21. At finite $\gamma$ the gas has $\eta=1-(K_c+K_c^{-1}-2)/4$.

\paragraph{Calibration at finite coupling.}
For each ground-state $K_c$ in Sec.~S15, the last column gives the ratio
\[
 \mathcal R_\eta(1)=\lim_{\kappa\downarrow0}\frac{Y_b(t_\kappa)}{Y_{b,\rm lin}(t_\kappa)}
 =\beta\Gamma(\eta)^2\cA_0(1).
\]
Infer $t_\kappa$ from $t_{1/2}/u_{1/2}$ and use a weaker probe at rate $\kappa'$ for the same duration. Extrapolating $\kappa Y_b(t_\kappa;\kappa')/\kappa'$ to $\kappa'\to0$ at fixed $\kappa$ gives the linear baseline. Repeating at smaller $\kappa$ tests convergence.
\begin{center}
\begin{tabular}{@{}rrrrrr@{}}
\toprule
$\gamma$ & $\eta$ & $u_{1/2}$ & $\kappa P_b t_{1/2}$ & $\cA_0(1)/I_\eta$ & $\mathcal R_\eta(1)$\\
\midrule
30 &0.90589&0.23598&0.48398&0.90140&0.42468\\
100&0.88507&0.21245&0.44174&0.90868&0.42506\\
200&0.88012&0.20693&0.43188&0.91038&0.42528\\
$\infty$ &0.87500&0.20125&0.42178&0.91212&0.42557\\
\bottomrule
\end{tabular}
\end{center}
The last row gives the spin-coherent limit. The final column varies weakly with $K_c$ over the tabulated range.

We invert the Laplace transform along $z=3.5(1+\ii s)^2/x$ and integrate the positive cut representation in S12 on a logarithmic mesh. The two values of $F$ differ by less than $10^{-10}$ at 63 test times between $10^{-4}$ and $180$. For $\int F^2$ we compare Gauss--Legendre quadratures with $x=uv^4$ on two meshes. For the Volterra convolution we split the interval at its midpoint and measure the same substitution from either endpoint.

Figure~3(a) uses the parametric curve in S19a at $h=a=4$. For the free reference $z=\e^{-\kappa t}$ gives $G_\kappa=1+z+z^2+z^3$ and $D=(1+z^4+z^8+z^{12})/G_\kappa$. Figure~3(b) compares $\cA_0/I_\eta$ and $\mathcal M/I_\eta$. Figure~3(c) plots $\mathcal M(xu_Z)$ and $4^p\mathcal M(qxu_Z)$ in units of $\mathcal M(u_m)$, where $x=t/s_Z$, $q=4^{1/\eta}$ and $u_Z$ is defined in S19b. We use the integrated series in S12 to check $\int F$ at the peak and $\int F^2$ at the four gates. Each row in S19a and S20a uses its corresponding $K_c$.

Section S22a checks the gate ratios by an independent quadrature and the pulse recursion by explicit rotations.

\nexts{S22a. Independent evaluation of the two finite-time tests}
The density $k(r)$ in S13a gives a positive quadrature independent of Bromwich inversion. Since $\int_0^\infty F=1$, $k(r)\dd r/r$ is a probability measure. With $y=r^\eta$ and $\theta=\pi\eta$ it becomes
\[
 \frac{\sin\theta}{\theta}\,\frac{\dd y}{1+2y\cos\theta+y^2}.
\]
Differentiation and the endpoints identify the inverse distribution function $y=\sin(\theta v)/\sin[\theta(1-v)]$ for $0<v<1$. Setting $r(v)=y^{1/\eta}$ gives
\begin{align*}
 J_0(u)&=\int_0^1(1-\e^{-u r(v)})\dd v,\qquad
 F(u)=\int_0^1 r(v)\e^{-u r(v)}\dd v,\\
 \cA_0(u)&=\int_0^1\int_0^1
 \frac{r(v)r(w)}{r(v)+r(w)}
 \left[1-\e^{-u(r(v)+r(w))}\right]\dd v\,\dd w .
\end{align*}
Positivity permits exchanging the integrals. On each interval split at $1/2$ we use $v=x^4/2$ on the left and $r(1-v)=1/r(v)$ on the right. We integrate $J_0$ at the peak and temporal gates with 144 and 224 nodes per half, and $\cA_0$ at the band gates of S19a with 216 nodes per half in each variable. Absolute differences from the independent calculation are below $3\times10^{-10}$ for $J_0$ and $2\times10^{-9}$ for $\cA_0$. S19b gives the free reference in closed form.

\paragraph{Pulse sequence.}
For frequencies $\omega_i$ and weights $p_i$, set $e_i=\sqrt{p_i}$ and $A=-\ii\operatorname{diag}(\omega_i)-\kappa ee^\dagger/2$ as in S9. Integrating each eigenmode with the factor $(\e^{t\lambda}-1)/\lambda$ gives the continuous amplitude $\sqrt{\kappa/t}\,|\int_0^t e^\dagger\exp(s A)e\,\dd s|$. Each discrete step rotates the component along $e$ into an empty orbital, mixes that orbital with the memory and applies the diagonal free phase. The amplitudes from these rotations and the recursion in S20c agree within $4\times10^{-13}$ on the tested steps.

For five lines at $(-0.91,-0.11,0.21,0.74,1.17)$ with weights $(0.16,0.20,0.28,0.24,0.12)$ we set $t=3$ and $\kappa=0.42$. The absolute error in the square root of the signal falls from $0.02497$ at 16 steps to $0.000781$ at 512 steps, within the respective bounds $0.31642$ and $0.00990$.

These comparisons test the quadrature and pulse sequence. Their application to a gas relies on the equilibrium input in S14 and coherent preparation and detection of the selected orbital.

\nexts{S22b. Frequency contrast with a finite spectral cutoff}
\begin{center}
 \includegraphics[width=.565\linewidth]{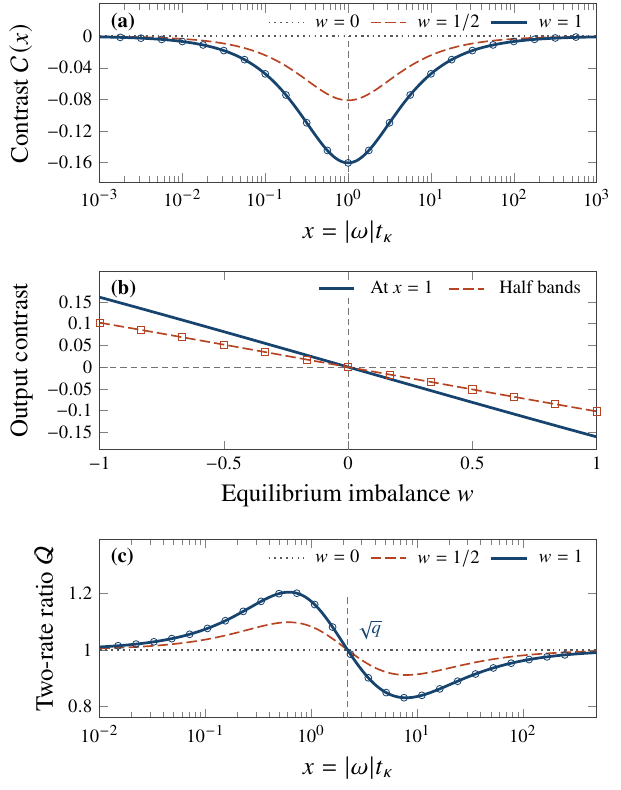}
\end{center}
\noindent\textbf{Figure S2.} Excess at mirrored output frequencies for $\eta=7/8$. (a) The signed contrast $\mathcal C=(S_+-S_-)/(S_++S_-)$ peaks in magnitude at $x=1$ for unequal weights. (b) The peak and the half-band contrast have opposite sign to the equilibrium imbalance $w=(A_+-A_-)/(A_++A_-)$. (c) The ratio $\mathcal Q$ in S12c compares the same two physical frequency bins at $\kappa$ and $4\kappa$. The curves for nonzero $w$ cross unity at $\sqrt q=4^{1/(2\eta)}$. Lines are scaling limits. Circles for $w=1$ and squares in (b) use a normalized spectrum with a finite cutoff, with $t_\kappa=10^6$ at the weaker rate. Each signal is the filled-minus-empty count.

\paragraph{A normalized test spectrum.}
In cutoff units take $a(\sigma v)=\alpha(1+\sigma w)v^{-\eta}/2$ on $0<v<1$, zero outside, with $\sigma=\pm1$ and $\alpha=1-\eta$. An explicit quadratic realization has independent continuum orbitals $c_{\sigma,r}$ with energies $\sigma r^{1/\alpha}$, $0<r<1$, and selected orbital $d=\sum_\sigma\sqrt{(1+\sigma w)/2}\int_0^1 c_{\sigma,r}\dd r$. The canonical anticommutator and $r=v^\alpha$ give the stated density and unit total mass. This test isolates coherent returns. The leading balanced-gas vertex in S14 has $w=0$.

Here $c_\delta=\alpha\Gamma(\alpha)[\cos(\pi\alpha/2)-\ii w\sin(\pi\alpha/2)]$ and $\kappa=2/[|c_\delta|\Gamma(\eta)t_\kappa^\eta]$. For $|\omega|\le0.2$ subtract the part of the ideal edge with $v>1$ and expand $(\sigma v-\omega)^{-1}$ there. This gives
\[
 G_\omega=c_\delta\Gamma(\eta)(0^+-\ii\omega)^{-\eta}
   +\ii\alpha\sum_{j\ge0}\frac{d_j\omega^j}{\eta+j},
 \qquad d_{2j}=w,\qquad d_{2j+1}=1 .
\]
Keeping 32 terms bounds the absolute remainder by $\alpha(0.2)^{32}/[0.8(\eta+32)]$. We evaluate the physical response $G_\omega/(1+\kappa G_\omega/2)$ in S10 with $b=f(1-s)/[f(s)+f(1-s)]$, $s=10|\omega|-1$, $f(s)=\exp(-1/s)$ for $s>0$ and zero otherwise. This smooth band transmits $|\omega|\le0.1$ fully.

\nexts{S22c. Independent checks of the emitted spectrum}
For $x=|\omega|t_\kappa$, integration over $\ln x$ from $-46$ to $\ln(0.2t_\kappa)$ omits at most $\e^{-46}/(2\pi)$ per scaled half band at the lower end by S9. Halving the mesh from $0.002$ to $0.001$ changes the half-band contrast by less than $10^{-11}$ at all 13 imbalances in Fig.~S2(b). For $w=1$, in order of increasing $t_\kappa=10^2,10^4,10^6,10^8$, the contrasts are $-0.10492132$, $-0.10185988$, $-0.10204461$ and $-0.10205648$. The limiting value is $-0.10205698$. Finite-cutoff corrections can approach it from either side.

\paragraph{Direct dispersion integral.}
The quadratic realization in S22b permits a separate principal-value calculation. At $\alpha=1/8$ write $v=|\omega|$, $u=v^{1/8}$, $B_\sigma=(1+\sigma w)/2$. For $0<v<1$ the causal transform is
\[
 G_\sigma=\frac{\pi B_\sigma}{8}v^{-7/8}
 +\ii\sigma\left[B_\sigma\,{\rm PV}\!\int_0^1\frac{\dd r}{v-r^8}
                  +B_{-\sigma}\int_0^1\frac{\dd r}{v+r^8}\right].
\]
For the circles in Fig.~S2(c) subtract $1/[8u^7(u-r)]$ from the first integrand and add its principal value $\ln[u/(1-u)]/(8u^7)$. Factoring $u^8-r^8$ gives the regular integrand
\[
 \frac{\sum_{j=0}^6(7-j)u^{6-j}r^j}
 {8u^7\sum_{j=0}^7 u^{7-j}r^j}.
\]
At 26 frequencies from $x=0.015$ to $250$ and five imbalances from $-1$ to $1$, the 144- and 240-point Gauss--Legendre rules and the exterior expansion agree to relative error below $10^{-11}$. The second rate uses the same microscopic $G_\sigma$ at the same detuning, with $\kappa$ replaced by $4\kappa$ in the denominator and the count prefactor.

For the broad integration range at $w=1$, set $r=uz$ and invert $z$ above unity. The principal values cancel at $z=1$. The resulting two real integrals multiplying $v^{-7/8}$ in the imaginary part are
\[
 J_{\rm same}=\int_0^u\frac{\dd z}{1-z^8}+
        \int_u^1\frac{1-z^6}{1-z^8}\dd z,\qquad
 J_{\rm opposite}=\int_0^1\frac{\dd z}{1+z^8}+
        \int_u^1\frac{z^6}{1+z^8}\dd z .
\]
Using $\Gamma(1+\alpha)\Gamma(1-\alpha)=\pi\alpha/\sin(\pi\alpha)$ to set the rate, 72-point quadrature and a log-frequency step at most $0.003$ reproduce the four half-band contrasts within $10^{-10}$.

\paragraph{Finite gate.}
For $u=0.1,0.8,2,4$, $x=0.95,1,1.05,q$ and the five imbalances above, we computed $\int_0^u \e^{\ii\sigma xs}F_{\eta,\delta}(s)\dd s$ in two ways. Substitution $s=uv^8$ turns the first 64 terms of the Mittag-Leffler expansion into regular powers of $v$, integrated with 128 Gauss--Legendre points. Integrating the cut representation of S12c in $s$ instead gives the factor $[1-\e^{-(r-\ii\sigma x)u}]/(r-\ii\sigma x)$. A uniform mesh of step $0.01$ in $\ln r$ from $-48$ to $52$ gives agreement within $10^{-10}$ in absolute amplitude. At the longer gates in S12c the symmetric kernel is checked by independent Laplace inversion and by halving the log mesh. These numerical checks pertain to the scaling functions and the test spectrum in S22b.

\clearpage
\pdfbookmark[0]{Appendix A. Spatial limits in the continuum}{appendixa}
\begin{center}\large\bfseries Appendix A. Spatial limits in the continuum\end{center}
\sect{A1. Spatial averaging in a polarized continuum gas}
In the polarized gas of S1 take a real, even, bounded and exponentially decaying potential $U$. We retain the quadratic kinetic energy and replace each field in the interaction by $\psi^{(\sigma)}=\varphi_\sigma*\psi$, with Gaussian $\varphi_\sigma$ of fixed width $\sigma>0$. The infinite-volume CAR state is stationary, translation- and gauge-invariant, and clusters for local even observables. For integer $R$ define
\begin{equation*}
 d_R=R^{-1/2}\int_0^R\e^{-\ii kx}\psi(x)\dd x
 =R^{-1/2}\sum_{j=0}^{R-1}\e^{-\ii kj}a_j,\qquad
 a_j=\int_j^{j+1}\e^{-\ii k(x-j)}\psi(x)\dd x .
\end{equation*}
The free Schr\"odinger propagator spreads to arbitrary distances. Its scalar contribution to the anticommutator cancels upon centering.

Let $A_{j,r}=\ac{a_j(t)}{a_{j+r}^\dagger(s)}$ or $\ac{a_j(t)}{a_{j+r}(s)}$, and $Z_{j,r}=A_{j,r}-\av{A_{j,r}}$. After translating both times by $-s$, Theorems 2.5 and 2.7 and Remark 2.6 of [16] bound the interaction correction by the integral of the absolute cell functions against $C_T\e^{-c_T|x-y|}$ for $|t|,|s|\le T$. The functions belong to $L^1\cap L^2$, and centering costs at most a factor of two, so
\begin{equation}
 \norm{Z_{j,r}}\le C'_T\e^{-c'_T|r|},\qquad
 \sum_{|r|>r_0}\frac1R\sum_{j:\,j,j+r\in[0,R)}\norm{Z_{j,r}}
 \le C''_T\e^{-c'_T r_0}.
\end{equation}
The constants may depend on the interaction width $\sigma$.

At fixed $r$ the translates $Z_{j,r}$ inherit clustering by norm approximation with local even CAR elements. In the variance of the spatial average, the $O(Rm)$ pairs within distance $m$ carry weight $O(m/R)$, while the rest are bounded by the supremum of the connected correlation beyond $m$. Since the phases have unit modulus, both terms vanish for either ordering as $R\to\infty$ followed by $m\to\infty$. The summable tail permits summation over $r$.

For the commutator of $Z_{j,r}$ with an orbital at time $v$, evolve both back by $v$ and translate by $-j$. Approximate the fixed even element to accuracy $\epsilon$ by one on an interval of length $D$. Only the overlap of the orbital with that interval contributes to the local commutator. The overlap has norm at most $\sqrt{D/R}$, giving a commutator bound $2\epsilon+C\sqrt{D/R}$ uniform in $j$. Taking $R\to\infty$ and then $\epsilon\to0$ makes the commutator vanish, as needed for the finite-product replacement in Sec.~S5.

For the scalar mean, the free orbital momentum distribution converges weakly to a point at $k$. The summable bound with weights $(1-|r|/R)_+$ controls the interaction correction, completing closure at fixed $\sigma$. If the spectral measures subsequently converge weakly to a probability measure as $\sigma\downarrow0$, compact-time convergence of the Fourier transforms and the Volterra series give convergence of the finite-time contrast.

\nexts{A2. A single orbital in the repulsive contact gas}
The contact gas in S1 admits a direct argument using the ordering of particles of each spin. Write ${\beta_T}=1/(k_{\rm B}T)$, $m=m_{\rm at}$ and $\lambda=g_{\rm 1D}>0$. On a Dirichlet interval of length $L=3R$ with middle third $I_R$, define
\begin{equation*}
 d_R=R^{-1/2}\int_{I_R}\e^{-\ii kx}\psi_\uparrow(x)\dd x,\qquad
 V_h=\lambda\sum_{i,j}u_h(x_i-y_j).
\end{equation*}
Here $x,y$ are up and down coordinates, $u_0=\delta$, and for $0<h\le1$ we take a smooth nonnegative approximate identity of integral one supported in $[-h,h]$. In fixed length units this regularizes the relative coordinate and preserves the field algebra.

At fixed $0<{\beta_T}<\infty$ and fixed finite chemical potentials take the grand canonical trace with $H=K+V_h-\sum_\sigma\mu_\sigma N_\sigma$. As $R\to\infty$ at $h=0$ or along any $h\to0$, for $D_i=d_R$ or $d_R^\dagger$ and arbitrary real times in a compact interval,
\begin{equation}
 \lim\av{D_1(t_1)\cdots D_{2n}(t_{2n})}
 =\sum_{\mathcal P}\operatorname{sgn}(\mathcal P)
 \prod_{(i,j)\in\mathcal P,\ i<j}\lim\av{D_i(t_i)D_j(t_j)} .
 \label{contactwick}
\end{equation}
Each pair retains its original ordering in the interacting state. At fixed ${\beta_T}$ the limits are uniform on compact sets of real times and odd products vanish by gauge invariance. The replacements in S5 then apply throughout the finite-time loss expansion at contact. A9 takes ${\beta_T}\to\infty$ along weakly convergent subsequences at bounded chemical potentials.

\paragraph{Contact limit at fixed volume.}
In each particle sector the kinetic form plus positive coincidence traces is closed on the antisymmetric Dirichlet $H^1$ domain by the relative-coordinate estimate
$|f(0)|^2\le a\norm{f'}_2^2+C_a\norm f_2^2$. Unlike spins may cross, and the bound
$|f(z)-f(0)|\le |z|^{1/2}\norm{f'}_2$
gives form convergence at fixed particle numbers. The free-fermion Gibbs weights dominate the sector sums at fixed $L$. At positive times, strong convergence of the semigroups and convergence of their traces imply trace-norm convergence by positivity. Together with strong convergence of the real-time unitaries this gives the contact limit for finite-box expectations of bounded field products.

The joint limit uses decay across charged cuts (A3), factorization at neutral cuts (A4--A6) and spectral tails that control passage to real time (A7--A9).

\nexts{A3. Particle paths and charged groups of insertions}
Order each spin's coordinates separately with up modes first. In each chamber the heat-kernel product formula gives Brownian kernels of variance $s/m$ over time $s$ with absorption at walls and same-spin collisions, multiplied by fugacities and $\exp(-\int V_h\,\dd s)$. Continuity of Brownian bridge local time in space identifies the $u_h$ limit $\int\delta(x_i-y_j)\dd s$ with the occupation density of the relative path at zero. Repulsion bounds the interaction weights by one.

In the partition function each path returns to its initial position by ordering. Undoing the sorting contributes $1/N_\sigma!$ per spin, giving a Poisson reference gas of independent bridges of duration ${\beta_T}$ with root intensity $z_\sigma=\e^{{\beta_T}\mu_\sigma}\sqrt{m/(2\pi {\beta_T})}$ per unit length. The relative weight from walls, noncrossing and repulsion decreases upon adding paths. Every increasing nonnegative functional is therefore bounded in expectation by its Poisson average. For independent counts on finite partitions of marked path space, the decreasing weight has nonpositive covariance with increasing functions. Conditional expectation on refining partitions extends the bound to paths, including closed bridges in the presence of fixed repulsive strands.

\paragraph{A charged cut.}
Consider a time-ordered product of unit-norm cell fields on the thermal circle, with creation carrying positive charge. If the net charge left of an insertion-free gap of length $r$ is $Q\ne0$, conjugate by $\exp[\dd\Gamma_\uparrow(\varphi)]$ as in [17]. Choose $\varphi=-\operatorname{sgn}(Q)a r$ on the left, zero on the right and $|\varphi'|\le C a$ in between. The fields acquire a factor $\e^{-|Q|ar}$ and the transformed Hamiltonian has Hermitian part $H'=H-\dd\Gamma_\uparrow(W)$ with $W=|\varphi'|^2/(2m)$.

At finite particle cutoff the similarity is bounded. For a transformed heat segment of duration $s$, the product of its $j$ largest singular values equals the norm of its $j$th exterior power. Differentiating the squared norm on this exterior space bounds the logarithmic growth rate of the norm by minus the sum of the $j$ lowest eigenvalues of $H'$. Applying the increasing convex exponential to the partial-sum bounds for log singular values gives $\sum_i s_i^{{\beta_T}/s}\le\sum_i\e^{-{\beta_T}E_i(H')}$ by weak majorization and monotone convergence. The Schatten ${\beta_T}/s$ norm is at most $Z(H')^{s/{\beta_T}}$. Trace bounds allow removal of the cutoff, and H\"older's inequality for the full trace introduces the factor
\begin{equation*}
 \frac{Z(H')}{Z(H)}\le\exp\left[z_\uparrow\int(\e^{{\beta_T}W(x)}-1)\dd x\right]\le\e^{C_{\beta_T} a^2 r},\quad 0<a\le1 .
\end{equation*}
The ratio is the bridge expectation of $\exp(\sum_i\int_0^{\beta_T} W(X_i(s))\dd s)$, an increasing functional. Poisson domination, Jensen's inequality and translation of the root bound its logarithm by
\[
 z_\uparrow\int_{\mathbb R}\dd x\,{\mathbb E}_{x,x}^{\beta_T}
    \left[\frac1{\beta_T}\int_0^{\beta_T}(\e^{{\beta_T}W(X(s))}-1)\dd s\right]
 =z_\uparrow\int_{\mathbb R}(\e^{{\beta_T}W(x)}-1)\dd x
\]
where $W=O(a^2)$ on a set of length $r$ and vanishes elsewhere. Choosing $a$ small enough that $-|Q|a+C_{\beta_T}a^2<0$ gives exponential decay uniformly in the insertion times.

\nexts{A4. Neutral groups and paths traversing a gap}
Fix the number of insertions, their positive thermal spacings and a bound on their $L^2$ norms. The following estimates for absolute path integrals divided by $Z$ allow a bounded number of unit cells at arbitrary separations.

\paragraph{Absolute weights.}
With chamber normalization $\sqrt{N_\uparrow!N_\downarrow!}$ and down coordinates suppressed, an up field acts as
\[
 (a^\dagger(f)\Phi)_{N+1}(x)=
 \sum_{j=1}^{N+1}(-1)^{j-1} f(x_j)\Phi_N(x_1,\ldots,\widehat x_j,\ldots,x_{N+1}).
\]
The hat deletes one coordinate and the adjoint gives annihilation. Absolute values turn this sum into a symmetric insertion with unit coefficients and the same absorbing boundaries at like-spin collisions. For a product $B$ of $l$ such fields at one time,
$B^\dagger B\le C_l(1+N_U)^l$
where $N_U$ counts particles in the union of the supports. Each field changes the local count by one and has norm at most $C\sqrt{N_U+1}$ on a count sector. Since $B^\dagger B$ preserves that count, the bound controls its positive powers blockwise. For $\rho=\e^{-{\beta_T}H}/Z$ choose $p\ge2$ with ${\beta_T}/p$ below every spacing. The Araki--Lieb--Thirring inequality [18] and Poisson domination at one time slice give
\begin{equation}
 \norm{B\rho^{1/p}}_p^p\le\tr\,\rho (B^\dagger B)^{p/2}\le C_{l,p,{\beta_T}}.
\end{equation}
Schatten H\"older applied to these factors and the remaining powers of $\rho$ bounds the full integral, including any fixed number of extra insertions at existing times. A particle cutoff makes the fields bounded and monotone convergence removes it in the positive path integral.

\paragraph{Traversals.}
Let the gap $G$ of length $r$ have zero net insertion charge on either side. Follow a trajectory from its central third for one period. While inside $G$, only insertions on the left can change its rank. If it stays for the full period, these changes sum to zero and the trace identifies the final and initial coordinates at that rank, giving a closed bridge. Leaving $G$ requires oscillation at least $r/[3(l+1)]$ on some heat arc meeting $G$, allowing for $l$ insertions and a split of the starting arc.

Mark such a particle on one arc and delete that segment with its repulsion and killing constraints. For endpoints in unit cells $i,j$ and fixed arc duration, the free kernel restricted to this excursion is bounded by
\begin{equation*}
 C\exp[-c(r^2+|i-j|^2+\operatorname{dist}(i,G)^2)] .
\end{equation*}
Here the oscillation controls all three distances up to constants, and both the free kernel and the maximum tail of a centered bridge are Gaussian. The rank agrees at both ends. Summing endpoint ranks independently gives an upper bound with a removal at the start and a creation at the end, both with unit-cell indicators. The absolute integral estimate above and summation over cells, spins and arcs give at most $C(1+r)\e^{-c' r^2}$.

\nexts{A5. Factorization at a neutral cut}
Let the supports of two groups $A,B$ of up-spin insertions lie to the left and right of an insertion-free interval $G$ of length $r$, respectively. Each group contains as many creations as annihilations. At fixed $0<\beta_T<\infty$ and positive thermal spacings, we obtain
\begin{equation}
 \left|\av{\mathcal T A B}-\av{\mathcal T A}\av{\mathcal T B}\right|
 \le C\e^{-cr}.
 \label{gapc}
\end{equation}
Here $\mathcal T$ orders the fields with the latest insertion on the left, including the fermionic permutation sign. The constants are uniform in the positions, box length and $0\le h\le1$ at fixed chemical potentials and with the bounds of A4. They can deteriorate on cooling.

Use two independent copies, with the same thermal time grid and denominator $Z^2$. In the first integral both groups act in copy one, and in the second $A$ acts in copy one and $B$ in copy two. Insert identities at unused times. Whenever a strip of width three in $G$ remains vacant in both copies throughout the thermal circle, the histories on its right can be exchanged. We first bound the absolute mass on which this construction fails.

\paragraph{Open strands and closed bridges.}
At a field insertion, join every surviving coordinate to itself across the insertion time. At the trace seam, join equal coordinates in order for each spin. Strands with insertion endpoints are labelled by their creation events. Retain their whole trajectories $\mathcal O$, including their endpoints and any windings across the seam. The roots of the remaining, closed strands form a finite set on a time slice away from the insertions. Within each spin, following these roots for one period permutes the set in increasing order, hence fixes every root. Each closed strand is a bridge of one period.

Consider the integral of absolute weights of A4. Fix $\mathcal O$ while summing over particle numbers and insertion ranks. Given any allowed collection of closed bridges, sorting their coordinates together with all visits of the open strands reconstructs the chamber coordinates at every slice. A creation rank is its position just after insertion and an annihilation rank its position just before removal. Conversely these data give the original trajectories by following the ordered segments. At the insertion slices each sorting is a permutation of coordinates with unit absolute Jacobian. The absolute insertion coefficient at a given rank is one apart from the test function. The only label multiplicity is the permutation of the closed roots of each spin. Composing their free heat kernels around the circle supplies the return density $\sqrt{m/(2\pi\beta_T)}$ per root.

The conditional measure for closed bridges at fixed $\mathcal O$ sums over $m_\uparrow,m_\downarrow\ge0$ with weights proportional to
\[
 \prod_\sigma\left\{\frac{z_\sigma^{m_\sigma}}{m_\sigma!}
 \prod_{i=1}^{m_\sigma}\big[\dd x_{\sigma i}\,\mathbb P^{\beta_T}_{x_{\sigma i},x_{\sigma i}}(\dd X_{\sigma i})\big]\right\}
 \one_{\rm allowed}\,\e^{-\mathcal V_{cc}-\mathcal V_{co}} .
\]
The indicator imposes walls and like-spin avoidance. The actions are the interactions among closed bridges and between closed bridges and open strands. Adding a bridge can only decrease this relative weight, including for the local-time interaction at $h=0$. By A3, increasing events of closed bridges are dominated by the free Poisson processes, uniformly in $\mathcal O$. A4 bounds the total normalized absolute mass before this conditioning.

\clearpage
\paragraph{A common vacant strip.}
In the central third of $G$ choose $M$ strips of width three with center spacing $D+4$, for a fixed $D>1$ to be chosen below. For large $r$, $M\ge c_D r$. An open strand reaching this third must make an excursion of A4, since a strand staying in $G$ a full period closes at its initial rank. The normalized absolute mass of these excursions in either copy is at most $C(1+r)\e^{-c r^2}$. The other way to cover every strip in the combined histories is for closed bridges alone to hit them all. This event is increasing, so the preceding domination applies before imposing any excursion restriction.

For this bound extend the dominating Poisson processes to the whole line and combine both spins and copies, with root intensity $z_*=2(z_\uparrow+z_\downarrow)$. Write each bridge as $x+X$, where $X$ is a free bridge rooted at zero with range length $d=\max X-\min X$. Let $N(x,X)$ count the strips hit by it. For a given $X$, the roots hitting any particular strip form an interval of length $3+d$. Therefore
\[
 \int_{\mathbb R} N(x,X)\dd x=M(3+d),\qquad
 N(x,X)\le1+\frac{3+d}{D+4}.
\]
Short bridges ($d\le D$) can hit at most one strip. The marked Poisson sets for distinct strips are disjoint, so their short-bridge hit counts are independent. Each strip remains vacant of short bridges with probability at least $p_0=\exp[-z_*(3+\mathbb E d)]>0$.

For the independent long bridges set $H_*=\sum_{d>D}N(x,X)$, counting multiple hits of a strip by different bridges. Given the long bridges, at least $(M-H_*)_+$ strips still need short bridges. The conditional probability of complete coverage is thus at most $\exp[-p_0 M+p_0 H_*]$. The Poisson exponential formula and $\e^v-1\le v\e^v$ for $v\ge0$ give
\begin{align*}
 \log\mathbb E \e^{p_0 H_*}
 &=z_*\int_{\mathbb R}\mathbb E\big[\one_{d>D}(\e^{p_0N(x,X)}-1)\big]\dd x\\
 &\le p_0 M z_*\mathbb E\!\left[\one_{d>D}(3+d)
       \exp\!\left(p_0\left[1+\frac{3+d}{D+4}\right]\right)\right].
\end{align*}
The Gaussian tail of $d$ permits a fixed $D$ making the last bound at most $p_0 M/2$. Complete coverage then has probability at most $\e^{-p_0 M/2}$. Together with the excursion estimate this gives the required exponentially small mass in either integral.

\paragraph{Exchange and fermion sign.}
Select the leftmost candidate strip vacant in both histories and exchange the parts to its right for the full period. The combined occupied set is unchanged, so the selected strip is invariant and the map is an involution. No path crosses this strip. The separate left and right counts return to their original values after one period by neutrality. In ordered coordinates the map swaps the right blocks of the two lists at each slice with unit absolute Jacobian. The grand canonical sums allow the separate particle numbers to change. The total fugacity and free path weights agree, and the strip is wider than the range of every interaction. In ordered coordinates each root set is counted once, even when the counts change. This preserves the absolute weights, including all field factors.

Let $s_j$ denote the insertion times along propagation and let $\Delta N_L$ be the initial difference in up-spin counts on the left. Left ranks stay fixed. At a right insertion $j$ the rank shift modulo two is $\Delta N_L+\sum_{i\in A,\ s_i<s_j}q_i$, where $q_i=\pm1$. Since $|B|$ is even, the initial count contributes an even total. The remaining sign is $(-1)^{\#\{(i,j)\in A\times B:s_i<s_j\}}$, exactly the extra permutation in ordering $AB$ relative to ordering $A$ and $B$ separately. The signed contributions agree on the matched histories, proving (\ref{gapc}).

\nexts{A6. Pairing of a deterministic plane-wave orbital}
To compare boxes with walls at least $r$ from a fixed neutral group, align them on its support and place the group in one box. Exchange the interior between common vacant strips on either side in the overlap. Neutrality cancels the rank signs, and A5 gives a Cauchy estimate uniform in the more distant walls. Comparison with a fixed large box followed by its contact limit (A2) gives joint convergence as $h\to0$ and the walls recede. The limit is translation invariant, with fixed-cell two-point functions decaying exponentially by A3.

\paragraph{A quantitative pairing estimate.}
For $2n\ge4$ orbital fields at strictly ordered imaginary times, expand in unit cells and sort $j_1\le\cdots\le j_{2n}$ retaining the field labels. Set $r_i=(j_{i+1}-j_i-1)_+$, $m=\max_{i\ {\rm odd}}r_i$ and $s=\min_{i\ {\rm even}}r_i$. The difference $E$ between the cell product expectation and its signed Wick sum using \emph{finite-box} pairs satisfies
\begin{equation}
 |E|\le C\e^{-c m},\qquad |E|\le C\e^{-c s}.
\end{equation}
Gauge invariance leaves only neutral products. Each odd cut carries charge and every pairing crosses it, giving the first estimate by A3 on the product and a crossing pair. If an adjacent pair $(j_{2a-1},j_{2a})$ carries charge, some even cut also carries charge and every nonzero pairing crosses it. Otherwise A5 factors successive neutral adjacent pairs with shuffle signs equal to their Wick sign. Every other pairing crosses an even gap. At zero separation the product norm suffices.

Taking the geometric mean gives $|E|\le C\e^{-c' m}\sum_{i\ {\rm even}}\e^{-c' r_i}$. The odd gaps have summable joint weight since their multiplicity at fixed maximum grows at most polynomially. Each summand also controls one even gap. The remaining $n-2$ even gaps and first position allow $O(R^{n-1})$ choices, including ties and permutations at fixed $n$. With normalization $R^{-n}$ this gives
\begin{equation}
 \left|\langle D_1\cdots D_{2n}\rangle-
 \sum_{\mathcal P}\operatorname{sgn}(\mathcal P)
 \prod_{(i,j)\in\mathcal P}\langle D_iD_j\rangle\right|
 \le C_{n,{\beta_T},\boldsymbol\tau}/R .
 \label{imagpair}
\end{equation}
Each pair retains its internal ordering. The rate holds uniformly in $h\le1$ at fixed positive spacings, temperature and chemical potentials. Since the pair phases depend only on separation, the fixed-cell bulk limit and A3 give convergence of the pair sums. A7--A9 treat coincident times, real times and cooling separately.

Tapering the sharp edges over a fixed width costs $O(R^{-1/2})$ in CAR norm. For finite rms momentum width take
$w_R(x)=R^{-1/2}W((x-x_0)/R)\e^{-\ii kx}$ with $x_0$ the left edge of $I_R$, real $W\in C_c^2(0,1)$ and $\norm W_2=1$. On the line $\delta k=\norm{W'}_2/R$. Using the actual envelope on each cell in (\ref{imagpair}) costs a factor $\max(1,\norm W_\infty)^{2n}$. Freezing $W$ within each cell changes the CAR norm by $O(R^{-1})$ and trace H\"older controls the product error. For fixed offset $l$, $R^{-1}\sum_j W(j/R)W((j+l)/R)$ tends to one, preserving the limiting pairs and their Wick sum. The local derivative bounds in A7--A8 remain uniform for the smooth orbitals.

\nexts{A7. A local ultraviolet estimate independent of temperature}
Passage from the thermal tube to real times requires tightness of the orbital anticommutator measure. Fix $m,\lambda$, take $\beta_T\ge\beta_{\min}>0$ and keep the chemical potentials bounded. Let $K$ be the kinetic energy and $N=N_\uparrow+N_\downarrow$. In fixed microscopic units the convex function $\mathcal F(a)=\log Z(H-a(K+N))$ has $\mathcal F'(0)=\beta_T\av{K+N}$. For fixed $0<a<1$, $a\mathcal F'(0)\le \mathcal F(a)-\mathcal F(0)$ gives
\begin{equation}
 \av{K+N}\le \frac{\log Z(H-a(K+N))-\log Z(H)}{\beta_T a}\le C L .
\end{equation}
The vacuum term bounds $Z(H)$ from below. After division by ${\beta_T}$, the free pressure with reduced kinetic coefficient controls the numerator uniformly on cooling.

\paragraph{A field vanishing at contact.}
Take a smooth unit-cell test $f$ of fixed support size with bounded first two derivatives. Let $U$ contain the support with margin three, and denote the kinetic form and particle count there by $K_U,N_U$. For $0<\epsilon<1$ take a smooth $0\le j_\epsilon\le1$ vanishing on $|x|\le\epsilon$, equal to one for $|x|\ge2\epsilon$, with $l$th derivative bounded by $C_l\epsilon^{-l}$. Define
\begin{align*}
 F(x;y)&=f(x)\prod_{j\downarrow}j_\epsilon(x-y_j),\qquad
 A^\dagger=a^\dagger_\uparrow(F),\\
 W_s&=\exp[-s\,\dd\Gamma(\chi)],\qquad X^\dagger=A^\dagger W_s,\qquad 0<s<1 .
\end{align*}
For both spins take $0\le\chi\le1$ equal to one within distance two of the support and zero outside $U$, with $|\chi'|^2+|\chi''|^2\le C\chi$ by choosing a fourth power. At fixed down coordinates $y$, the up-field CAR norms apply and the deleted lengths give $\norm{f-F(\cdot,y)}_2^2\le4\norm f_\infty^2\epsilon N_U(y)$. Splitting $a^\dagger(f)-X^\dagger=(a^\dagger(f)-A^\dagger)+A^\dagger(1-W_s)$ and using $(1-W_s)^2\le sN_U$ gives, for creation and annihilation,
\begin{equation}
 \norm{(a_\uparrow^\sharp(f)-X^\sharp)\Psi}^2
 \le C (\epsilon+s)\av{\Psi,(1+N_U)\Psi}.
 \label{holeerr}
\end{equation}
For annihilation, $\chi=1$ on the support implies $X=W_s A=\e^s A W_s$, with additional squared error $O(s^2)\norm{\Psi}^2$.

For $0<h\le\epsilon$ the inserted coordinate has zero amplitude wherever it would interact with a down spin, giving $[V_h,A^\sharp]=[V_h,W_s]=0$. The approximation acts on the field in state norm. A2 transfers the spectral estimates for smooth potentials to the finite-box contact measure.

\nexts{A8. Tightness for an extended orbital}
Let $N_c$ count particles within distance two of the support, where $\chi=1$. In $[K,A^\sharp]$ the up kinetic energy differentiates $F$ twice in $x$ by parts, while the down kinetic energy differentiates $F$ twice or shares one derivative with the state. At fixed $y$,
\begin{align*}
 \norm{\partial_x^2 F}_2+\norm{\Delta_y F}_2&\le C\epsilon^{-2}(1+N_c)^2,\qquad
 \sum_j\norm{\partial_{y_j}F}_2^2\le C\epsilon^{-2}N_c .
\end{align*}
The norms integrate $x$ and only down counts enter these bounds. Fiberwise Cauchy--Schwarz bounds the first-order term by $C\epsilon^{-1}\sqrt{N_c}$ times the local down gradient norm of $\Psi$. Summing over all coordinates $u$ gives
\begin{equation*}
 [K,W_s]=\frac{W_s}{2m}\sum_u
 \big[s\chi''(u)-s^2\chi'(u)^2+2s\chi'(u)\partial_u\big].
\end{equation*}
With $Q=\dd\Gamma(\chi)$, the sums of $|\chi''|$ and $|\chi'|^2$ are bounded by $C\sqrt{N_U Q}$ and $C Q$. Using $Q^l W_s\le C_l s^{-l}$ and $N_c\le Q$ gives
\begin{align*}
 \norm{[K,W_s]\Psi}^2
 &\le C s\av{\Psi,(N_U+K_U)\Psi}+C s^2\norm{\Psi}^2,\\
 \norm{[K,A^\sharp]W_s\Psi}^2
 &\le C\epsilon^{-4}s^{-4}\norm{\Psi}^2+
 C\epsilon^{-2}s^{-1}\av{\Psi,K_U\Psi}.
\end{align*}
After squaring, $\chi''$ contributes at most $Cs^2 N_U Q\e^{-2sQ}\le Cs N_U$ and the gradient costs $Cs^2 Q\e^{-2sQ}$ times its local squared norm. In the second estimate $\partial_{y_j}F$ is supported where $\chi(y_j)$ is constant, so the derivative paired with it acts only on $\Psi$. The fiberwise bounds control the remaining coefficients. The product rule for $A^\sharp W_s$, the factor $\e^s$ for annihilation and the bounded chemical shift give
\begin{equation}
 \norm{[H,X^\sharp]\Psi}^2\le C s^{-4}\epsilon^{-4}\av{\Psi,(1+N_U+K_U)\Psi}.
\end{equation}

A smooth partition of unity of bounded overlap splits the tapered orbital into cells. Sum the approximants with coefficient $R^{-1/2}$ to obtain $X_R$ and set $\norm{Y}_\rho^2=\av{\{Y,Y^\dagger\}}$. For disjoint enlarged cells, writing $Y_j$ for either the odd local error or $[H,X_j]$ gives
$\langle Y_i\Psi,Y_j\Psi\rangle+\langle Y_j^\dagger\Psi,Y_i^\dagger\Psi\rangle=0$.
At $0<h\le\epsilon$, approximate the kinetic energy on smooth finite-sector vectors by symmetric differences of step $\delta$ with zero extension at the walls. Each commutator enlarges the cell neighborhood by at most $\delta$, so graded Fock factorization gives the identity for small enough $\delta$. Only interior differences survive in the commutators and converge in norm for both field and adjoint on these vectors. The gradient estimate extends the identity as a quadratic form to the Dirichlet $H^1$ domain.

Cauchy--Schwarz on overlapping cells costs a fixed factor. Summation using A7 and $L/R=3$ gives $\norm{d_R-X_R}_\rho^2\le C(R^{-1}+s+\epsilon)$ and $\norm{[H,X_R]}_\rho^2\le Cs^{-4}\epsilon^{-4}$, with $R^{-1}$ restoring sharp orbital endpoints. By the Lehmann expansion,
\begin{equation}
 \mu_{d_R}(|\omega|>\Omega)\le 2\norm{d_R-X_R}_\rho^2+
 2\Omega^{-2}\norm{[H,X_R]}_\rho^2
 \le C(R^{-1}+s+\epsilon+\Omega^{-2}s^{-4}\epsilon^{-4}).
\end{equation}
For large $\Omega$ in fixed units take $s=\epsilon=\Omega^{-2/9}$ and $h\le\epsilon$. At fixed volume A2 and the weak-convergence inequality for the open tail give the same bound at contact. Taking the upper limit as $R\to\infty$ and $h\to0$ at fixed $\Omega$ leaves an $O(\Omega^{-2/9})$ tail uniform for ${\beta_T}\ge \beta_{\min}$ and bounded chemical potentials.

\nexts{A9. Real times and the cold limit}
Fix $0<\beta_T<\infty$ and write $\rho=\e^{-\beta_T H}/Z$. For $\tau_z(D)=\e^{\ii zH}D\e^{-\ii zH}$ the expectation of an ordered word of $l$ unit orbital fields is holomorphic in $0<y_1<\cdots<y_l<\beta_T$, $y_i=\operatorname{Im}z_i$. The heat gaps $y_{i+1}-y_i$ and $\beta_T+y_1-y_l$ sum to $\beta_T$, so trace H\"older bounds the expectation by one. The same argument bounds each pairing. Montel compactness gives subsequential limits inside this tube. On a product of open imaginary-time intervals within the simplex, A6 fixes each pair limit and makes the difference from the finite-box Wick sum vanish. Successive application of the one-variable identity theorem gives uniqueness throughout the tube.

\paragraph{Approaching the real boundary.}
For $D=d_R$ or $d_R^\dagger$ the Lehmann representation and A8 give, in fixed microscopic units,
\[
 \norm{(D(t+v)-D(t))\rho^{1/2}}_2^2
 \le \int\min(4,v^2\omega^2)\dd\mu_{d_R}(\omega)
 \le C(R^{-1}+h+|v|^{2/9}).
\]
Set $q=\max(|v|,2h^{9/2})$. For $0<q\le1$, the integral is bounded by
$2q^2\int_0^{2/q}x\,\mu_{d_R}(|\omega|>x)\dd x$. The tail bound $C(R^{-1}+x^{-2/9})$ applies up to $2/q$ since $h\le x^{-2/9}$, and unit mass controls small $x$. The bound for $q>1$ follows from unit mass. Convolution of a field in real time with the normalized Gaussian of width $\sigma$ therefore costs at most $C(R^{-1/2}+\sqrt h+\sigma^{1/9})$ in this state norm.

Write $W=\prod_i D_i(t_i)$ and $W_{\boldsymbol\sigma}$ for its separately smoothed version. Replace factors from right to left. If $B$ is the already smoothed suffix, $B\rho^{1/2}=\rho^{1/2}\tau_{-\ii\beta_T/2}(B)$ implies
\begin{equation}
 \norm{Y B\rho^{1/2}}_2\le \norm{Y\rho^{1/2}}_2\,\norm{\tau_{-\ii\beta_T/2}(B)} .
\end{equation}
Shifting each Gaussian in $B$ bounds its continued norm by the product of the shifted $L^1$ norms. The remaining prefix has norm at most one. Cauchy--Schwarz in the thermal trace now yields
\[
 |\av{W-W_{\boldsymbol\sigma}}|
 \le C\sum_{j=1}^l(R^{-1/2}+\sqrt h+\sigma_j^{1/9})
 \exp\!\left(\frac{\beta_T^2}{8}\sum_{k>j}\sigma_k^{-2}\right).
\]
For any tolerance first choose $\sigma_l$, then $\sigma_{l-1}$ and so on, each controlling its own term with the widths to its right fixed. Finally take $R$ large and $h$ small. The same estimate applies pairwise.

At fixed widths, shift the convolution contours into the tube at fixed ordered heights $y_i$. This follows by shifting the last variable first, then moving left, using the thermal bound and Gaussian decay. Equivalently one may start at interior heights approaching zero and use strong continuity in each finite box. Compact convergence in the tube and integrable Gaussian tails give convergence of the smoothed words uniformly on compact real-time sets. Each smoothed pairing factors since each variable occurs once. Removing the smoothing proves (\ref{contactwick}) even at coincident times. Adding words differing by one adjacent exchange cancels all pairings except the mutual contraction, giving S5. The summable bounds in S6 and S8 then give closure on every fixed time interval.

\clearpage
\paragraph{Cooling and growing observation times.}
For bounded chemical potentials A8 gives tightness of the bulk orbital measures. Along a weakly convergent cold subsequence with limit $\mu_0$, the Fourier transforms converge uniformly on compact intervals to $g_0$ by tightness. The Volterra series gives convergence of $\Delta_\kappa,Y_b,Z_\kappa$ at fixed rates and gates. Individual occupations additionally use the lesser measure $(1+\e^{\beta_T\omega})^{-1}\dd\mu_{\beta_T}$ by the grand canonical Lehmann weights. Away from zero this selects the negative-frequency part of $\mu_0$. If $\mu_0$ has an atom at zero its filling can require a further subsequence.

A finite-sample estimate separates closure from the cold spectral input. At contact, write $g_{R,T}$ for the finite-box return and $Y_{R,T}$ for the mean band contrast of S3. Compare with a gauge-invariant free field having the same two-point functions. On $L^2(\dd\mu_{d_R})$ take annihilators of the vectors $\omega\mapsto\e^{\ii\omega s}$, antilinear in the vector, and a quasifree state with occupation $(1+\e^{\beta_T\omega})^{-1}$. Its scalar anticommutator is $g_{R,T}(s-s')$. Let $\epsilon_l(t)$ be the largest absolute difference of equilibrium word expectations between the two systems for at most $l$ orbital fields at times in $[0,t]$. The operator norm gives $\epsilon_l\le2$, and (\ref{contactwick}) gives $\epsilon_l(t)\to0$ at fixed $l,t,T$ as $R\to\infty$.

For any even gas observable $O$, set $n_d=d^\dagger d$ and $\mathcal E_i(X)={}_a\!\langle i|X|i\rangle_a$ for the auxiliary of S3. Writing $c_\varphi=\cos\varphi$, the diagonal blocks of $W$ for initial fillings $1,0$ are $c_\varphi+(1-c_\varphi)n_d$ and $1-(1-c_\varphi)n_d$. The off-diagonal blocks contribute $r(d O d^\dagger-d^\dagger O d)$ to the difference. Expanding the two diagonal terms cancels $n_d O n_d$, leaving the finite-volume identity
\[
 \frac{\mathcal E_1(W^\dagger O W)-\mathcal E_0(W^\dagger O W)}{r}
 = d O d^\dagger-d^\dagger O d+\{n_d,O\}-O =\{d^\dagger,[d,O]\}.
\]
Denote the reference count from S8 by $Y[g_{R,T}]$, and the convolution kernel of $\mathcal B^\dagger\mathcal B$ by $K_b$. For the smooth finite band,
\[
 \sup_{s\le t}|Y_{R,T}(s)-Y[g_{R,T}](s)|
 \le E(t)=5\norm{K_b}_1\,\kappa t
 \sum_{n\ge0}\frac{(2\kappa t)^n}{n!}\epsilon_{2n+4}(t).
\]
In the kernel expansion of S8, $m$ common emissions and $j$ insertions of the drift on the two branches together cost at most $\kappa(\kappa t)^{m+j}/(m!j!)$, including the marked emission on each branch. The word has $2(m+j)+2$ fields. The pulse identity gives five words of length at most $2(m+j)+4$. Summing at $m+j=n$ gives the factorial weight and integrating the kernel costs at most $t\norm{K_b}_1$. For a sharp frequency subinterval after the smooth filter use $t\int_{-t}^t|K(v)|\dd v\le2t^2\norm{K}_\infty$, finite at each gate since the frequency weight is integrable. This also controls the binned observables of S12c.

Put $a_\kappa=\kappa t_\kappa/4$, $Y_0=Y[g_0]$, $M=\sup_{s\le t}a_\kappa Y_0(s)$ and
$\delta(t)=\kappa\sqrt{t_\kappa}\,\norm{g_{R,T}-g_0}_{2,[0,t]}/2$. The contraction in S11 and S18b bounds the difference of scaled reference square roots by $\delta(t)$, giving
\[
 a_\kappa\sup_{s\le t}|Y_{R,T}(s)-Y_0(s)|
 \le a_\kappa E(t)+2\sqrt M\,\delta(t)+\delta(t)^2 .
\]
Under S10--S13, $M$ stays bounded as $\kappa\downarrow0$. For any $\kappa_j\downarrow0$ and finite $U_j\uparrow\infty$ take $t_j=U_jt_{\kappa_j}$. At each $j$ first choose a sufficiently cold bulk state on the selected subsequence, then a sufficiently large box at that temperature. Compact convergence of returns and dominated convergence in $E$ allow both $\delta(t_j)$ and $a_{\kappa_j} E(t_j)$ to be made smaller than $1/j$. The scaled band contrast then converges uniformly to $\cA_0(u)$ for the symmetric edge on $0\le u\le U_j$, with last-gate values tending to $I_\eta$. For S12a the same argument uses $\int_0^u|F_{\eta,\delta}(x)|^2\dd x$ and its limit at infinity. This diagonal construction realizes the bulk plateau within growing finite windows. The factorial sum can grow as $\e^{2\kappa t}$ and the smoothing constants depend on temperature. This construction leaves the required box size dependent on both the temperature and the gate. The infinite-time plateau in S13 takes the bulk and cold limits first.

\nexts{References for the Supplemental Material}
\raggedright\small
\noindent[1] L. Pan, X. Chen, Y. Chen, and H. Zhai, \href{https://doi.org/10.1038/s41567-020-0889-6}{Nat. Phys. \textbf{16}, 767 (2020)}, Eqs.~(4)--(20) and Supplementary Information, in particular Eqs.~(16) and (22).\par\vspace{4pt}
\noindent[2] T.-S. Deng, L. Pan, Y. Chen, and H. Zhai, \href{https://doi.org/10.1103/PhysRevLett.127.086801}{Phys. Rev. Lett. \textbf{127}, 086801 (2021)}, \href{https://arxiv.org/pdf/2009.13043}{Supplemental Material I}.\par\vspace{4pt}
\noindent[3] C. W. Gardiner, \href{https://doi.org/10.1016/j.optcom.2004.05.061}{Opt. Commun. \textbf{243}, 57 (2004)}.\par\vspace{4pt}
\noindent[4] B. Nachtergaele, R. Sims, and A. Young, Contemp. Math. \textbf{717}, 93 (2018), \href{https://arxiv.org/abs/1705.08553}{arXiv:1705.08553}.\par\vspace{4pt}
\noindent[5] S. Liang, D. Zhang, and W. Chen, \href{https://doi.org/10.1088/1361-648X/ab04be}{J. Phys. Condens. Matter \textbf{31}, 185601 (2019)}.\par\vspace{4pt}
\noindent[6] J. Y. Lee, X. W. Guan, K. Sakai, and M. T. Batchelor, \href{https://doi.org/10.1103/PhysRevB.85.085414}{Phys. Rev. B \textbf{85}, 085414 (2012)}.\par\vspace{4pt}
\noindent[7] D. Orgad, \href{https://doi.org/10.1080/13642810108226410}{Philos. Mag. B \textbf{81}, 377 (2001)}, \href{https://arxiv.org/abs/cond-mat/0005181}{cond-mat/0005181}.\par\vspace{4pt}
\noindent[8] X.-W. Guan, Z.-Q. Ma, and B. Wilson, \href{https://doi.org/10.1103/PhysRevA.85.033633}{Phys. Rev. A \textbf{85}, 033633 (2012)}.\par\vspace{4pt}
\noindent[9] L. Pan, \href{https://doi.org/10.7498/aps.71.20220862}{Acta Phys. Sin. \textbf{71}, 170305 (2022)}.\par\vspace{4pt}
\noindent[10] D. Cavazos-Cavazos, R. Senaratne, A. Kafle, and R. G. Hulet, \href{https://doi.org/10.1038/s41467-023-38767-0}{Nat. Commun. \textbf{14}, 3154 (2023)}.\par\vspace{4pt}
\noindent[11] D. Gonz\'alez-Cuadra \emph{et al.}, \href{https://doi.org/10.1073/pnas.2304294120}{Proc. Natl. Acad. Sci. USA \textbf{120}, e2304294120 (2023)}.\par\vspace{4pt}
\noindent[12] S. Murmann \emph{et al.}, \href{https://doi.org/10.1103/PhysRevLett.114.080402}{Phys. Rev. Lett. \textbf{114}, 080402 (2015)}.\par\vspace{4pt}
\noindent[13] R. Senaratne \emph{et al.}, \href{https://doi.org/10.1126/science.abn1719}{Science \textbf{376}, 1305 (2022)}.\par\vspace{4pt}
\noindent[14] K. Sch\"onhammer, \href{https://doi.org/10.1088/0953-8984/25/1/014001}{J. Phys. Condens. Matter \textbf{25}, 014001 (2013)}.\par\vspace{4pt}
\noindent[15] E. Jeckelmann, \href{https://doi.org/10.1088/0953-8984/25/1/014002}{J. Phys. Condens. Matter \textbf{25}, 014002 (2013)}.\par\vspace{4pt}
\noindent[16] M. Gebert, B. Nachtergaele, J. Reschke, and R. Sims, \href{https://doi.org/10.1007/s00023-020-00959-5}{Ann. Henri Poincar\'e \textbf{21}, 3609 (2020)}, \href{https://arxiv.org/abs/1912.12552}{arXiv:1912.12552}, Theorems 2.5 and 2.7.\par\vspace{4pt}
\noindent[17] T. Koma and H. Tasaki, \href{https://doi.org/10.1103/PhysRevLett.68.3248}{Phys. Rev. Lett. \textbf{68}, 3248 (1992)}.\par\vspace{4pt}
\noindent[18] H. Araki, On an inequality of Lieb and Thirring, Lett. Math. Phys. \textbf{19}, 167 (1990).\par\vspace{4pt}
\noindent[19] A. H. Kiilerich and K. M{\o}lmer, \href{https://doi.org/10.1103/PhysRevLett.123.123604}{Phys. Rev. Lett. \textbf{123}, 123604 (2019)}.\par\vspace{4pt}
\noindent[20] F. Thiel, D. A. Kessler, and E. Barkai, \href{https://doi.org/10.1103/PhysRevA.97.062105}{Phys. Rev. A \textbf{97}, 062105 (2018)}.\par\vspace{4pt}
\noindent[21] F. Thiel and D. A. Kessler, \href{https://doi.org/10.1103/PhysRevA.102.012218}{Phys. Rev. A \textbf{102}, 012218 (2020)}.\par\vspace{4pt}
\noindent[22] P. L. Krapivsky, J. M. Luck, and K. Mallick, \href{https://doi.org/10.1007/s10955-014-0936-8}{J. Stat. Phys. \textbf{154}, 1430 (2014)}.\par\vspace{4pt}
\noindent[23] P. L. Krapivsky, K. Mallick, and D. Sels, \href{https://doi.org/10.1088/1742-5468/ab4e8e}{J. Stat. Mech. (2019) 113108}.\par\vspace{4pt}
\noindent[24] N. V. Gnezdilov, J. A. Hutasoit, and C. W. J. Beenakker, \href{https://doi.org/10.1103/PhysRevB.98.081413}{Phys. Rev. B \textbf{98}, 081413(R) (2018)}.\par\vspace{4pt}
\noindent[25] E. Paspalakis, D. G. Angelakis, and P. L. Knight, \href{https://doi.org/10.1016/S0030-4018(99)00511-8}{Opt. Commun. \textbf{172}, 229 (1999)}.\par\vspace{4pt}
\noindent[26] B. C. Berndt and A. Dixit, \href{https://doi.org/10.46298/hrj.2021.7429}{Hardy-Ramanujan J. \textbf{43}, 69 (2020)}, Eq.~(5.12).\par\vspace{4pt}